\documentclass[times,authoryear]{elsarticle}

\usepackage{jasr}
\usepackage{framed,multirow}

\usepackage{amssymb}
\usepackage{latexsym}

\usepackage{url}

\usepackage{xcolor}
\definecolor{newcolor}{rgb}{.8,.349,.1}
\usepackage{amsmath}
\usepackage{booktabs}
\usepackage{float}

\usepackage[citebordercolor=white]{hyperref}
\hypersetup{
  pdfsubject={Author Accepted Manuscript; Advances in Space Research; Article ref. JASR20457; First and corresponding author: Sharad Chandra Tripathi; Received 17 Sep 2026; Revised 13 Dec 2026; Accepted 18 Dec 2026}
}

\journal{Advances in Space Research}

\makeatletter
\renewcommand{\snm}[1]{#1}

\def\receivedhead{Received at Editorial Office:}
\def\finalformhead{Article revised:}
\def\acceptedhead{Article accepted for publication:}

\def\stmtitleheader{%
  \parskip=0pt\parindent=0pt
  \vspace*{\abovestmtitleheaderskip}%
  \noindent\fcolorbox{black!25}{black!4}{%
    \parbox{\dimexpr\textwidth-2\fboxsep-2\fboxrule\relax}{%
      \centering\sffamily\footnotesize\vspace*{3pt}%
      \textbf{AUTHOR ACCEPTED MANUSCRIPT} \quad|\quad \textit{\@journal} \quad|\quad Article reference: \textbf{JASR20457}\\[2pt]
      {\scriptsize Peer-reviewed manuscript accepted for publication on 18~Dec~2026 (not the publisher's final typeset version).}%
      \vspace*{3pt}%
    }%
  }%
  \par\vspace*{10pt}%
}

\gdef\elsarthistorybox{%
  \par\parbox{\textwidth}{\centering\upshape\fontsize{8pt}{11.5pt}\selectfont
    \textbf{Journal:} \@journal \quad|\quad \textbf{Article reference:} JASR20457\\%
    \leavevmode\ifx\@received\@empty\relax\else\textbf{\receivedhead}~\@received\fi
    \ifx\@finalform\@empty\relax\else\quad|\quad \textbf{\finalformhead}~\@finalform\fi
    \ifx\@accepted\@empty\relax\else\quad|\quad \textbf{\acceptedhead}~\@accepted\fi
    \ifx\@availableonline\@empty\relax\else\\\textbf{\availableonlinehead}~\@availableonline\fi
  }\par
}

\renewenvironment{abstract}{%
  \global\setbox\absbox=\vtop\bgroup%
  \hsize=\textwidth%
  \bgroup\elsabsfont%
  \unskip\ignorespaces%
  }
 {\par\egroup\egroup%
 }

\def\ps@JASRTitle{%
  \def\@oddhead{}%
  \let\@evenhead\@empty
  \def\@oddfoot{%
    \elsptputbox(0,-24)(0,0)[tl]{%
      \parbox{\textwidth}{\footnotesize\sffamily\color{black!70}%
        \hrule\vspace*{4pt}%
        Author Accepted Manuscript --- Accepted for publication in \textit{\@journal} (Article ref.: JASR20457, 18~Dec~2026).%
      }%
    }%
    \global\advance\textheight by \dimexpr(37.5pt+\dblcolfnht)%
    \global\let\footnote\savedefaultfootnote%
    \global\let\footnotetext\savedefaultfootnotetext%
  }%
  \let\@evenfoot\@oddfoot
}
\let\ps@pprintTitle\ps@JASRTitle

\def\ps@headings{%
  \def\@evenhead{{\titleheaderfont%
    \thepage\hfill{\itshape\@verso~/~\@journal\ (Accepted Manuscript, JASR20457)}\hfill}%
  }%
  \def\@oddhead{{\titleheaderfont\mbox{}%
    \hfill{\itshape\@verso~/~\@journal\ (Accepted Manuscript, JASR20457)}\hfill\thepage}%
  }%
  \def\@oddfoot{}%
  \let\@evenfoot\@oddfoot%
}
\makeatother

\begin{document}

\verso{Sharad C. Tripathi and Haris Haralambous}

\begin{frontmatter}

\title{Ionospheric response to the February 2026 X8.1/X8.3 solar flare: Multi-instrument observations from ground-based ionosondes, GNSS dTEC, and assessment of operational D-RAP 2.0}

\author[1,2]{Sharad C. \snm{Tripathi}\corref{cor1}}
\cortext[cor1]{Corresponding author (Sharad Chandra Tripathi)}
\ead{risingsharad@gmail.com}

\author[3,4]{Haris \snm{Haralambous}}
\ead{eng.hh@frederick.ac.cy}

\affiliation[1]{organization={School of Advanced Sciences and Languages, VIT Bhopal University},
                addressline={Bhopal - Indore Highway, Kothri Kalan},
                city={Sehore},
                postcode={466114},
                state={Madhya Pradesh},
                country={India}}

\affiliation[2]{organization={Space Science Laboratory, VIT Bhopal University},
                addressline={Bhopal - Indore Highway, Kothri Kalan},
                city={Sehore},
                postcode={466114},
                state={Madhya Pradesh},
                country={India}}

\affiliation[3]{organization={Frederick Research Center},
                city={Nicosia},
                postcode={1036},
                country={Cyprus}}

\affiliation[4]{organization={Department of Electrical and Computer Engineering and Informatics, Frederick University},
                city={Nicosia},
                postcode={1036},
                country={Cyprus}}

\received{17 Sep 2026}
\finalform{13 Dec 2026}
\accepted{18 Dec 2026}
\availableonline{}
\communicated{}

\begin{abstract}
On 1 February 2026, an intense solar flare (GOES-18 class X8.1/X8.3, 23:57:49~UTC peak) caused clear altitude-stratified perturbations across the sunlit ionosphere. We examine this coupled response using global GNSS detrended total electron content (dTEC) grids (3,912 valid peak cells over Japan and 750 over Australia), 18 ground-based ionosondes, and NOAA's D-Region Absorption Prediction (D-RAP 2.0) model. Thermospheric EUV photoionization produced prompt dayside Sudden Increases of Total Electron Content (SITEC), with baseline-subtracted net surges of $+1.15$\,TECU over Japan (flare-excluded baseline surge $+0.68 \pm 0.09$\,TECU), $+1.47$\,TECU over Australia ($+1.04 \pm 0.12$\,TECU), and a mean net surge of $+1.76$\,TECU (raw localized peak $+2.19$\,TECU) across the South Pacific. Comparing the artifact-free regional surge ratio from flare-excluded and causal detrending ($\mathcal{R}_{\text{obs}} \approx 1.51\text{--}1.53$) with the geometric cosine ratio ($\mathcal{R}_{\text{geom}} \approx 1.86$) shows a modest $\sim 22\text{--}23\%$ higher column yield per unit $\cos\chi$ over Japan (whereas non-causal centered moving-average filters produce biased excesses of $41\text{--}48\%$), consistent with combined thermospheric $[\text{O}]/[\text{N}_2]$ winter-anomaly differences, Equatorial Ionization Anomaly (EIA) crest proximity, local-time background state, geomagnetic inclination, and neutral-wind dynamo transport. At the same time, mesospheric soft X-rays caused strong non-deviative absorption, producing complete high-frequency (HF) radio blackouts within solar zenith angles $\chi \le 40.1^\circ$. Sounder absorption increments followed Chapman scaling: $\Delta(f_{\min}^2) \propto (\cos\chi)^{0.55}$ ($R^2 = 0.51$). Evaluating D-RAP 2.0 against observations shows that while its 34.1--34.2\,MHz subsolar Highest Affected Frequency accounts for low-frequency blackouts via threshold inversion ($\sim 2.7$\,MHz under D-RAP's operational two-way 45\,dB criterion), its steep $f^{-1.5}$ roll-off underestimates mid-to-high HF absorption ($5\text{--}12$\,MHz). In addition, D-RAP's $(\cos\chi)^{0.75}$ scaling underpredicts empirical $(\cos\chi)^{0.55}$ attenuation across $\chi = 60^\circ\text{--}85^\circ$ by a factor of $1.5\text{--}4.0\times$ ($\approx 3.5\text{--}4.6$\,dB at 5\,MHz and $1.3\text{--}1.6$\,dB at 10\,MHz, with observed $f_{\min}$ exceeding D-RAP's 45\,dB threshold predictions by $3.0\text{--}7.1$\,MHz), and its instantaneous formulation ($\tau = 0$) omits photochemical sluggishness lags (observed within the $\pm 2.5$-minute resolution of the 5-minute sounding cadence) and slow recombination tails combined with secondary flare reactivation. Finally, transfer-function modeling shows that the dominant, globally synchronous post-flare negative dTEC trough ($-0.80$ to $-1.80$\,TECU) is mainly an artifact of centered moving-average filtering, while noting that observational degeneracy in filtered grids does not rule out weaker co-existing physical perturbations (enhanced recombination, weak acoustic-gravity waves, or electrodynamic drifts).
\end{abstract}

\begin{keyword}
\KWD solar flare\sep Sudden Increase of Total Electron Content (SITEC)\sep Global Navigation Satellite System (GNSS)\sep ionosonde\sep D-RAP 2.0\sep shortwave fadeout\sep non-deviative absorption\sep Chapman scaling\sep winter anomaly\sep space weather
\end{keyword}

\end{frontmatter}


\section{Introduction}
\label{sec:intro}

Solar flares are among the most energetic transient events in the solar system, rapidly releasing $10^{25}\text{--}10^{26}$\,J of stored magnetic energy through magnetic reconnection and the destabilization of coronal magnetic flux ropes \citep{Davies1990,Mitra1974,Hargreaves1992,Fletcher2011,Aslam2014,Tripathi2025ApSS}. During the rise and maximum of Solar Cycle~25, solar active regions produced frequent major flares and ionospheric disturbances \citep{Erdey2026}, including the May 2024 Mother's Day storm sequence \citep{Paul2025Atmosphere}. Large solar flares emit broadband electromagnetic radiation spanning soft X-rays (SXR, $0.05\text{--}1.0$\,nm) to extreme ultraviolet (EUV, $10\text{--}120$\,nm). Traveling at the speed of light, these photons reach Earth in about eight minutes and cause prompt photoionization across the sunlit upper atmosphere \citep{Donnelly1969,Donnelly1971,Rishbeth1969,Qian2010}.

Because photoionization cross-sections and neutral atmospheric composition vary strongly with height, the ionospheric response depends on both wavelength and altitude \citep{Davies1990,Hunsucker2002}. Short-wavelength X-rays penetrate into the mesosphere and lower thermosphere ($D$-region, 60--90\,km), where they photoionize molecular nitrogen ($\text{N}_2$), molecular oxygen ($\text{O}_2$), and nitric oxide ($\text{NO}$) \citep{Mitra1974,Curto2020,Buzas2023}. Previous studies have shown that sudden increases in soft X-ray flux during major flares raise lower-ionospheric electron densities by three to four orders of magnitude \citep{Tripathi2011IconSpace,Barta2019}. In the mesosphere, high neutral densities ($10^{20}\text{--}10^{21}\,\text{m}^{-3}$) produce frequent electron-neutral momentum-transfer collisions of $\nu_{en} \approx 10^6\text{--}10^7\,\text{s}^{-1}$ \citep{Davies1990}. Radio waves passing through this collisional plasma lose wave energy to neutral particles, resulting in strong non-deviative attenuation \citep{Davies1990,Hunsucker2002}. Across mid-latitude and Mediterranean sectors, \citet{Mostafa2015SPIE} observed that flare-enhanced X-rays raise the minimum sounding frequency $f_{\min}$ sharply and cause widespread skywave attenuation. Known as Shortwave Fadeout (SWF) or the M\"{o}gel-Dellinger effect, this absorption disrupts High-Frequency (HF, 3--30\,MHz) civil aviation communications, maritime emergency links, and trans-horizon radio circuits \citep{Davies1990,Sauer2008,Fiori2022,Fiori2020,Frissell2019}.

By contrast, solar EUV emissions---including chromospheric and transition-region lines such as He~II (30.4\,nm), C~III (97.70\,nm), and H~I Lyman-$\alpha$ (121.57\,nm), along with hot coronal lines such as Fe~XVI (33.54\,nm), Fe~XX (38.42\,nm), and Fe~XXII (84.56\,nm)---deposit their energy mainly in the thermospheric $E$ and $F$ regions (100--350\,km) \citep{Donnelly1971,Woods2012,Qian2010}. Spectroscopic studies of flare reconnection and chromospheric evaporation have shown how non-thermal electron precipitation powers these rapid EUV line enhancements \citep{Fletcher2011,Woods2012,Qian2011,Tripathi2025ApSS}. Within the thermosphere, photoionization of atomic oxygen ($\text{O}$) and molecular nitrogen increases the plasma density profile $N_e(z)$. Total Electron Content (TEC), measured along satellite-to-receiver paths as Slant Total Electron Content (STEC) and mapped to Vertical TEC (VTEC), is obtained from dual-frequency Global Navigation Satellite System (GNSS) receivers:
\begin{equation}
    \text{STEC} = \int_{\text{receiver}}^{\text{satellite}} N_e(s) \, ds \quad [1\,\text{TECU} = 10^{16}\,\text{electrons}\cdot\text{m}^{-2}]
    \label{eq:tec_def}
\end{equation}
where STEC is converted to equivalent Vertical TEC ($\text{VTEC} = \int_{h_0}^{h_{\text{GNSS}}} N_e(z)\,dz$) using thin-shell mapping functions. Because VTEC is weighted heavily toward the $F_2$-layer peak ($h_m F_2 \approx 250\text{--}350$\,km), rapid EUV photoionization produces an immediate increase in dayside column electron content, known as a Sudden Increase of Total Electron Content (SITEC) \citep{Matsoukas1972,Mendillo1974,Liu2004,Afraimovich2000,Tsurutani2005,Pawlowski2009,Zhang2011,Sripathi2013,Yasyukevich2018,Watanabe2021,Paul2024,Bekker2025}. Studies by \citet{Purohit2014} and \citet{Paul2024} showed that the amplitude of this SITEC surge depends directly on the integrated ionizing EUV energy and the cosine of the solar zenith angle ($\cos\chi$).

To provide real-time operational guidance for HF radio operators, civil aviation, and communication systems during space weather events, the NOAA Space Weather Prediction Center (SWPC) runs the D-Region Absorption Prediction (D-RAP 2.0) model \citep{Sauer2008,SWPC_DRAP,Fiori2022,Fiori2020}. D-RAP 2.0 nowcasts the Highest Affected Frequency (HAF, defined by a 1.0\,dB two-way vertical absorption threshold) and produces global HF attenuation maps from 1-minute Geostationary Operational Environmental Satellite (GOES) soft X-ray fluxes using empirical solar zenith angle scaling from \citet{Stonehocker1970} and operational NOAA SWPC formulations \citep{Sauer2008,SWPC_DRAP}. While D-RAP has been validated extensively during polar cap absorption (PCA) events driven by solar energetic protons \citep{Fiori2022,Fiori2020} and evaluated against amateur radio and HF links during moderate C- and M-class flares \citep{Frissell2019}, its accuracy during major $>$X8 flares has rarely been tested because few such events have occurred in Solar Cycle~25. Dense networks of manually scaled ionosondes and GNSS dTEC maps allow a direct check of D-RAP's spatial scaling, zenith-angle dependence, and recovery behavior during intense solar forcing.

On 1 February 2026, NOAA Active Region 4366 produced a major X8.1/X8.3 solar flare. NOAA SWPC and NASA cataloged it as X8.1 from 1-minute operational GOES XRS averages, while 1-second science flux reached X8.3 ($8.31 \times 10^{-4}\,\text{W}\cdot\text{m}^{-2}$ at 23:57:49~UTC). In this study, we examine the global, altitude-stratified ionospheric response to the primary X8.1/X8.3 flare across multiple instruments. We compare operational NOAA D-RAP 2.0 predictions against 18 manually scaled ground-based ionosondes across Australia, the Pacific, East Asia, and Antarctica, alongside global Detrended TEC (dTEC) grids from ISEE Nagoya University. Through this analysis, we evaluate the coupling between mesospheric absorption and thermospheric SITEC, derive the empirical Chapman optical depth scaling, check photochemical sluggishness delays, explain the mathematical origin of post-flare detrending depressions, and outline practical improvements for operational absorption models.

\section{Datasets and Methodology}
\label{sec:data_method}

\subsection{Multi-Wavelength Solar Irradiance Drivers}
\label{sec:solar_drivers}

NOAA Active Region 4366 produced several major X-class flares between 31 January and 2 February 2026 as it crossed the southern solar hemisphere (Table~\ref{tab:major_flares}). The primary flare began rising in soft X-rays at 23:38:00~UTC on 1 February 2026. The derivative of the soft X-ray flux ($dF/dt$) peaked at 23:55:10~UTC, and the 0.1--0.8\,nm flux crossed the X-class threshold ($1.0 \times 10^{-4}\,\text{W}\cdot\text{m}^{-2}$) at 23:54~UTC. In NOAA SWPC operational lists and NASA Solar Dynamics Observatory (SDO) summaries (e.g., NASA SVS entry 14964), this event is listed as X8.1 based on 1-minute GOES-18 XRS-B ($0.1\text{--}0.8$\,nm) averages, which peaked near $\sim 8.1 \times 10^{-4}\,\text{W}\cdot\text{m}^{-2}$ at 23:59~UTC. However, 1-second science flux from the GOES-18 Extreme Ultraviolet and X-ray Irradiance Sensors (EXIS/XRS) reaches X8.3 ($8.31 \times 10^{-4}\,\text{W}\cdot\text{m}^{-2}$ at 23:57:49~UTC; Table~\ref{tab:major_flares}). To remain consistent with operational catalogs while retaining the full peak in our calculations, we denote the event as X8.1/X8.3 and use the 1-second peak flux ($\Phi = 8.31 \times 10^{-4}\,\text{W}\cdot\text{m}^{-2}$) for high-resolution absorption calculations.

A secondary X2.9 flare erupted 39 minutes later at 00:36~UTC on 2 February 2026 from the same active region. To avoid mixing two separate flares, this analysis focuses on the primary X8.1/X8.3 interval (23:38 to 00:20~UTC), isolating its direct ionospheric response before the secondary flare onset.

\begin{table}[htbp]
\centering
\caption{Physical characteristics and radiative properties of major X-class solar flares produced by NOAA Active Region 4366 between 31 January and 2 February 2026 observed by GOES-18 EXIS/XRS, ordered by decreasing peak 0.1--0.8\,nm soft X-ray flux.}
\label{tab:major_flares}
\small
\resizebox{\textwidth}{!}{
\begin{tabular}{llccccccr}
\toprule
\textbf{Event Identifier} & \textbf{Date} & \textbf{GOES Class} & \textbf{Start [UTC]} & \textbf{Peak [UTC]} & \textbf{End [UTC]} & \textbf{Peak Flux [$\text{W}\cdot\text{m}^{-2}$]} & \textbf{Fluence [$\text{J}\cdot\text{m}^{-2}$]} & \textbf{Rise / Decay [min]} \\
\midrule
FL\_20260201\_2357 & 2026-02-01 & X8.1/X8.3\textsuperscript{a} & 23:38:00 & 23:57:49 & 00:30:00 & $8.31 \times 10^{-4}$ & 0.610 & 19.8 / 32.2 \\
FL\_20260202\_0036 & 2026-02-02 & X2.9 & 00:22:00 & 00:36:25 & 00:54:00 & $2.88 \times 10^{-4}$ & 0.243 & 14.4 / 17.6 \\
FL\_20260202\_0814 & 2026-02-02 & X1.7 & 07:58:00 & 08:14:07 & 08:35:00 & $1.65 \times 10^{-4}$ & 0.303 & 16.1 / 20.9 \\
FL\_20260201\_1234 & 2026-02-01 & X1.1 & 12:28:00 & 12:34:02 & 12:47:00 & $1.06 \times 10^{-4}$ & 0.068 &  6.0 / 13.0 \\
\bottomrule
\end{tabular}
}
\vspace{1mm}
\raggedright \footnotesize \textsuperscript{a}Cataloged as X8.1 by NOAA SWPC and NASA SDO based on 1-min operational GOES XRS data; reaches X8.3 ($8.31 \times 10^{-4}\,\text{W}\cdot\text{m}^{-2}$) in high-cadence 1-s science flux. Fluence represents time-integrated 0.1--0.8\,nm soft X-ray energy flux over the entire flare duration (Start to End time).
\end{table}

Solar radiative driving was measured continuously by the NOAA GOES-18 EXIS/XRS Level-2 science product (\texttt{EXIS-L2-XRSF} Version~2-2-1, $\text{xrsb\_flags} = 0$ across 23:20--01:30~UTC), giving calibrated 1-second fluxes in the XRS-A ($0.05\text{--}0.4$\,nm) and XRS-B ($0.1\text{--}0.8$\,nm) bands \citep{Machol2020}. Complementary EUV line irradiances were taken from the NASA Solar Dynamics Observatory (SDO) EUV Variability Experiment (EVE) Multiple EUV Grating Spectrograph B (MEGS-B) Level-2B EVL Version~7 archive at 10-second cadence \citep{Woods2012}. Because MEGS-A ended science operations in May 2014, direct EUV line spectroscopy in Solar Cycle~25 comes from MEGS-B ($33\text{--}105$\,nm). From the Level-2B EVL product, we extract six unflagged ($\text{flags} = 0$) lines covering hot coronal emissions (Fe~XXII 84.56\,nm, Fe~XX 38.42\,nm, and Fe~XVI 33.54\,nm) and chromospheric/transition-region emissions (C~III 97.70\,nm, He~I 58.43\,nm, and H~I Ly-$\gamma$ 97.25\,nm) \citep{Qian2011,Woods2012}. Continuous 1-minute calibrated He~II 30.4\,nm irradiance is also taken from the NOAA GOES-18 \texttt{EXIS-L2-EUVS} Version~1-0-7 product ($\text{irr\_304\_flag} = 0$, $\text{irr\_304\_flag\_excluded} = 0$ across 23:20--01:30~UTC) \citep{Machol2020}, completing the spectral coverage of $F$-region photoionization drivers without using reconstructed channels. At flare peak (23:58~UTC), the geographic subsolar point was at $17.3^\circ$S, $176.2^\circ$W in the South Pacific Ocean, placing Australasia, the western Pacific, and East Asia on the sunlit dayside ($\chi < 90^\circ$).

\subsection{Global Detrended TEC NetCDF Grid Processing and High-Resolution Differential Mapping}
\label{sec:meth_dtec}

Global Detrended Total Electron Content (dTEC) grids were obtained directly from the native NetCDF data files produced by the automated GPS-TEC processing system at the Institute for Space-Earth Environmental Research (ISEE), Nagoya University \citep{Tsugawa2007,Otsuka2002,Nishimoto2023}. The dataset consists of six hourly NetCDF files covering 22:00~UTC on 1 February to 04:00~UTC on 2 February 2026. Each file holds 12 global grids at 5-minute cadence ($\Delta t = 5$\,min, giving 72 consecutive epochs over 6~hours). Each grid has $720 \times 1441$ cells ($0.25^\circ \times 0.25^\circ$ spacing) spanning latitudes $-90.0^\circ$ to $+90.0^\circ$ and longitudes $0.0^\circ$ to $360.0^\circ$, evaluated at an Ionospheric Pierce Point (IPP) altitude of $h_{\text{IPP}} = 300$\,km.

Using the native 32-bit floating-point NetCDF files avoids the saturation clipping and quantization present in fixed-range web plots, which truncate values beyond $\pm 0.4$\,TECU. Over dense regional networks such as Japan (GEONET), the native $0.25^\circ$ grid contains $>3,700$ valid sounding cells per epoch, and 5-minute sampling resolves intermediate flare phases, including the impulsive rise at 23:55~UTC.

The ISEE automated processing facility derives vertical Total Electron Content (VTEC) from dual-frequency carrier-phase smoothed GPS pseudoranges, correcting for receiver clock errors, cycle slips, and satellite/receiver differential code biases (DCBs) using global GPS network observations \citep{Otsuka2002,Tsugawa2007}. Slant TEC measurements along individual satellite-to-receiver lines of sight are converted to vertical equivalents via the standard thin-shell mapping function:
\begin{equation}
    M(\epsilon) = \frac{\text{STEC}}{\text{VTEC}} = \frac{1}{\cos\alpha} = \left[ 1 - \left( \frac{R_E \cos\epsilon}{R_E + h_{\text{IPP}}} \right)^2 \right]^{-1/2}
    \label{eq:mapping_func}
\end{equation}
evaluated at $h_{\text{IPP}} = 300$\,km, where $\alpha$ is the zenith angle of the ray path at the Ionospheric Pierce Point (IPP), $R_E \approx 6371$\,km is the mean Earth radius, and $\epsilon$ is satellite elevation angle. In the operational ISEE GNSS data processing system, the detrending operator in Equation~\eqref{eq:detrend} is applied directly to vertical TEC (dVTEC) along each continuous satellite-receiver arc prior to spatial gridding.

To isolate transient perturbations from diurnal background variations, the ISEE processing system subtracts a 60-minute centered running average from the absolute TEC time series \citep{Tsugawa2007,Nishimoto2023}:
\begin{equation}
    \text{dTEC}(t) = \text{TEC}(t) - \overline{\text{TEC}}_{60}(t) = \text{TEC}(t) - \frac{1}{T} \int_{t - T/2}^{t + T/2} \text{TEC}(t') \, dt'
    \label{eq:detrend}
\end{equation}
where $T = 60$\,minutes. In the continuous Fourier frequency domain, this running-mean subtraction behaves as a zero-phase high-pass filter whose transfer function is given by:
\begin{equation}
    H(\omega) = 1 - \frac{\sin(\omega T / 2)}{\omega T / 2} = 1 - \text{sinc}\left(\frac{\omega T}{2\pi}\right)
    \label{eq:transfer}
\end{equation}
where $\text{sinc}(x) = \sin(\pi x)/(\pi x)$. For discrete 30-second GPS samples ($\Delta t = 30$\,s, $N = T/\Delta t = 120$ samples), the discrete FIR high-pass filter response corresponds to a Dirichlet kernel $H(e^{j\omega \Delta t}) = 1 - \frac{1}{N}\frac{\sin(N\omega\Delta t/2)}{\sin(\omega\Delta t/2)}$.

To quantify how this symmetric boxcar filter responds to smooth diurnal variations, we expand the ambient background $\text{TEC}_0(t)$ in a Taylor series about time $t$:
\begin{equation}
    \text{TEC}_0(t') \approx \text{TEC}_0(t) + (t' - t)\frac{d\text{TEC}_0}{dt} + \frac{(t' - t)^2}{2}\frac{d^2\text{TEC}_0}{dt^2} + \mathcal{O}((t' - t)^3)
    \label{eq:taylor_tec}
\end{equation}
Integrating Equation~\eqref{eq:taylor_tec} over the symmetric window $[t - T/2, t + T/2]$, the odd derivative terms cancel, giving:
\begin{equation}
    \overline{\text{TEC}}_T(t) = \frac{1}{T} \int_{t - T/2}^{t + T/2} \text{TEC}_0(t') \, dt' \approx \text{TEC}_0(t) + \frac{T^2}{24} \frac{d^2\text{TEC}_0}{dt^2} + \mathcal{O}(T^4)
    \label{eq:taylor_mean}
\end{equation}
Therefore, the quiet diurnal baseline offset depends directly on the local second derivative (curvature) of TEC:
\begin{equation}
    \text{dTEC}_0(t) = \text{TEC}_0(t) - \overline{\text{TEC}}_T(t) \approx -\frac{T^2}{24} \frac{d^2\text{TEC}_0}{dt^2}
    \label{eq:diurnal_curvature}
\end{equation}
In morning local-time sectors (Australasia and East Asia near 00:00~UTC, i.e., 09:00--10:00~LT), rising solar elevation increases photoionization and produces positive curvature ($d^2\text{TEC}_0/dt^2 > 0$). Because this convex curve lies below its chord, Equation~\eqref{eq:diurnal_curvature} gives a negative quiet baseline before flare onset ($-0.93$\,TECU over Australia and $-0.99$\,TECU over Japan).

When a flare perturbation $\Delta\text{TEC}_{\text{flare}}(t)$ is added to this diurnal background, the detrended response is:
\begin{equation}
    \text{dTEC}(t) = \text{dTEC}_0(t) + \Delta\text{TEC}_{\text{flare}}(t) - \frac{1}{T}\int_{t - T/2}^{t + T/2} \Delta\text{TEC}_{\text{flare}}(t') \, dt'
    \label{eq:filter_superposition}
\end{equation}
Because the centered 60-minute window uses future measurements from $t$ to $t + 30$\,minutes, the filter is non-causal. During the 30 minutes before flare onset ($t \in [-30, 0]$\,minutes, 23:20--23:50~UTC), the forward half of the window already includes the upcoming flare surge while instantaneous $\text{TEC}(t)$ is still unperturbed, pulling $\text{dTEC}(t)$ downward. At flare peak ($t \approx +8\text{--}10$\,minutes, 23:58--00:00~UTC), EUV photoionization drives $\text{dTEC}$ to its positive peak ($+0.53$\,TECU in Australia, $+0.16$\,TECU in Japan). During recovery ($t \in [+20, +50]$\,minutes, 00:10--00:40~UTC), the trailing half $[t - 30, t]$ still holds the high flare values while instantaneous $\text{TEC}(t)$ has decayed, creating a deep negative overshoot ($-0.7$\,to $-2.4$\,TECU). Accounting for this filter response helps explain previously reported post-flare negative dTEC troughs, which have often been interpreted as physical plasma depletions, recombination troughs, or flare-launched traveling ionospheric disturbances \citep{Mendillo1974,Mitra1974,Tsurutani2005,Pawlowski2009,Ding2008,Liu2006,Nishimoto2023,Watanabe2021}.

To separate the flare-induced column ionization surge from the morning diurnal ramp, we compute the baseline-referenced differential perturbation:
\begin{equation}
    \Delta\text{dTEC}(\phi, \lambda, t) = \text{dTEC}(\phi, \lambda, t) - \text{dTEC}(\phi, \lambda, t_{\text{base}})
    \label{eq:delta_dtec}
\end{equation}
where $t_{\text{base}} = \text{23:50~UTC}$ is the pre-flare reference epoch just before soft X-ray onset. Equation~\eqref{eq:delta_dtec} gives a baseline-subtracted difference within the filtered domain; it does not invert $H(\omega)$ or recover the unfiltered absolute TEC enhancement. Because the centered 60-minute running mean spans $t \pm 30$\,minutes, the baseline at 23:50~UTC averages across 23:20--00:20~UTC and includes part of the flare rise and peak. As a result, this baseline is depressed by the filter, and $\Delta\text{dTEC}$ remains a high-pass filtered difference. To test sensitivity against unfiltered baselines, we also evaluated flare-excluded polynomial fits (interpolated across 23:30--01:30~UTC) and running-mean windows from $T = 30$ to $120$\,minutes (Section~\ref{sec:disc_filter}).

To compare regional enhancements with theoretical solar illumination geometry without point-sampling bias, spherical area-weighted integration of the solar zenith angle cosine was performed across defined regional domains:
\begin{equation}
    \langle\cos\chi\rangle = \frac{\iint_{\text{region}} \cos\chi(\phi, \lambda) \cos\phi \, d\phi \, d\lambda}{\iint_{\text{region}} \cos\phi \, d\phi \, d\lambda}
    \label{eq:spherical_sza}
\end{equation}
where $\phi$ is geographic latitude and $\lambda$ is geographic longitude.

\subsection{Ground-Based Ionosonde Network and Manual Scaling}
\label{sec:meth_ionosonde}

Calibrated vertical ionospheric soundings (at 5-minute cadence for 16 stations, 10-minute cadence at Davis [\texttt{DV76J}], and 15-minute cadence at Syowa [\texttt{SY469}]) were collected from the Australian Bureau of Meteorology Space Weather Services (BOM SWS) and the National Institute of Information and Communications Technology (NICT) World Data Center for Ionosphere and Space Weather, Japan, supplemented by the Global Ionospheric Radio Observatory (GIRO) DIDBase portal \citep{BOM_SWS,NICT_WDC,GIRO_DIDBase}. Coordinates, Altitude-Adjusted Corrected Geomagnetic coordinates (AACGM-v2), and solar illumination geometry for all 18 sounder stations at flare peak (23:58~UTC) are presented in Table~\ref{tab:stations}. At mesospheric $D$-region altitudes ($75\text{--}85$\,km), geometric Earth curvature places the grazing optical day/night terminator at a ground-equivalent zenith angle of $\chi \approx 98.7^\circ$, ensuring that all 18 stations in Table~\ref{tab:stations} ($\chi \le 90.0^\circ$) experienced direct lower-ionospheric solar illumination.

\begin{table}[htbp]
\centering
\caption{Geographic coordinates, Altitude-Adjusted Corrected Geomagnetic coordinates (AACGM-v2 at 300\,km altitude), and solar illumination parameters for the 18 ground-based ionosonde stations at the primary X8.1/X8.3 solar flare peak (23:58~UTC on 1 February 2026), ordered by increasing solar zenith angle ($\chi$).}
\label{tab:stations}
\footnotesize
\setlength{\tabcolsep}{3.5pt}
\begin{tabular}{llccccccc}
\toprule
\textbf{Station Name} & \textbf{URSI Code} & \textbf{Geog. Lat. [$^\circ$]} & \textbf{Geog. Lon. [$^\circ$]} & \textbf{AACGM Lat. [$^\circ$]} & \textbf{SZA $\chi$ [$^\circ$]} & \textbf{$\cos\chi$} & \textbf{Geographic Region} & \textbf{Operating Network} \\
\midrule
Niue Island      & \texttt{NI12L} & 19.08$^\circ$S & 169.93$^\circ$W & 21.2$^\circ$S & 6.21  & 0.994 & Pacific Ocean     & BOM SWS \\
Norfolk Island   & \texttt{NF22L} & 29.04$^\circ$S & 167.97$^\circ$E & 35.2$^\circ$S & 18.67 & 0.947 & Pacific Ocean     & BOM SWS \\
Brisbane         & \texttt{BR52O} & 27.53$^\circ$S & 152.92$^\circ$E & 36.8$^\circ$S & 30.23 & 0.864 & Australia         & BOM SWS \\
Townsville       & \texttt{TV52M} & 19.26$^\circ$S & 146.77$^\circ$E & 27.9$^\circ$S & 35.16 & 0.818 & Australia         & BOM SWS \\
Canberra         & \texttt{CB53N} & 35.31$^\circ$S & 149.01$^\circ$E & 45.2$^\circ$S & 35.74 & 0.812 & Australia         & BOM SWS \\
Hobart           & \texttt{HO54K} & 42.92$^\circ$S & 147.32$^\circ$E & 53.6$^\circ$S & 40.13 & 0.765 & Australia         & BOM SWS \\
Darwin           & \texttt{DW41K} & 12.45$^\circ$S & 130.95$^\circ$E & 21.4$^\circ$S & 51.17 & 0.627 & Australia         & BOM SWS \\
Perth (Mundaring) & \texttt{PR53J} & 31.95$^\circ$S & 115.86$^\circ$E & 42.1$^\circ$S & 62.52 & 0.461 & Australia         & BOM SWS \\
Learmonth        & \texttt{LM42B} & 22.24$^\circ$S & 114.10$^\circ$E & 32.4$^\circ$S & 65.23 & 0.419 & Australia         & BOM SWS \\
Casey            & \texttt{CS66J} & 66.28$^\circ$S & 110.53$^\circ$E & 80.4$^\circ$S & 67.50 & 0.383 & Antarctica        & BOM SWS \\
Kokubunji        & \texttt{TO535} & 35.71$^\circ$N & 139.49$^\circ$E & 26.8$^\circ$N & 67.60 & 0.381 & Japan             & NICT Japan \\
Okinawa          & \texttt{OK426} & 26.68$^\circ$N & 128.15$^\circ$E & 17.1$^\circ$N & 69.65 & 0.348 & Japan             & NICT Japan \\
Yamagawa         & \texttt{YG431} & 31.20$^\circ$N & 130.62$^\circ$E & 21.9$^\circ$N & 70.41 & 0.335 & Japan             & NICT Japan \\
Wakkanai         & \texttt{WK545} & 45.39$^\circ$N & 141.69$^\circ$E & 36.5$^\circ$N & 73.40 & 0.286 & Japan             & NICT Japan \\
Davis            & \texttt{DV76J} & 68.58$^\circ$S & 77.97$^\circ$E  & 76.8$^\circ$S & 79.53 & 0.182 & Antarctica        & BOM SWS \\
Cocos Island     & \texttt{CO71L} & 12.19$^\circ$S & 96.83$^\circ$E  & 22.5$^\circ$S & 83.57 & 0.112 & Indian Ocean      & BOM SWS \\
Mawson           & \texttt{MW67P} & 67.60$^\circ$S & 62.87$^\circ$E  & 73.3$^\circ$S & 84.96 & 0.088 & Antarctica        & BOM SWS \\
Syowa            & \texttt{SY469} & 69.00$^\circ$S & 39.58$^\circ$E  & 66.1$^\circ$S & 90.00 & 0.000 & Antarctica        & NICT Japan \\
\bottomrule
\end{tabular}
\vspace{1mm}
\par
\raggedright \footnotesize Note: Solar zenith angle ($\chi$) and $\cos\chi$ are evaluated for the flare maximum at 23:58~UTC with the subsolar point located at 17.3$^\circ$S, 176.2$^\circ$W at ground level. At mesospheric $D$-region altitudes ($75\text{--}85$\,km), geometric Earth curvature places the grazing optical day/night terminator at a ground-equivalent zenith angle of $\chi \approx 98.7^\circ$. AACGM-v2 coordinates are referenced to 300\,km altitude.
\end{table}

During strong absorption events, automated scaling tools (such as ARTIST) often struggle, occasionally misidentifying receiver noise, broadcast interference, or spread echoes as ionospheric traces, and at times confusing genuine $B$-condition absorption blackouts with instrument dropouts \citep{Barta2019,Jeong2018}. To avoid such autoscaling errors, all ionograms in this study were checked and scaled manually following URSI standards \citep{Jeong2018}. All scaling used the ordinary-mode minimum reflection frequency ($f_{\min} = f_{\min}\text{O}$) to prevent polarization bias, as the extraordinary mode suffers much stronger attenuation and disappears first. Where the extraordinary trace remained visible at higher frequencies, the ordinary trace was identified by its magneto-ionic splitting ($f_X - f_O \approx f_H/2 \approx 0.6\text{--}0.8$\,MHz) \citep{Davies1990,Jeong2018}. Digital sounders in both networks sweep from 1.0 to 16.0 or 20.0\,MHz in 90--120\,s. This sweep time introduces a minor 1--2\,minute intra-sweep offset across frequency, which lies within the $\pm 2.5$-minute ($\pm 5$-minute at Davis, $\pm 7.5$-minute at Syowa) resolution of each station's sounding cadence. Manual scaling gives an accuracy of $\pm 0.1$\,MHz for $f_{\min}$ and separates true $B$-condition blackouts reliably.

The 18 ionosondes in Table~\ref{tab:stations} include NICT Type-10C frequency-modulated continuous-wave (FMCW) chirp sounders across Japan and Syowa, along with BOM SWS pulse sounders: KEL Aerospace IPS-71 systems (5\,kW peak pulse power), a CADI sounder at Niue Island, and Lowell Digisonde DPS-4D instruments (300--600\,W peak pulse power with coherent pulse compression and beamforming) at Antarctic bases. Local radio frequency interference (RFI) also differs widely across stations: urban sites such as Kokubunji (Tokyo) and Brisbane experience higher MF/HF broadcast noise, giving higher quiet baselines ($f_{\min} \approx 4\text{--}5$\,MHz) than quiet, galactic-noise-limited Antarctic sites (Casey, Mawson; $f_{\min} \approx 2.5$\,MHz).

According to Appleton-Hartree magneto-ionic theory \citep{Davies1990}, the non-deviative absorption coefficient $\kappa(z)$ for a radio wave traversing the collisional $D$-region is expressed as:
\begin{equation}
    \kappa(z) = \frac{e^2}{2 \epsilon_0 m_e c} \frac{N_e(z) \nu_{en}(z)}{(\omega \pm \omega_L)^2 + \nu_{en}^2} \quad [\text{Np}\cdot\text{m}^{-1}]
    \label{eq:kappa}
\end{equation}
where $e$ is the elementary charge, $\epsilon_0$ is the permittivity of free space, $m_e$ is electron mass, $c$ is the speed of light, $\omega = 2\pi f$ is the wave angular frequency, $\omega_L = (e B / m_e) \cos\theta$ is the longitudinal electron gyrofrequency ($f_L = \omega_L/2\pi \approx 1.0\text{--}1.5$\,MHz), and $\nu_{en}(z)$ is the electron-neutral collision frequency. The plus ($+$) and minus ($-$) signs designate the ordinary (O) and extraordinary (X) propagation modes, respectively. For decameter sounder frequencies ($f \ge 2$\,MHz) outside polar regions, $(\omega + \omega_L)^2 \gg \nu_{en}^2$. For the ordinary mode, total two-way vertical attenuation $A(f)$ traversing the absorbing layer ($60\text{--}90$\,km) up and down is:
\begin{equation}
    A(f) \approx \frac{C_{\text{abs}}}{f^2} \int_{60\,\text{km}}^{90\,\text{km}} N_e(z) \nu_{en}(z) \, dz \quad [\text{dB}]
    \label{eq:tot_abs}
\end{equation}
where $C_{\text{abs}} = \frac{20 e^2}{4\pi^2 \epsilon_0 m_e c \ln(10)} \approx 2.34 \times 10^{-6}\,\text{dB}\cdot\text{m}^2\cdot\text{s}^{-1}$ in SI units for two-way vertical traversal ($1.17 \times 10^{-6}\,\text{dB}\cdot\text{m}^2\cdot\text{s}^{-1}$ for one-way) \citep{Davies1990}, with $f$ in Hz, $N_e$ in $\text{m}^{-3}$, $\nu_{en}$ in $\text{s}^{-1}$, and $z$ in $\text{m}$. A ground-based ionosonde detects a returned ionospheric echo only when the received signal power exceeds the receiver sensitivity threshold ($A(f_{\min}) = A_{\text{limit}}$, typically $40\text{--}50$\,dB). At that cutoff:
\begin{equation}
    f_{\min} = \sqrt{\frac{C_{\text{abs}}}{A_{\text{limit}}} \int_{60\,\text{km}}^{90\,\text{km}} N_e(z) \nu_{en}(z) \, dz} \propto \sqrt{\int N_e(z) \nu_{en}(z) \, dz}
    \label{eq:fmin_scaling}
\end{equation}
Under classical Chapman photochemical equilibrium \citep{Chapman1931,Davies1990}, the electron production rate at the layer peak scales as $q_0 \propto \cos\chi$. Balancing photoionization with dissociative recombination ($q = \alpha_{\text{eff}} N_e^2$) yields peak electron densities proportional to $(\cos\chi)^{0.5}$. Because non-deviative absorption along the vertical sounding path integrates this profile, $A \propto \int N_e \nu_{en} dz \propto (\cos\chi)^{0.5}$.

Because absorption depends inversely on frequency squared ($A \propto f^{-2}$, Equation~\eqref{eq:tot_abs}), the physical absorption increment at the detection threshold $A_{\text{limit}}$ is proportional to the difference of squares:
\begin{equation}
    \Delta(f_{\min}^2) = f_{\min,\text{event}}^2 - f_{\min,\text{base}}^2 = \frac{C_{\text{abs}}}{A_{\text{limit}}} \Delta \left( \int_{60\,\text{km}}^{90\,\text{km}} N_e(z) \nu_{en}(z) \, dz \right) \propto (\cos\chi)^n
    \label{eq:fmin_sq_scaling}
\end{equation}
where $n \approx 0.5\text{--}0.6$ under Chapman theory \citep{Chapman1931,Davies1990,Buzas2023,Barta2019}. In addition, when height integration over realistic neutral atmospheres and minor negative-ion attachment processes are included, the net frequency difference in $f_{\min}$ conforms to the widely adopted empirical power-law:
\begin{equation}
    \Delta f_{\min}(\chi) = f_{\min,\text{event}} - f_{\min,\text{base}} = A_0 (\cos \chi)^p
    \label{eq:chapman_power_law}
\end{equation}
where $A_0$ is the subsolar enhancement and $p$ is the empirical Chapman exponent, theoretically predicted to fall within $p \approx 0.25\text{--}0.33$ for non-deviative absorption \citep{Chapman1931,Davies1990,Buzas2023,Barta2019}. While linear frequency subtraction $\Delta f_{\min}$ is standard in empirical literature, evaluating $\Delta(f_{\min}^2)$ alongside $\Delta f_{\min}$ provides a more direct, physically grounded assessment of layer optical depth by isolating the pure collisional absorption integral from baseline noise floors.

\subsection{Operational NOAA D-RAP 2.0 Model Formulation and Data Ingestion}
\label{sec:meth_drap}

NOAA SWPC D-RAP 2.0 provides continuous global nowcasts of HF radio absorption caused by solar X-ray flares and solar energetic proton events \citep{Sauer2008,SWPC_DRAP,Fiori2022,Fiori2020}. In operational NOAA SWPC specifications, the Highest Affected Frequency (HAF) is defined as the frequency suffering 1.0\,dB vertical absorption along a vertical two-way (ground--ionosphere--ground round-trip) path \citep{SWPC_DRAP}. The operational model estimates absorption across the HF band using the empirical frequency dependence:
\begin{equation}
    A(f) = 1.0 \cdot \left(\frac{\text{HAF}}{f}\right)^{1.5} \quad [\text{dB}] \iff f(A) = \text{HAF} \cdot A^{-2/3} \quad [\text{MHz}]
    \label{eq:drap_abs_freq}
\end{equation}
Whereas high-frequency approximations to magneto-ionic theory assume an $f^{-2.0}$ dependence under the condition $(\omega \pm \omega_L)^2 \gg \nu_{en}^2$, empirical fits to riometer absorption and oblique HF circuits in the lower $D$-region ($60\text{--}75$\,km, where $\nu_{en}$ cannot be neglected) led \citet{Stonehocker1970} and operational NOAA SWPC formulations \citep{Sauer2008,SWPC_DRAP,Fiori2020} to adopt an effective inverse-frequency exponent of $-1.5$. Because NOAA SWPC defines HAF as experiencing 1.0\,dB of attenuation along a vertical two-way (ground--ionosphere--ground) path \citep{SWPC_DRAP}, Equation~\eqref{eq:drap_abs_freq} directly describes two-way vertical attenuation in the exact round-trip geometry sampled by ground ionosondes. Inverting Equation~\eqref{eq:drap_abs_freq} for a $45$\,dB two-way sounder detection limit therefore yields a single self-consistent predicted extinction frequency of $f_{\text{pred}}(45\,\text{dB}) = \text{HAF}\cdot(45)^{-2/3} \approx 0.0791\,\text{HAF} \approx 2.70$\,MHz at the subsolar point ($\text{HAF}_0 \approx 34.1\text{--}34.2$\,MHz; spanning $2.52\text{--}2.92$\,MHz across $40\text{--}50$\,dB).

D-RAP determines the subsolar HAF directly from operational 1-minute GOES 0.1--0.8\,nm soft X-ray flux $\Phi_{\text{XRS-B}}$ \citep{Sauer2008}:
\begin{equation}
    \text{HAF}_{\text{subsolar}} = 10 \cdot \log_{10}\left[\Phi_{\text{XRS-B}}\,(\text{W}\cdot\text{m}^{-2})\right] + 65 \quad [\text{MHz}]
    \label{eq:haf_subsolar}
\end{equation}
For the peak of the X8.1/X8.3 flare ($\Phi = 8.31 \times 10^{-4}\,\text{W}\cdot\text{m}^{-2}$ in 1-second cadence; $8.11 \times 10^{-4}\,\text{W}\cdot\text{m}^{-2}$ in operational 1-minute data), Equation~\eqref{eq:haf_subsolar} yields $\text{HAF}_{\text{subsolar}} = 34.20$\,MHz at the 1-second maximum and $34.09$\,MHz (rounded to $34.1$\,MHz) in operational 1-minute NOAA NCEI D-RAP grids. Across the sunlit hemisphere, D-RAP scales HAF with solar zenith angle $\chi$ as:
\begin{equation}
    \text{HAF}(\chi) = \text{HAF}_{\text{subsolar}} \cdot (\cos \chi)^{0.75} \quad [\text{MHz}] \quad (\chi < 90^\circ)
    \label{eq:haf_sza}
\end{equation}
Combining Equations~\eqref{eq:drap_abs_freq} and \eqref{eq:haf_sza} indicates that D-RAP non-deviative absorption scales with solar zenith angle as:
\begin{equation}
    A(\chi) \propto [\text{HAF}(\chi)]^{1.5} \propto [(\cos \chi)^{0.75}]^{1.5} = (\cos \chi)^{1.125}
    \label{eq:drap_abs_sza}
\end{equation}
This empirical exponent of 1.125 decreases considerably more rapidly toward grazing incidence than theoretical Chapman photoionization scaling ($A(\chi) \propto (\cos\chi)^{0.5} \implies f_{\min} \propto (\cos\chi)^{0.25\text{--}0.33}$) \citep{Chapman1931,Davies1990}. In addition, D-RAP assumes instantaneous photochemical equilibrium ($\tau = 0$), omitting lower-ionospheric chemical sluggishness ($\tau_{\text{eff}} \approx [2\alpha_{\text{eff}} N_e]^{-1}$) \citep{Appleton1953,Mitra1974}.

A total of 144 one-minute operational netCDF grids were obtained from the NOAA National Centers for Environmental Information archive covering the interval 2026-02-01 23:00~UTC to 2026-02-02 01:30~UTC. Bilinear spatial interpolation and exact solar zenith angle computations were conducted at each ionosonde location at 1-minute cadence.

\section{Results and Analysis}
\label{sec:results}

\subsection{Solar Flare Radiative Dynamics and Multi-Wavelength Ionospheric Drivers}
\label{sec:res_solar}

Figure~\ref{fig:solar_forcing} shows the multi-wavelength solar irradiance driving the 1--2 February 2026 flare sequence and its partitioning across the upper atmosphere. Solar flares emit across a wide wavelength range, and photons at each wavelength penetrate to characteristic altitudes set by neutral gas densities and photoionization cross-sections \citep{Rishbeth1969,Mitra1974,Davies1990}. Together, these coordinated spaceborne and ground-based measurements separate the radiative drivers of lower-ionospheric radio absorption from those driving topside column density increases.

\subsubsection{Soft X-Ray Radiative Dynamics and Operational Absorption Drivers}
NOAA GOES-18 EXIS/XRS observations recorded a rapid, steep irradiance increase across both operational X-ray channels (Figure~\ref{fig:solar_forcing}a). The soft X-ray flux in the XRS-B ($0.1\text{--}0.8$\,nm) channel increased by nearly two orders of magnitude from a pre-flare background of $1.15 \times 10^{-5}\,\text{W}\cdot\text{m}^{-2}$ at flare onset (23:38~UTC; $6.55 \times 10^{-6}\,\text{W}\cdot\text{m}^{-2}$ at 23:20~UTC) to an instantaneous primary peak of $8.31 \times 10^{-4}\,\text{W}\cdot\text{m}^{-2}$ at 23:57:49~UTC (cataloged as an X8.1 flare in 1-minute operational averages and reaching X8.3 in 1-second science cadence; Table~\ref{tab:major_flares}). The harder XRS-A ($0.05\text{--}0.4$\,nm) channel exhibited an even steeper rise, increasing by a factor of $\sim 540$ relative to the 23:20~UTC quiet baseline ($6.44 \times 10^{-7}$ to $3.46 \times 10^{-4}\,\text{W}\cdot\text{m}^{-2}$). The hard-to-soft X-ray flux ratio ($F_{\text{hard}} / F_{\text{soft}}$) rose strongly during the impulsive phase, reflecting spectral hardening and coronal plasma heating above $25\text{--}30$\,MK \citep{Fletcher2011,Machol2020}. Following the primary eruption, a secondary X2.9 flare occurred at 00:36~UTC on 2 February 2026, re-energizing the lower ionosphere during the primary recovery phase.

Here, the soft X-ray irradiance ($0.1\text{--}0.8$\,nm) is the sole operational input to the NOAA SWPC D-Region Absorption Prediction (D-RAP 2.0) model (Equation~\eqref{eq:haf_subsolar}) \citep{Sauer2008}. Photons with wavelengths $\lambda < 1.0$\,nm possess energies ($h\nu > 1.2$\,keV) sufficient to penetrate deep into the collisional mesosphere ($D$-region, altitudes $60\text{--}90$\,km), where they photoionize core inner-shell electrons of neutral molecular nitrogen ($\text{N}_2$) and oxygen ($\text{O}_2$) and initiate secondary Auger electron impact ionization cascades \citep{Mitra1974,Curto2020,Barta2019,Buzas2023}. Because the neutral atmospheric density in the mesosphere is high ($10^{20}\text{--}10^{21}\,\text{m}^{-3}$), free electrons experience intense momentum-transfer collisions with neutrals at frequencies of $\nu_{en} \approx 10^6\text{--}10^7\,\text{s}^{-1}$. This sudden surge in collisional plasma density drives the severe non-deviative HF attenuation and complete shortwave fadeout ($B$-condition blackout) captured across our 18 ground-based ionosondes.

The time derivative of the soft X-ray flux, $d(\text{XRS-B})/dt$ (evaluated in units of $10^{-6}\,\text{W}\cdot\text{m}^{-2}\cdot\text{s}^{-1}$), quantifies the temporal irradiance growth rate (Figure~\ref{fig:solar_forcing}b). Applying a centered 15-second smoothing and central finite difference to the 1-second calibrated XRS-B series preserves phase alignment; the derivative peaks at 23:55:10~UTC ($6.39 \times 10^{-6}\,\text{W}\cdot\text{m}^{-2}\cdot\text{s}^{-1}$, $\sim 2.6$\,minutes before peak flux) and crosses zero right at the primary soft X-ray maximum.

In the lower ionosphere, several ground-based sounders in the intermediate illumination regime (Okinawa, Yamagawa, and Kokubunji at $\chi \approx 68^\circ\text{--}70^\circ$) recorded peak $\Delta f_{\min}$ enhancements at the 23:55~UTC sounding epoch. This discrete timestamp does not indicate an unphysical lead of ionospheric electron density ahead of the solar ionizing flux, nor does it require invoking non-thermal hard X-ray ($>20$\,keV) drivers, whose ionization yield in the mid-latitude daytime $D$-region is orders of magnitude smaller than that of soft X-rays. Lower-ionospheric ionization is driven directly by soft X-rays ($0.1\text{--}0.8$\,nm), and the 23:55~UTC observation is an artifact of operational sampling cadence: the 5-minute sounding schedule imposes an intrinsic $\pm 2.5$-minute discretization window, wherein the 23:55~UTC sweep (starting at 23:55 and sweeping across 90--120 seconds through 23:57~UTC) sampled the steepest part of the impulsive rise immediately before the 23:57:49~UTC peak.

\subsubsection{Spectrally Resolved Coronal and Chromospheric EUV Emissions}
Figures~\ref{fig:solar_forcing}c and \ref{fig:solar_forcing}d show spectrally resolved Extreme Ultraviolet (EUV) line irradiances from the SDO/EVE MEGS-B instrument \citep{Woods2012,Chamberlin2007} and NOAA GOES-18 EXIS/EUVS \citep{Machol2020}. Hot coronal flare-loop lines (Figure~\ref{fig:solar_forcing}c), including Fe~XXII (84.56\,nm, $\sim 12.0$\,MK), Fe~XX (38.42\,nm, $\sim 10.0$\,MK), and Fe~XVI (33.54\,nm, $\sim 2.5$\,MK), peaked near the GOES soft X-ray maximum. Photoionization in the lower thermosphere and $E$-region (90--130\,km) is driven mainly by short soft X-rays (1--10\,nm) and EUV radiation $<30$\,nm, together with H~I Ly-$\beta$ (102.57\,nm) \citep{SolomonQian2005,Watanabe2021}. Coronal EUV lines at 33--85\,nm have large absorption cross-sections in atomic oxygen and molecular nitrogen and deposit energy higher up, in the upper $E$- and bottomside $F_1$-region.

Cooler chromospheric and transition-region lines (Figure~\ref{fig:solar_forcing}d)—such as C~III (97.70\,nm, $\sim 0.06$\,MK), He~I (58.43\,nm, $\sim 0.03$\,MK), H~I Ly-$\gamma$ (97.25\,nm), and GOES-18 He~II (30.4\,nm)—come from dense flare ribbons heated by precipitating electron beams and thermal conduction \citep{Qian2011,Woods2012}. These longer EUV emissions ($30\text{--}105$\,nm) are strongly absorbed by atomic oxygen ($\text{O}$) in the thermosphere ($150\text{--}300$\,km) near the $F_2$ electron density peak ($h_m F_2 \approx 250\text{--}350$\,km) \citep{Donnelly1971,Qian2010}. Because Total Electron Content (Equation~\eqref{eq:tec_def}) integrates electron density over altitude and is dominated by the $F$-region peak, these chromospheric and transition-region EUV lines directly drive the prompt Sudden Increase of Total Electron Content (SITEC) observed in our ISEE GNSS dTEC maps (baseline-subtracted surges of $+1.15$\,TECU over Japan and $+1.47$\,TECU over Australia, with a raw unclipped maximum of $+2.19$\,TECU in the South Pacific).

\subsubsection{Synthesis: Altitude-Stratified Vertical Coupling}
\begin{figure}[htbp]
\centering
\includegraphics[width=0.95\textwidth]{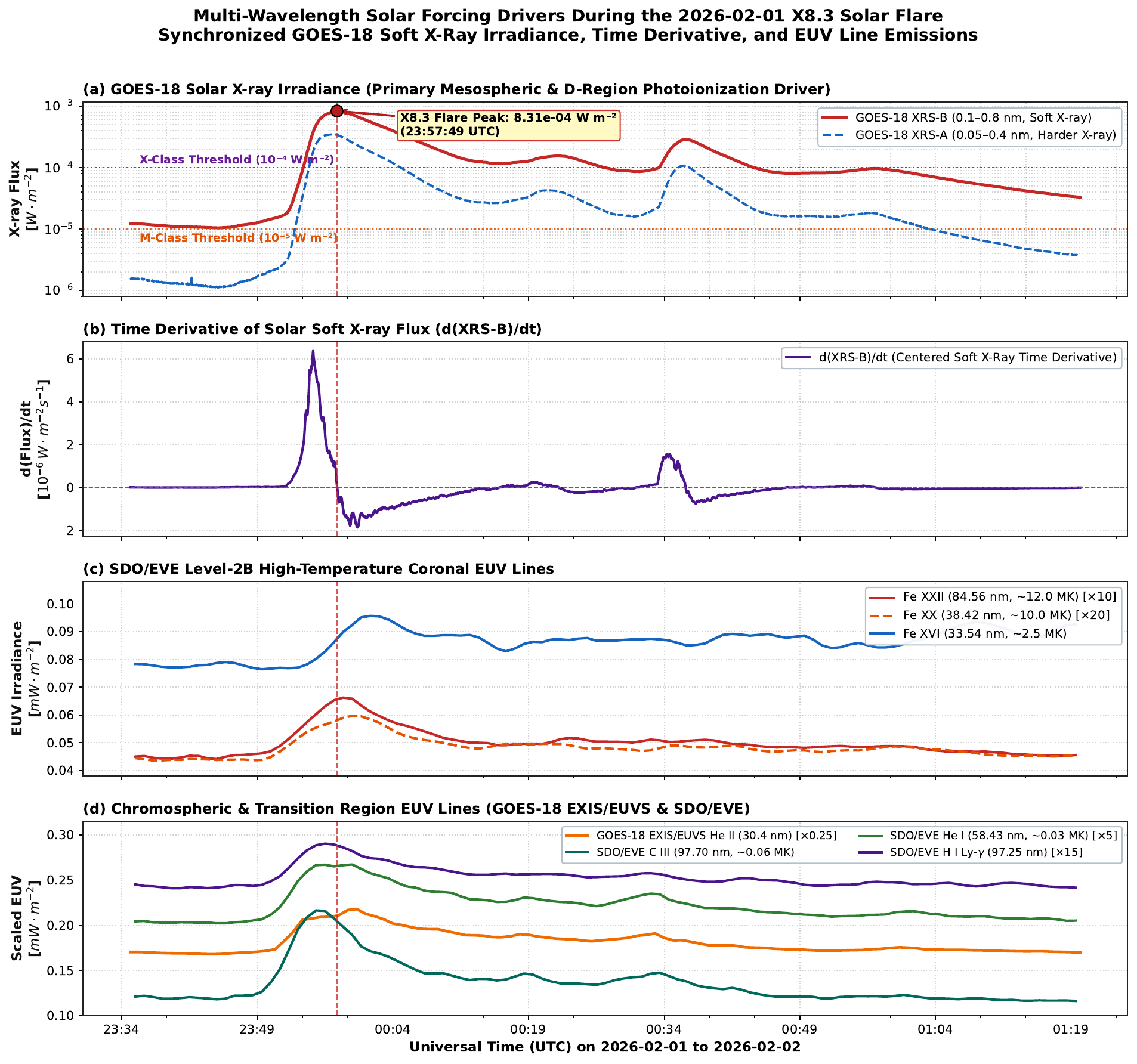}
\caption{Multi-wavelength solar forcing drivers during the 1--2 February 2026 X-class flare sequence: (a) NOAA GOES-18 EXIS soft X-ray irradiance in the operational XRS-B ($0.1\text{--}0.8$\,nm, solid red curve) and XRS-A ($0.05\text{--}0.4$\,nm, dashed blue curve) passbands (1-second science cadence), capturing the primary X8.3 peak at 23:57:49~UTC and secondary X2.9 eruption at 00:36~UTC; (b) Centered time derivative of soft X-ray flux ($d(\text{XRS-B})/dt$, purple curve, left axis, units $10^{-6}\,\text{W}\cdot\text{m}^{-2}\cdot\text{s}^{-1}$), peaking at 23:55:10~UTC and crossing zero right at the primary X8.3 peak; (c) SDO/EVE Level-2B coronal EUV emission lines: Fe~XXII (84.56\,nm, $\sim 12.0$\,MK, red curve, $[\times 10]$), Fe~XX (38.42\,nm, $\sim 10.0$\,MK, orange dashed curve, $[\times 20]$), and Fe~XVI (33.54\,nm, $\sim 2.5$\,MK, blue curve); and (d) Chromospheric and transition-region lines: NOAA GOES-18 EXIS/EUVS He~II (30.4\,nm, orange curve, $[\times 0.25]$), SDO/EVE Level-2B C~III (97.70\,nm, dark teal curve), He~I (58.43\,nm, green curve, $[\times 5]$), and H~I Ly-$\gamma$ (97.25\,nm, purple curve, $[\times 15]$). Vertical dashed lines mark flare peak and secondary eruption epochs.\label{fig:solar_forcing}}
\end{figure}

Figure~\ref{fig:solar_forcing} summarizes how the upper atmosphere separates solar flare radiation by wavelength and altitude:
\begin{enumerate}
    \item \emph{Mesosphere ($60\text{--}90$\,km, $D$-region)}: Driven by soft X-rays ($0.1\text{--}0.8$\,nm, Panel~a), causing strong non-deviative HF attenuation, elevated $f_{\min}$, and complete blackouts monitored by the 18 ionosondes and modeled by NOAA D-RAP 2.0.
    \item \emph{Lower Thermosphere ($90\text{--}130$\,km, $E$-region)}: Driven by short soft X-rays ($1\text{--}10$\,nm), EUV radiation $<30$\,nm, and Ly-$\beta$ (102.57\,nm) \citep{SolomonQian2005,Watanabe2021}, raising daytime conductivity and base plasma frequencies.
    \item \emph{Upper Thermosphere ($150\text{--}350$\,km, $F$-region)}: Driven by chromospheric and transition-region EUV lines ($30\text{--}105$\,nm, Panel~d), ionizing atomic oxygen and producing the prompt daytime SITEC observed by GNSS networks.
\end{enumerate}
This spectral separation explains why NOAA D-RAP can model mesospheric radio absorption from soft X-rays alone, whereas topside TEC surges that affect GNSS signals must also be tracked using EUV irradiance.

\subsection{Global Synoptic Detrended TEC Evolution and SITEC Surge}
\label{sec:res_dtec}

\begin{figure}[htbp]
\centering
\includegraphics[width=0.98\textwidth]{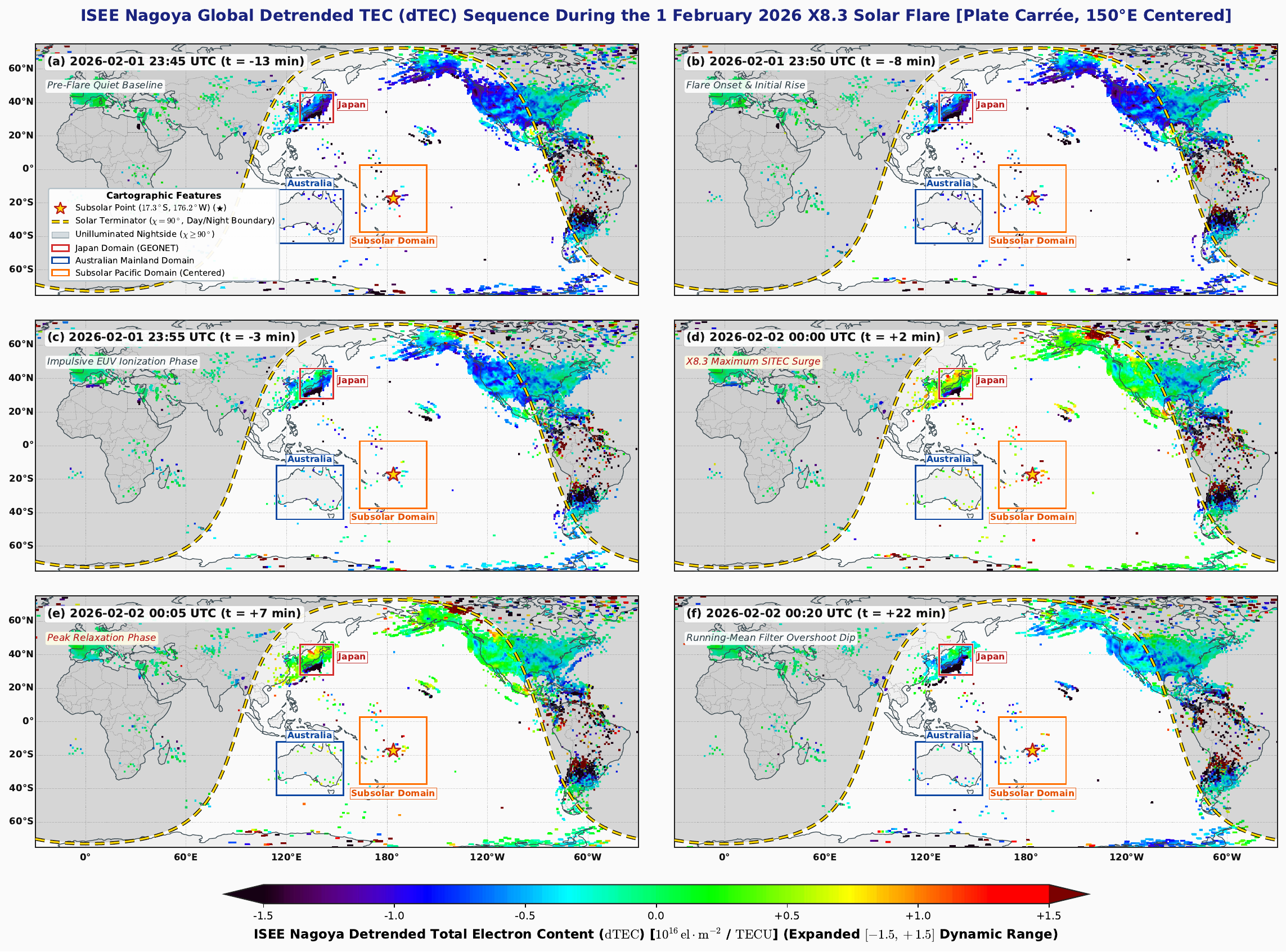}
\caption{Global synoptic evolution of native ISEE Nagoya Detrended Total Electron Content (dTEC) perturbation maps ($0.25^\circ \times 0.25^\circ$ grid, Plate Carr\'ee projection centered at $150^\circ$E) across six 5-minute epochs during the 1--2 February 2026 X8.1/X8.3 solar flare: (a) 23:45~UTC (pre-flare baseline); (b) 23:50~UTC (flare onset); (c) 23:55~UTC (impulsive EUV surge); (d) 00:00~UTC (peak SITEC surge); (e) 00:05~UTC (relaxation phase); and (f) 00:20~UTC (post-flare filter overshoot). Overlaid cartographic features mark the subsolar point ($\star$ at $17.3^\circ$S, $176.2^\circ$W), solar terminator (yellow dashed curve, $\chi = 90^\circ$), nightshade boundary, and regional analysis polygons for Japan (red box), Australia (blue box), and the subsolar South Pacific (orange box). The color scale spans $[-1.5, +1.5]$\,TECU.\label{fig:dtec_synoptic}}
\end{figure}

Figure~\ref{fig:dtec_synoptic} shows global Detrended TEC across six 5-minute epochs from the native ISEE Nagoya NetCDF grids, plotted in Plate Carr\'ee projection centered at $150^\circ$E with the subsolar point ($\star$), day/night terminator ($\chi = 90^\circ$), and regional borders overlaid. Three regional domains are analyzed: Japan ($128^\circ\text{--}148^\circ$E, $28^\circ\text{--}46^\circ$N, red box), Australia ($114^\circ\text{--}154^\circ$E, $44^\circ\text{--}12^\circ$S, blue box), and the subsolar South Pacific ($35^\circ\text{S--}5^\circ\text{N}, 180^\circ\text{--}145^\circ\text{W}$ for statistical extraction; enclosed within a $40^\circ \times 40^\circ$ map box centered at $17.3^\circ$S, $176.2^\circ$W, orange box). Before the flare at 23:45--23:50~UTC (Panels a--b), the ionosphere was quiet. Across sunlit East Asia and Australasia, morning photoionization (08:58~LT in Japan, 09:58~LT in Eastern Australia) drove a steady upward diurnal trend in background TEC ($d\text{TEC}/dt > 0$). Under the centered 60-minute running-mean filter, this morning ramp produced negative pre-flare baselines of $-0.986$\,TECU over Japan, $-0.926$\,TECU over Australia, and $-1.056$\,TECU in the South Pacific subsolar domain (Table~\ref{tab:regional_stats}).

At 23:55~UTC (Panel c), about 2.8 minutes before the soft X-ray peak, the 5-minute NetCDF grids show a rapid early rise across all sunlit sectors: relative to 23:50~UTC, regional mean dTEC increased by $\Delta\text{dTEC} = +0.361$\,TECU over Japan, $+0.547$\,TECU over Australia, and $+0.671$\,TECU in the South Pacific (Table~\ref{tab:regional_stats}). This early rise matches the soft X-ray derivative peak ($d(\text{XRS-B})/dt$ at 23:55:10~UTC; Figure~\ref{fig:solar_forcing}b), showing that thermospheric EUV ionization ramps up during the impulsive phase.

At 00:00~UTC (Panel d), roughly two minutes after the flare peak, a strong positive SITEC increase covered the sunlit dayside hemisphere \citep{Tsurutani2005,Pawlowski2009,Yasyukevich2018}. GEONET receivers across Japan (spherical area-weighted mean solar zenith angle $\langle\chi\rangle = 68.9^\circ$, $\langle\cos\chi\rangle = 0.359$) reached a raw mean dTEC of $+0.163$\,TECU (pre-flare $-0.986$\,TECU), giving a cell-by-cell baseline-subtracted surge of $\Delta\text{dTEC} = +1.152$\,TECU (median $+1.160$\,TECU, 90th percentile $+1.507$\,TECU, and raw maxima up to $+1.399$\,TECU across 3,912 valid cells at 00:00~UTC). Over mainland Australia ($\langle\chi\rangle = 47.2^\circ$, $\langle\cos\chi\rangle = 0.668$), raw mean dTEC reached $+0.528$\,TECU (pre-flare $-0.926$\,TECU), giving a cell-by-cell net surge of $\Delta\text{dTEC} = +1.471$\,TECU (median $+1.539$\,TECU, 90th percentile $+1.848$\,TECU, raw peak $+1.084$\,TECU, and localized net surge peak up to $+2.01$\,TECU across 750 valid cells).

In the South Pacific subsolar domain ($\langle\chi\rangle \approx 18.5^\circ$, $\langle\cos\chi\rangle \approx 0.948$), where data coverage is provided by 8 isolated island receivers (466 valid grid cells at 00:00~UTC; 368--601 across the 6-hour sequence), the native 32-bit floating-point data reveal an unclipped peak raw dTEC of $+2.186$\,TECU, with a regional mean baseline-subtracted surge of $+1.757$\,TECU (median $+1.830$\,TECU, 90th percentile $+2.331$\,TECU, and net localized surge peak reaching $+2.49$\,TECU). Using native NetCDF data is essential here because the standard fixed-palette web plots saturate above $+0.40$\,TECU. By comparison, North America ($25^\circ\text{--}50^\circ$N, $125^\circ\text{--}70^\circ$W; spanning 16:00~PST grazing sunlight in the west to post-sunset darkness in the east, with raw mean dTEC $-0.173$\,TECU and apparent net surge $+0.417$\,TECU) and twilight/nightside Europe ($-0.007$\,TECU) showed no dayside-wide SITEC enhancement.

Over the next 40 minutes (Figure~\ref{fig:dtec_synoptic}e--f), the excess ionization decayed as flare radiation declined. At 00:05~UTC (Panel e), mean dTEC dropped toward $+0.04$\,TECU over Japan and $+0.18$\,TECU over Australia. By 00:20~UTC (Panel f), both regions turned negative (Japan: $-1.197$\,TECU; Australia: $-0.510$\,TECU) due to the running-mean filter overshoot, before returning toward baseline values by 00:30--00:40~UTC. Regional metrics across key epochs are listed in Table~\ref{tab:regional_stats}.

\begin{table}[htbp]
\centering
\caption{Regional Detrended Total Electron Content (dTEC) statistical metrics across synoptic epochs during the 1--2 February 2026 X8.1/X8.3 solar flare, extracted from native 32-bit floating-point ISEE Nagoya NetCDF global perturbation grids ($0.25^\circ \times 0.25^\circ$ resolution).}
\label{tab:regional_stats}
\footnotesize
\setlength{\tabcolsep}{3.2pt}
\begin{tabular}{lcccccccccc}
\toprule
\multirow{2}{*}{\textbf{Epoch Identifier}} & \multirow{2}{*}{\textbf{Time [UTC]}} & \multirow{2}{*}{\textbf{$\Delta t$ [min]}} & \multicolumn{2}{c}{\textbf{Japan Sector}} & \multicolumn{2}{c}{\textbf{Australia Sector}} & \multicolumn{2}{c}{\textbf{South Pacific (Subsolar)}} & \textbf{North America} & \textbf{Europe} \\
\cmidrule(lr){4-5} \cmidrule(lr){6-7} \cmidrule(lr){8-9} \cmidrule(lr){10-10} \cmidrule(lr){11-11}
& & & Mean & Max & Mean & Max & Mean & Max & Mean & Mean \\
\midrule
\texttt{202602012350} & 23:50 & $-8$  & $-0.986$ & $-0.222$ & $-0.926$ & $-0.435$ & $-1.056$ & $+0.069$ & $-0.589$ & $-0.061$ \\
\texttt{202602012355} & 23:55 & $-3$  & $-0.628$ & $+0.447$ & $-0.388$ & $+0.191$ & $-0.542$ & $+0.771$ & $-0.469$ & $-0.101$ \\
\texttt{202602020000} & 00:00 & $+2$  & $+0.163$ & $+1.399$ & $+0.528$ & $+1.084$ & $+0.772$ & $+2.186$ & $-0.173$ & $-0.105$ \\
\texttt{202602020010} & 00:10 & $+12$ & $-0.509$ & $+1.006$ & $-0.077$ & $+0.602$ & $+0.128$ & $+1.810$ & $-0.246$ & $-0.099$ \\
\texttt{202602020020} & 00:20 & $+22$ & $-1.197$ & $+0.401$ & $-0.510$ & $+0.059$ & $-0.186$ & $+1.075$ & $-0.347$ & $-0.086$ \\
\texttt{202602020030} & 00:30 & $+32$ & $-1.803$ & $+0.677$ & $-0.795$ & $+0.436$ & $-0.317$ & $+1.080$ & $-0.336$ & $-0.095$ \\
\texttt{202602020040} & 00:40 & $+42$ & $-1.180$ & $+1.169$ & $-0.648$ & $+1.069$ & $+0.236$ & $+4.685$ & $-0.250$ & $-0.072$ \\
\bottomrule
\end{tabular}
\vspace{1mm}
\par
\raggedright \footnotesize Note: All values are in TECU ($10^{16}\,\text{el}\cdot\text{m}^{-2}$). $\Delta t$ indicates elapsed time relative to the 23:57:49~UTC soft X-ray peak. Pre-flare negative baselines at 23:50~UTC reflect morning local-time diurnal ramping integrated by the centered 60-minute running-mean filter. Net baseline-subtracted surges at 00:00~UTC are reported both as the difference of regional means ($\Delta\langle\text{dTEC}\rangle = \langle\text{dTEC}_{\text{peak}}\rangle - \langle\text{dTEC}_{\text{base}}\rangle$: $+1.149$\,TECU for Japan, $+1.454$\,TECU for Australia, $+1.828$\,TECU for South Pacific) and as the mean of the cell-by-cell differential grid ($\langle\Delta\text{dTEC}_{i,j}\rangle$ over common sounding nodes: $+1.152$\,TECU for Japan [3,714--3,912 valid cells], $+1.471$\,TECU for Australia [730--750 cells], and $+1.757$\,TECU for South Pacific [416--466 cells across 8 island receivers, with unclipped raw localized maximum of $+2.186$\,TECU and net surge maximum of $+2.49$\,TECU]). The localized South Pacific grid maximum of $+4.685$\,TECU at 00:40~UTC reflects sparse island-arc cells immediately after the secondary X2.9 eruption (00:36~UTC). North America spans the late-afternoon to post-sunset transition sector (16:00~PST at its western margin), and Europe represents the dawn/twilight sector.
\end{table}

\begin{figure}[htbp]
\centering
\includegraphics[width=0.95\textwidth]{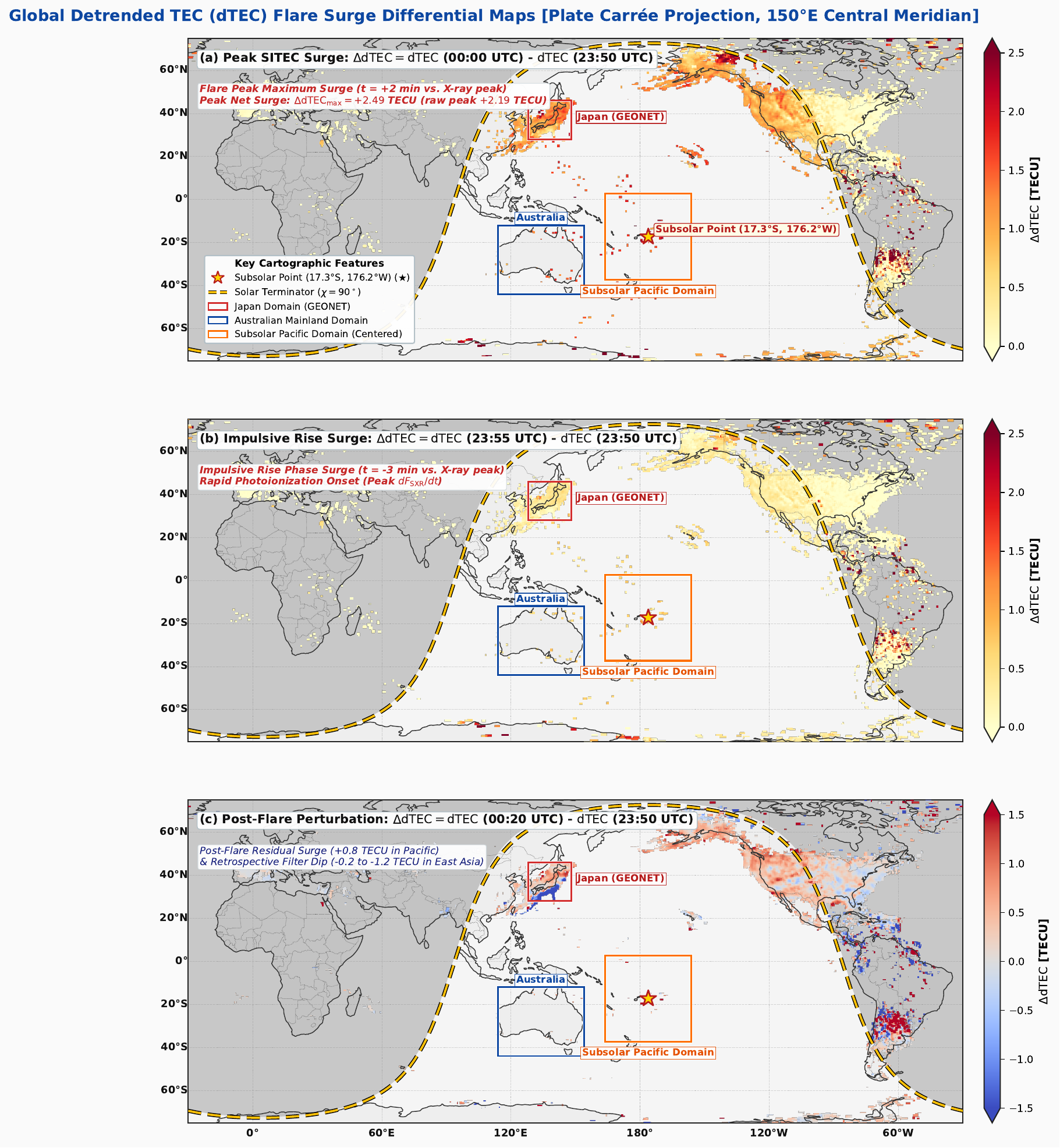}
\caption{Pure SITEC flare surge differential maps ($\Delta\text{dTEC} = \text{dTEC}(t) - \text{dTEC}(\text{23:50~UTC})$) derived from native 32-bit NetCDF grids in Plate Carr\'ee projection centered at $150^\circ$E: (a) Peak SITEC surge at 00:00~UTC ($t = +2$\,min relative to soft X-ray peak, unified color scale $0.0\text{--}2.5$\,TECU); (b) Impulsive rise phase at 23:55~UTC ($t = -3$\,min, unified color scale $0.0\text{--}2.5$\,TECU); and (c) Post-flare perturbation at 00:20~UTC ($t = +22$\,min, diverging color scale $-1.5\text{ to }+1.5$\,TECU). Overlaid annotations denote the subsolar point ($\star$), day/night solar terminator (dashed curve, $\chi = 90^\circ$), nightshade boundary, and regional analysis domains for Japan (red), Australia (blue), and the subsolar South Pacific (orange).\label{fig:dtec_differential}}
\end{figure}

To separate the flare-induced TEC change from background diurnal trends, Figure~\ref{fig:dtec_differential} shows differential maps ($\Delta\text{dTEC}(\phi, \lambda, t) = \text{dTEC}(\phi, \lambda, t) - \text{dTEC}(\phi, \lambda, \text{23:50~UTC})$) at three key times. At 00:00~UTC ($t = +2$\,min, Panel a), positive $\Delta\text{dTEC}$ covers the sunlit western Pacific, Australasia, and East Asia, reaching $+1.5\text{--}+2.2$\,TECU over island stations and tapering toward the terminator ($\chi = 90^\circ$). At 23:55~UTC ($t = -3$\,min, Panel b), enhancements of $+0.3$ to $+0.8$\,TECU (up to $+1.3$\,TECU locally) are already present across the dayside, showing that EUV ionization builds rapidly during the impulsive phase. By 00:20~UTC ($t = +22$\,min, Panel c), residual positive enhancements ($+0.5$ to $+1.0$\,TECU) remain in the subsolar Pacific while negative overshoot artifacts ($-0.2$ to $-1.2$\,TECU) appear over Japan and East Asia from the centered 60-minute running-mean filter. On the nightside, $\Delta\text{dTEC}$ remains near zero in all three panels, indicating that the TEC perturbation is driven by direct solar photoionization.

\subsection{Regional GEONET SITEC Surge vs. Co-Located NICT Bottomside Sounders}
\label{sec:res_dtec_japan}

\begin{figure}[htbp]
\centering
\includegraphics[width=0.98\textwidth]{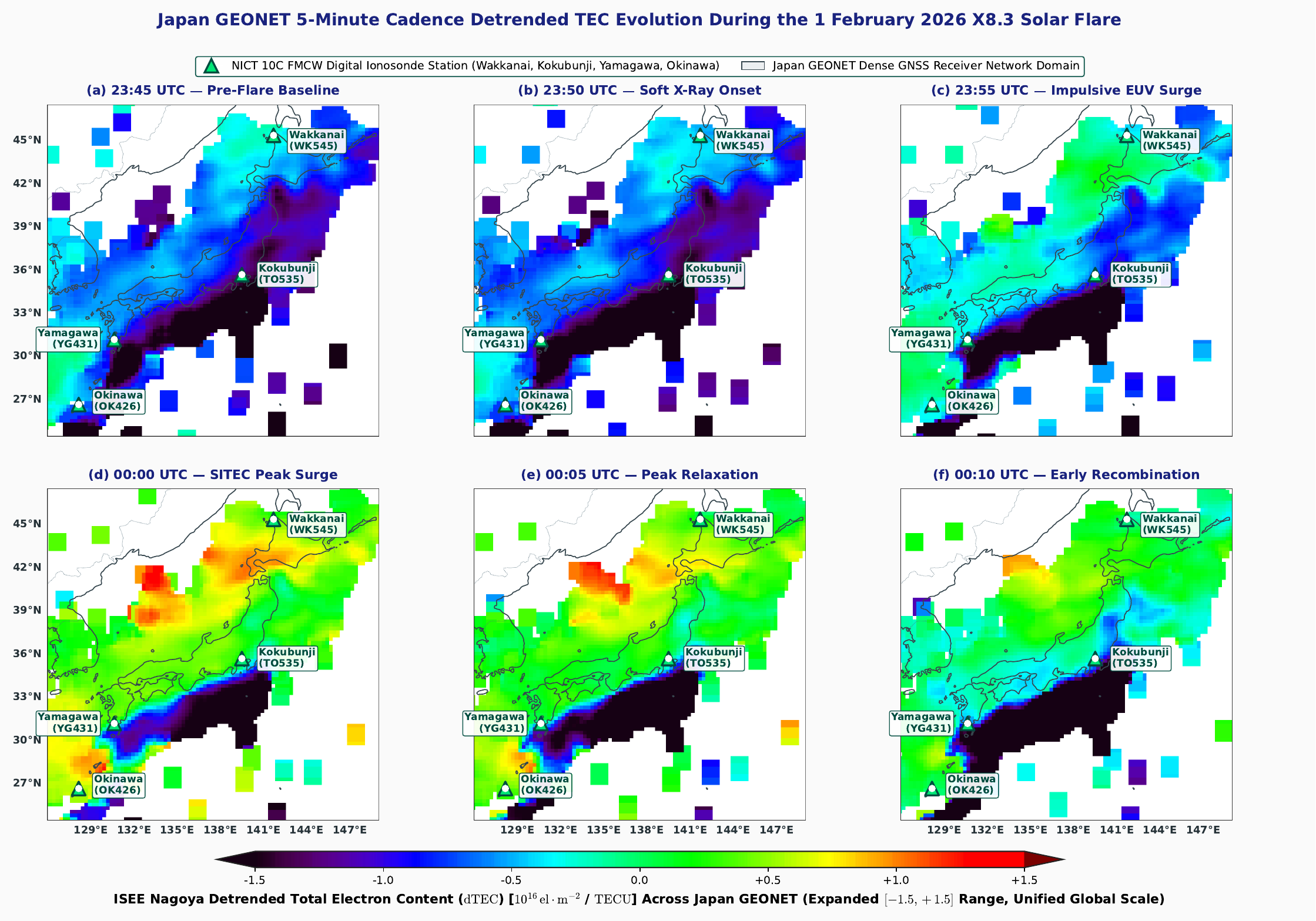}
\caption{High-resolution regional sequence of Detrended Total Electron Content (dTEC) over the Japanese GEONET network ($126^\circ\text{E--}149^\circ\text{E}, 25^\circ\text{N--}47^\circ\text{N}$) from native NetCDF grids at 5-minute cadence across six consecutive epochs: (a) 23:45~UTC (pre-flare baseline); (b) 23:50~UTC (flare onset); (c) 23:55~UTC (impulsive EUV surge); (d) 00:00~UTC (peak SITEC surge); (e) 00:05~UTC (relaxation phase); and (f) 00:10~UTC (early recombination). Overlaid triangular markers designate the four NICT Type-10C FMCW digital ionosondes: Wakkanai (\texttt{WK545}), Kokubunji (\texttt{TO535}), Yamagawa (\texttt{YG431}), and Okinawa (\texttt{OK426}). The colorbar employs an expanded dynamic range of $[-1.5, +1.5]$\,TECU.\label{fig:dtec_japan}}
\end{figure}

Figure~\ref{fig:dtec_japan} zooms into the Japanese GEONET network ($126^\circ\text{E--}149^\circ\text{E}, 25^\circ\text{N--}47^\circ\text{N}$) at 5-minute resolution, with triangles marking the four NICT Type-10C FMCW digital ionosondes: Wakkanai (\texttt{WK545}), Kokubunji (\texttt{TO535}), Yamagawa (\texttt{YG431}), and Okinawa (\texttt{OK426}) \citep{Tsugawa2007,Otsuka2002}. Before the flare at 23:45--23:50~UTC (Figure~\ref{fig:dtec_japan}a--b), detrended TEC was negative across Japan (mean $-0.99$\,TECU across 3,714 valid cells in $28^\circ\text{--}46^\circ$N, $128^\circ\text{--}148^\circ$E) because of the morning diurnal buildup. During the impulsive rise at 23:55~UTC (Figure~\ref{fig:dtec_japan}c), the regional mean jumped by $+0.36$\,TECU to $-0.63$\,TECU, matching the $dF/dt$ peak at 23:55:10~UTC. At 00:00~UTC (Figure~\ref{fig:dtec_japan}d), the positive SITEC surge covered all of Japan, raising the regional mean to $+0.16$\,TECU (baseline-subtracted $\Delta\text{dTEC} = +1.15$\,TECU, local maxima up to $+1.40$\,TECU across 3,912 valid cells). Afterward, dTEC decayed between 00:05 and 00:10~UTC (Figure~\ref{fig:dtec_japan}e--f), passed through the filter overshoot minimum at 00:20~UTC ($-1.20$\,TECU), and returned toward the quiet baseline.

Sampling the native NetCDF grids at the precise coordinates of the four co-located NICT digital ionosondes yields quantitative local SITEC surge profiles:
\begin{enumerate}
    \item \textbf{Wakkanai} (\texttt{WK545}, $45.39^\circ$N, $\chi = 73.40^\circ$): Pre-flare baseline $-0.46$\,TECU; peak $+0.36$\,TECU $\implies$ net surge $\Delta\text{dTEC} = +0.82$\,TECU (impulsive surge $+0.16$\,TECU at 23:55~UTC).
    \item \textbf{Kokubunji} (\texttt{TO535}, $35.71^\circ$N, $\chi = 67.60^\circ$): Pre-flare baseline $-1.15$\,TECU; peak $+0.19$\,TECU $\implies$ net surge $\Delta\text{dTEC} = +1.34$\,TECU (impulsive surge $+0.50$\,TECU at 23:55~UTC).
    \item \textbf{Yamagawa} (\texttt{YG431}, $31.20^\circ$N, $\chi = 70.41^\circ$): Pre-flare baseline $-1.08$\,TECU; peak $-0.10$\,TECU $\implies$ net surge $\Delta\text{dTEC} = +0.98$\,TECU (impulsive surge $+0.30$\,TECU at 23:55~UTC).
    \item \textbf{Okinawa} (\texttt{OK426}, $26.68^\circ$N, $\chi = 69.65^\circ$): Pre-flare baseline $-0.67$\,TECU; peak $+0.59$\,TECU $\implies$ net surge $\Delta\text{dTEC} = +1.27$\,TECU (impulsive surge $+0.39$\,TECU at 23:55~UTC).
\end{enumerate}
The latitudinal variation across these stations reflects both solar zenith angle geometry and the northern crest of the daytime Equatorial Ionization Anomaly (EIA), which enriches ambient $F$-region electron density over Okinawa and Kokubunji \citep{Tsugawa2007,Yasyukevich2018}.

Throughout this flare, all four NICT ionosondes kept continuous $F$-region traces with no $B$-condition radio blackout. At their intermediate solar zenith angles ($\chi \approx 67.6^\circ\text{--}73.4^\circ$), mesospheric absorption was strong enough to raise $f_{\min}$ sharply—at Okinawa ($\Delta f_{\min} = +5.80$\,MHz, $+238.7\%$), Kokubunji ($+4.01$\,MHz), Yamagawa ($+3.87$\,MHz), and Wakkanai ($+4.37$\,MHz; Table~\ref{tab:summary_metrics})—without extinguishing the $F$-region echoes. Meanwhile, topside TEC directly above those stations increased by $+0.82\text{--}+1.34$\,TECU \citep{Tsugawa2007,Yasyukevich2018}, indicating simultaneous absorption in the collisional mesosphere and electron buildup in the upper thermosphere. Displaying the native NetCDF grids over $[-1.5, +1.5]$\,TECU avoids the clipping of standard $[-0.4, +0.4]$\,TECU web plots and shows both the $+1.40$\,TECU flare maximum and the morning pre-flare negative offset (down to $-1.22$\,TECU at Kokubunji).

\subsection{Multi-Station Ionosonde Soundings and Solar Zenith Angle Regimes}
\label{sec:res_iono_soundings}

\begin{figure}[htbp]
\centering
\includegraphics[width=0.98\textwidth]{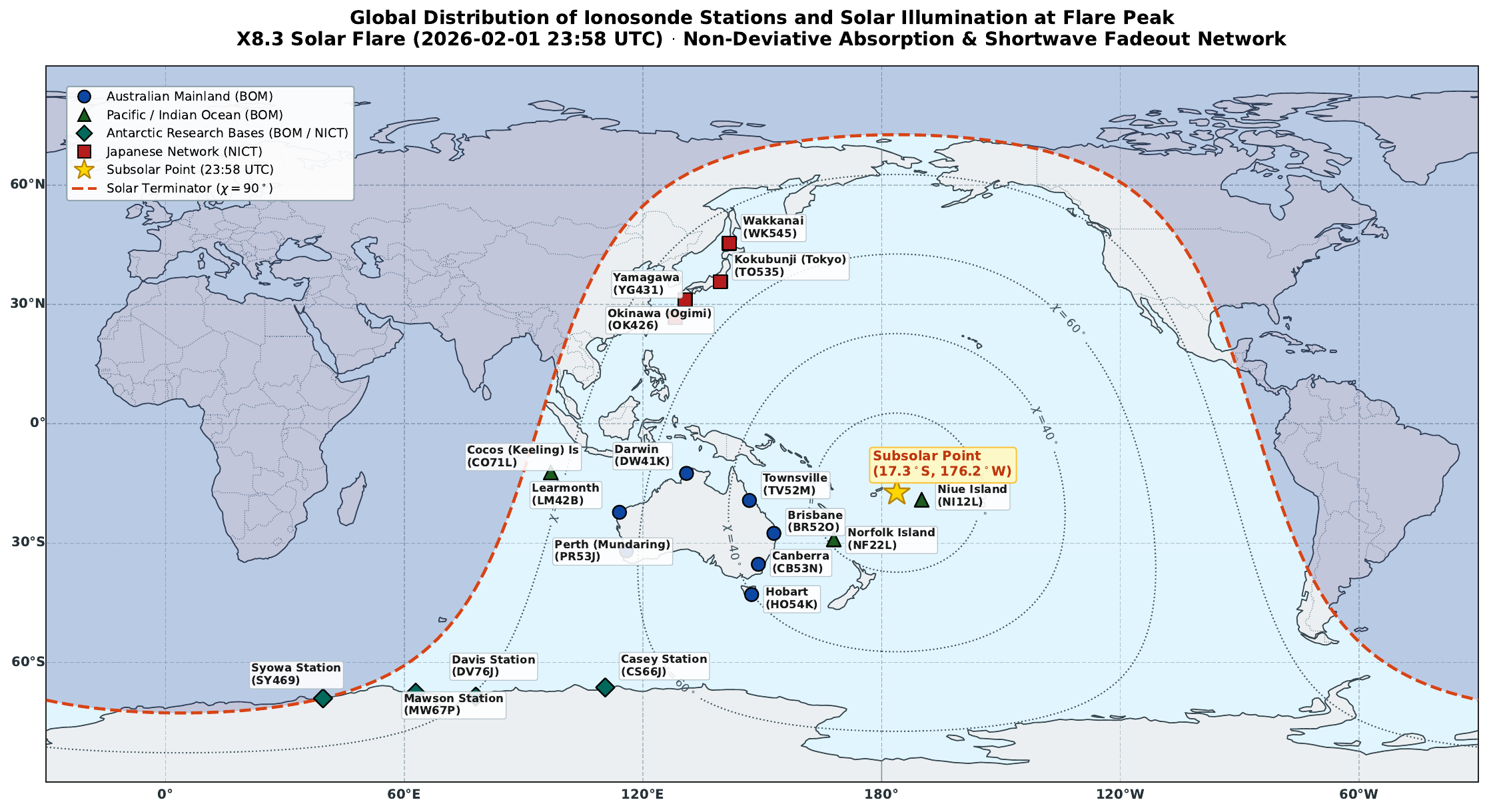}
\caption{Global geographic distribution of the 18 ground-based digital ionosondes and solar illumination geometry at the peak of the X8.1/X8.3 solar flare (1 February 2026, 23:58~UTC) displayed on a Plate Carr\'{e}e projection centered at $150^\circ$E. Station markers are color-coded by operational network: Australian mainland sounders (BOM SWS, blue circles), Pacific and Indian Ocean island stations (BOM SWS, green triangles), Antarctic research bases (BOM/NICT, teal diamonds), and Japanese mid-latitude sounders (NICT, red squares). Overlaid cartographic features include the subsolar point ($\star$ at $17.3^\circ$S, $176.2^\circ$W), concentric solar zenith angle contours ($\chi = 20^\circ, 40^\circ, 60^\circ, 80^\circ$, dotted grey circles), and the day/night solar terminator (red dashed curve, $\chi = 90^\circ$).\label{fig:iono_map}}
\end{figure}

The global geographic distribution of the 18 ground-based digital ionosondes and solar illumination geometry at flare peak (1 February 2026, 23:58~UTC) is displayed in Figure~\ref{fig:iono_map}. The network encompasses four distinct operational observation tiers: Australian mainland sounders (BOM SWS, blue circles), Pacific and Indian Ocean island stations (BOM SWS, green triangles), Antarctic research bases (BOM/NICT, teal diamonds), and the Japanese mid-latitude chain (NICT, red squares). Concentric dotted grey circles delineate solar zenith angles at $\chi = 20^\circ, 40^\circ, 60^\circ$, and $80^\circ$ centered on the subsolar point ($17.3^\circ$S, $176.2^\circ$W, yellow star), with the red dashed curve representing the day/night solar terminator ($\chi = 90^\circ$).

\begin{figure}[htbp]
\centering
\includegraphics[width=0.98\textwidth]{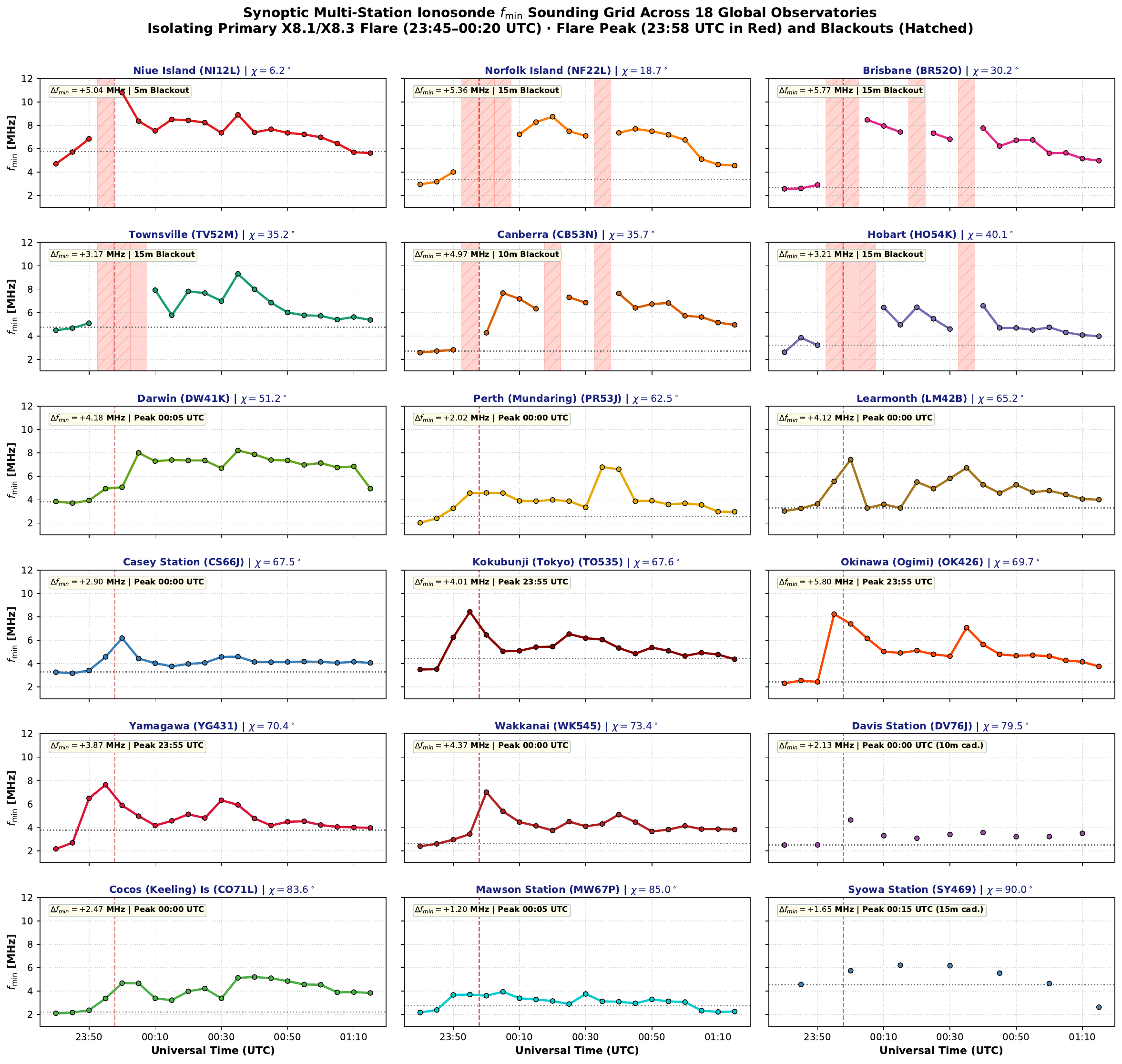}
\caption{Synoptic $6 \times 3$ multi-panel grid of vertical ionospheric minimum sounding frequency ($f_{\min}$) time series across 18 ground-based ionosondes (5-minute cadence for 16 sites; 10-minute cadence at Davis [\texttt{DV76J}]; 15-minute cadence at Syowa [\texttt{SY469}]) on standardized $1.0\text{--}12.0$\,MHz axes over the 95-minute observation window (23:30 to 01:10~UTC), ordered by increasing solar zenith angle ($\chi$). Corner badges (upper-left) indicate primary flare enhancements ($\Delta f_{\min}$) and either blackout durations or peak observation timestamps, while panel titles list each station name, URSI code, and flare-peak solar zenith angle $\chi$. The vertical red dashed line marks the primary soft X-ray flare peak (23:58~UTC), and pink hatched spans denote intervals of complete URSI $B$-condition radio blackout.\label{fig:iono_grid}}
\end{figure}

Standardized sounding time series ($1.0\text{--}12.0$\,MHz) across the 95-minute observation window (23:30~UTC to 01:10~UTC) are plotted in Figure~\ref{fig:iono_grid}, arranged in order of increasing solar zenith angle $\chi$. The multi-panel sequence clearly demonstrates the zenith-angle control of flare absorption: near-subsolar sounders (Niue Island, Norfolk Island, Brisbane, Townsville, Canberra, Hobart) suffered complete $B$-condition radio blackouts (hatched spans) persisting 5 to 15 minutes around the 23:58~UTC peak (vertical red dashed line), whereas stations at intermediate and high-latitude grazing zenith angles maintained continuous trace visibility with variable $\Delta f_{\min}$ surges. The corresponding quantitative response metrics are compiled in Table~\ref{tab:summary_metrics}.

Peak minimum sounding frequencies in Table~\ref{tab:summary_metrics} are measured within the primary X8.1/X8.3 flare window (23:45--00:20~UTC) so that the secondary X2.9 flare beginning at 00:22~UTC does not affect the results. Across all 18 stations, primary peak $f_{\min}$ values occurred between 23:55 and 00:20~UTC. Japanese mid-latitude stations (Wakkanai, Kokubunji, Yamagawa, Okinawa), western Australian and polar sites (Perth, Learmonth, Casey, Cocos Island), and near-subsolar Niue Island peaked at 23:55--00:00~UTC, closely following the impulsive rise and soft X-ray maximum. Stations peaking at 00:05--00:10~UTC (Brisbane, Canberra, Darwin, Mawson, Townsville, Hobart) show positive delays ($+5$ to $+10$\,min relative to the 00:00~UTC grid bin, $\pm 2.5$\,min) caused by mesospheric recombination lag and, at Townsville and Hobart ($\chi \le 40.1^\circ$), recovery of echoes after blackout ended at 00:10~UTC. At Norfolk Island, echoes remained blacked out until 00:20~UTC, returning at $8.74$\,MHz. Limiting the analysis window to 23:45--00:20~UTC keeps the secondary flare out of the primary Chapman optical depth fits.

\begin{table}[htbp]
\centering
\caption{Quantitative ionospheric response metrics, minimum sounding frequency enhancements ($\Delta f_{\min}$), and complete radio blackout ($B$-condition) durations across the 18 ground-based ionosondes during the primary X8.1/X8.3 solar flare (23:45--00:20~UTC), ordered by increasing solar zenith angle ($\chi$).}
\label{tab:summary_metrics}
\footnotesize
\setlength{\tabcolsep}{3.5pt}
\begin{tabular}{lcccccccc}
\toprule
\multirow{2}{*}{\textbf{Station Name}} & \textbf{SZA $\chi$} & \textbf{Baseline $f_{\min}$} & \textbf{Peak $f_{\min}$} & \textbf{$\Delta f_{\min}$} & \textbf{Relative Increase} & \textbf{Blackout Duration} & \textbf{Peak Time} & \textbf{Grid Lag} \\
& [$^\circ$] & [MHz] & [MHz] & [MHz] & [\%] & [min] & [UTC] & [min] \\
\midrule
Niue Island      & 6.21  & 5.76 & 10.80 & +5.04 & +87.5  & 5  & 00:00 & 0 \\
Norfolk Island   & 18.67 & 3.38 & 8.74  & +5.36 & +158.3 & 15 & 00:20 & +20 \\
Brisbane         & 30.23 & 2.70 & 8.47  & +5.77 & +214.1 & 15 & 00:05 & +5 \\
Townsville       & 35.16 & 4.75 & 7.92  & +3.17 & +66.7  & 15 & 00:10 & +10 \\
Canberra         & 35.74 & 2.70 & 7.67  & +4.97 & +184.4 & 10 & 00:05 & +5 \\
Hobart           & 40.13 & 3.22 & 6.43  & +3.21 & +99.7  & 15 & 00:10 & +10 \\
Darwin           & 51.17 & 3.83 & 8.01  & +4.18 & +109.1 & 0  & 00:05 & +5 \\
Perth (Mundaring) & 62.52 & 2.57 & 4.59  & +2.02 & +78.6  & 0  & 00:00 & 0 \\
Learmonth        & 65.23 & 3.31 & 7.43  & +4.12 & +124.2 & 0  & 00:00 & 0 \\
Casey            & 67.50 & 3.28 & 6.18  & +2.90 & +88.4  & 0  & 00:00 & 0 \\
Kokubunji        & 67.60 & 4.42 & 8.43  & +4.01 & +90.9  & 0  & 23:55\textsuperscript{$\dagger$} & -5\textsuperscript{$\dagger$} \\
Okinawa          & 69.65 & 2.43 & 8.23  & +5.80 & +238.7 & 0  & 23:55\textsuperscript{$\dagger$} & -5\textsuperscript{$\dagger$} \\
Yamagawa         & 70.41 & 3.77 & 7.64  & +3.87 & +102.5 & 0  & 23:55\textsuperscript{$\dagger$} & -5\textsuperscript{$\dagger$} \\
Wakkanai         & 73.40 & 2.64 & 7.01  & +4.37 & +165.2 & 0  & 00:00 & 0 \\
Cocos Island     & 83.57 & 2.22 & 4.69  & +2.47 & +111.3 & 0  & 00:00 & 0 \\
Mawson           & 84.96 & 2.75 & 3.95  & +1.20 & +43.6  & 0  & 00:05 & +5 \\
\midrule
\multicolumn{9}{l}{\textit{High-Latitude Antarctic Stations (Coarser Sounding Cadence; Clean Echoes at 00:00~UTC Flare Peak)}} \\
Davis\textsuperscript{*}            & 79.53 & 2.50 & 4.63  & +2.13 & +85.6  & 0 (10m cad.) & 00:00 & 0 \\
Syowa\textsuperscript{*}            & 90.00 & 4.57 & 6.22  & +1.65 & +36.1  & 0 (15m cad.) & 00:15 & +15 \\
\bottomrule
\end{tabular}
\vspace{1mm}
\par
\raggedright \footnotesize Note: Baseline $f_{\min}$ represents the pre-flare quiet mean (23:30--23:45~UTC). Net enhancement is $\Delta f_{\min} = f_{\min,\text{peak}} - f_{\min,\text{base}}$, and Relative Increase is $(\Delta f_{\min} / f_{\min,\text{base}}) \times 100\%$. Blackout Duration indicates total echo loss ($B$-condition). Grid Lag reports discrete sounding-epoch offset relative to the 00:00~UTC grid bin enclosing the 23:57:49~UTC soft X-ray maximum, preserving native cadence resolution ($\pm 2.5$\,min for the 16 5-minute sounders, $\pm 5.0$\,min for 10-minute Davis, and $\pm 7.5$\,min for 15-minute Syowa). All values isolate the primary X8.1/X8.3 flare (23:45--00:20~UTC) from the subsequent secondary X2.9 flare at 00:36~UTC. \textsuperscript{$\dagger$}Apparent negative lags ($-5$\,min bin at 23:55~UTC) reflect 5-minute cadence discretization ($\pm 2.5$\,min) during the steep rise phase ($d(\text{XRS-B})/dt$ peak at 23:55:10~UTC) rather than an unphysical plasma lead. \textsuperscript{*}Davis (\texttt{DV76J}, 10-min cadence) and Syowa (\texttt{SY469}, 15-min cadence) both recorded valid echoes at 00:00~UTC ($4.63$ and $5.75$\,MHz, respectively) with zero radio blackout, identical to 5-min Casey and Mawson; OMNI indices ($K_p = 1.0\text{--}2.3$, $\text{Dst} = -4$ to $-6$\,nT; flare-peak $\text{AE} = 92\text{--}158$\,nT across 23:50--00:25~UTC) indicate quiet-to-unsettled geomagnetic conditions with no auroral blackout.
\end{table}

\begin{figure}[htbp]
\centering
\includegraphics[width=0.95\textwidth]{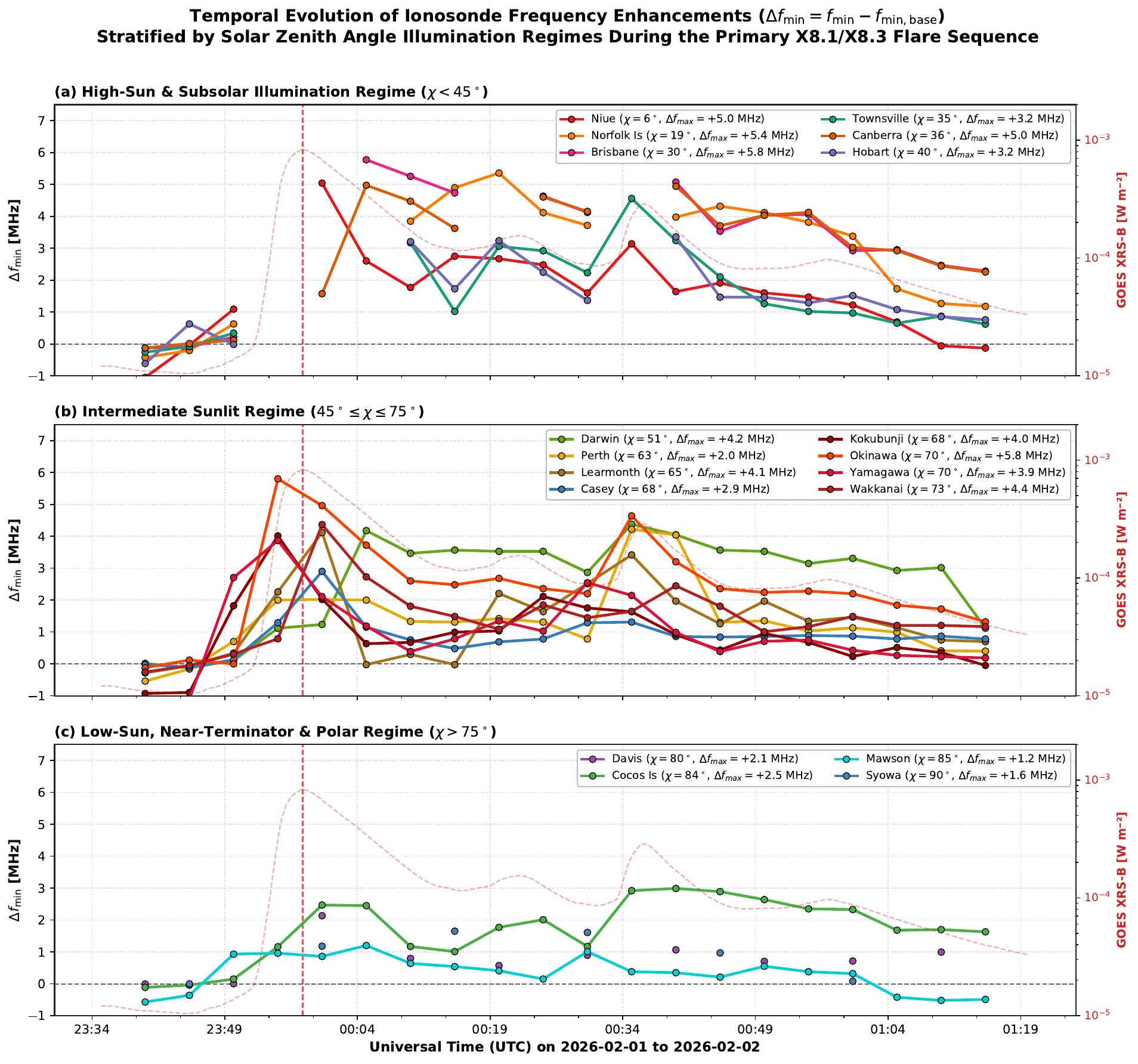}
\caption{Temporal evolution of net minimum sounding frequency enhancements ($\Delta f_{\min}(t) = f_{\min}(t) - f_{\min,\text{base}}$) stratified into three solar zenith angle illumination regimes: (a) High-Sun and subsolar regime ($\chi < 45^\circ$: Niue Island, Norfolk Island, Brisbane, Townsville, Canberra, Hobart), featuring initial 5--15 minute complete $B$-condition radio blackouts (shown as missing trace gaps); (b) Intermediate sunlit regime ($45^\circ \le \chi \le 75^\circ$: Darwin, Perth, Learmonth, Casey, Kokubunji, Okinawa, Yamagawa, Wakkanai), exhibiting continuous trace visibility with large frequency surges; and (c) Low-Sun, near-terminator, and polar regime ($\chi > 75^\circ$: Davis, Cocos Island, Mawson, Syowa), showing modest grazing enhancements. In all panels, the dashed pink curve (right logarithmic axis) depicts the calibrated GOES-18 soft X-ray irradiance ($\text{W}\cdot\text{m}^{-2}$).\label{fig:iono_regimes}}
\end{figure}

The time series of net frequency increase, $\Delta f_{\min}(t) = f_{\min}(t) - f_{\min,\text{base}}$, fall into three solar zenith angle groups (Figure~\ref{fig:iono_regimes}):
\begin{enumerate}
    \item \emph{High-Sun Regime} ($\chi < 45^\circ$, Panel a): Stations in this zone (Niue Island, Norfolk Island, Brisbane, Townsville, Canberra, Hobart) suffered complete $B$-condition radio blackouts lasting 5 to 15 minutes. After echoes returned, $f_{\min}$ stayed high with shifts of $\Delta f_{\min} \approx 3.2\text{--}5.8$\,MHz. Because echoes were lost during the flare maximum, these post-blackout values are lower bounds (right-censored data) on the true peak absorption.
    \item \emph{Intermediate Regime} ($45^\circ \le \chi \le 75^\circ$, Panel b): Stations in this band (Darwin, Perth, Learmonth, Casey, and the four NICT Japanese sites) maintained continuous ionogram traces without blackout while showing large $f_{\min}$ increases of $\Delta f_{\min} \approx 2.0\text{--}5.8$\,MHz that decayed with the soft X-ray flux.
    \item \emph{Low-Sun and Polar Regime} ($\chi > 75^\circ$, Panel c): Near-terminator and polar stations (Davis, Cocos Island, Mawson, Syowa) saw grazing sunlight and smaller shifts of $\Delta f_{\min} \approx 1.2\text{--}2.5$\,MHz. Both Davis ($\chi = 79.53^\circ$, 10-min cadence) and terminator Syowa ($\chi = 90.00^\circ$, 15-min cadence) recorded continuous echoes at the flare peak (00:00~UTC: $4.63$ and $5.75$\,MHz) with zero radio blackout, matching 5-min Casey and Mawson; earlier 20--25\,min gap counts came from unscheduled non-5-min intervals rather than auroral dropouts.
\end{enumerate}

\subsection{Empirical Chapman Optical Depth Scaling and Blackout Horizon}
\label{sec:res_chapman}

\begin{figure}[htbp]
\centering
\includegraphics[width=0.98\textwidth]{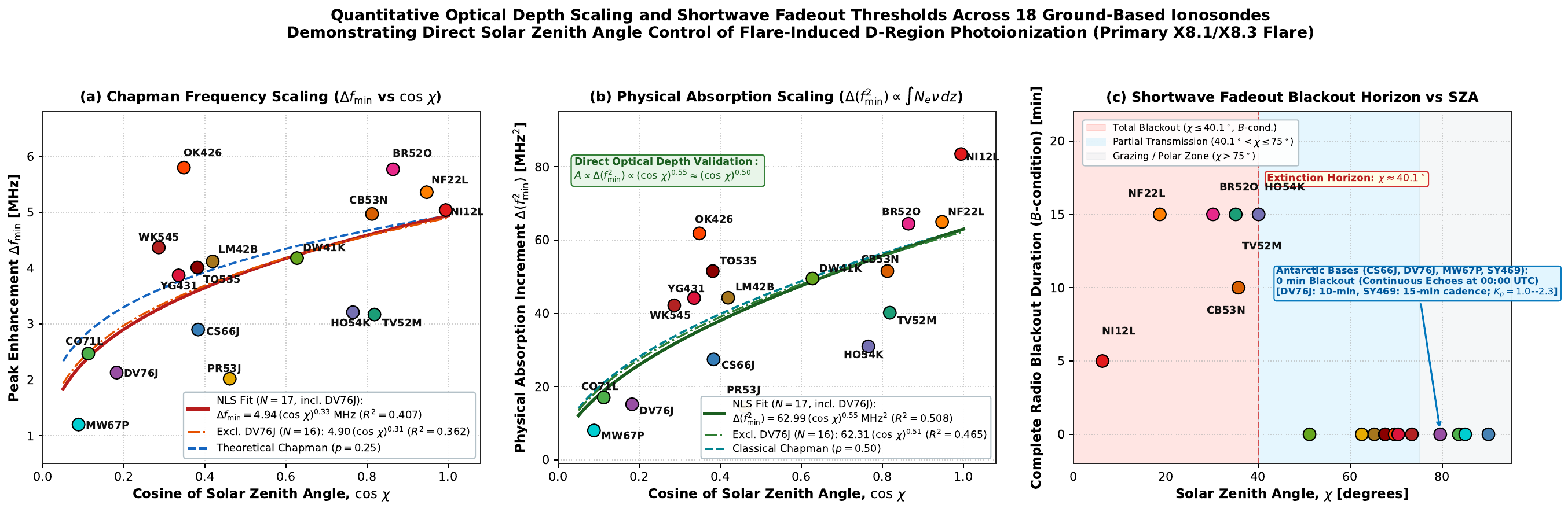}
\caption{Solar zenith angle scaling and shortwave fadeout thresholds across 18 ground-based ionosondes isolating the primary X8.1/X8.3 flare: (a) Peak minimum sounding frequency enhancement ($\Delta f_{\min}$) versus $\cos\chi$, comparing empirical power-law regressions for all 17 sunlit sounders including Davis (solid red curve) and excluding Davis ($N=16$, dash-dotted orange curve) against theoretical Chapman photoionization equilibrium ($p = 0.25$, dashed blue curve); (b) Squared sounding frequency increment ($\Delta(f_{\min}^2)$) versus $\cos\chi$ (showing both $N=17$ and $N=16$ fits) against classical Chapman optical depth absorption scaling ($p = 0.50$, dashed teal curve); and (c) Observed duration of complete URSI $B$-condition radio blackout versus solar zenith angle $\chi$, identifying the empirical shortwave fadeout extinction horizon at $\chi \approx 40.1^\circ$ separating total radio blackout ($\chi \le 40.1^\circ$, pink shading) from partial transmission and grazing regimes (showing 0\,min blackout at all four Antarctic bases).\label{fig:iono_chapman}}
\end{figure}

To quantify the solar zenith angle dependence of non-deviative absorption, non-linear power-law regressions against $\cos \chi$ were performed across all 17 sunlit sounder stations ($\chi < 90^\circ$, Table~\ref{tab:summary_metrics}, including 10-min-cadence Davis [\texttt{DV76J}] because it recorded valid echoes at 00:00~UTC, while excluding terminator Syowa [\texttt{SY469}] at $\chi = 90.00^\circ$ where $\cos 90^\circ = 0$ is singular in log space and plane-parallel Chapman theory breaks down). Non-linear least-squares fitting of the primary flare minimum sounding frequency enhancement yields:
\begin{equation}
    \Delta f_{\min}(\chi) = 4.94 \cdot (\cos \chi)^{0.33} \quad [\text{MHz}]
    \label{eq:fitted_chapman}
\end{equation}
with $R^2 = 0.407$ ($p_{\text{val}} = 0.0017$) (log-log linear regression yields $A_0 = 5.03$\,MHz, $p = 0.414$, $R^2 = 0.492$), as shown in Figure~\ref{fig:iono_chapman}(a). From Equation~\eqref{eq:fmin_sq_scaling}, $\Delta(f_{\min}^2) = f_{\min,\text{peak}}^2 - f_{\min,\text{base}}^2$ is proportional to height-integrated non-deviative absorption $A$. Fitting $\Delta(f_{\min}^2)$ against $\cos\chi$ gives:
\begin{equation}
    \Delta(f_{\min}^2)(\chi) = 62.99 \cdot (\cos \chi)^{0.55} \quad [\text{MHz}^2]
    \label{eq:fitted_chapman_sq}
\end{equation}
with $R^2 = 0.508$ ($p_{\text{val}} = 0.00037$), displayed in Figure~\ref{fig:iono_chapman}(b). A sensitivity test excluding Davis ($N = 16$) produces virtually identical fits: $\Delta f_{\min} = 4.90\,(\cos\chi)^{0.31}$\,MHz ($R^2 = 0.362, p_{\text{val}} = 0.0044$) and $\Delta(f_{\min}^2) = 62.31\,(\cos\chi)^{0.51}$\,MHz$^2$ ($R^2 = 0.465, p_{\text{val}} = 0.0011$), showing that including Davis neither distorts nor drives the Chapman scaling.

This fitted exponent ($0.552 \approx 0.50$) agrees well with classical Chapman absorption theory. Under photochemical equilibrium in an idealized Chapman layer, electron density scales as $N_e \propto (\cos \chi)^{0.5}$, and total height-integrated non-deviative absorption scales as $A \propto \int N_e \nu\,ds \propto (\cos \chi)^{0.5}$ \citep{Chapman1931,Davies1990,Buzas2023,Barta2019}. Since non-deviative attenuation varies as $A \propto f^{-2}$ (Equation~\eqref{eq:tot_abs}), the cutoff where absorption reaches the receiver limit $A_{\text{limit}}$ satisfies $f_{\min}^2 \propto A \propto (\cos\chi)^{0.50}$, giving $p \approx 0.50$ for $\Delta(f_{\min}^2)$ and $p \approx 0.25\text{--}0.33$ for $\Delta f_{\min}$ (Equation~\eqref{eq:chapman_power_law}).

In whole-event regressions that mix in the secondary X2.9 flare, power-law fits gave flatter exponents of $p = 0.26\text{--}0.42$ for two reasons. First, in log-log fits, stations near the terminator have heavy statistical leverage: Mawson ($\chi = 84.96^\circ$, $\cos\chi = 0.088$) lies at $\ln\cos\chi = -2.43$, pulling the regression slope far more than clustered mid-latitude stations. Second, for $\chi > 75^\circ$, the plane-parallel $\sec\chi$ approximation fails because of Earth curvature and finite atmospheric scale height, requiring the Chapman grazing-incidence function $\text{Ch}(\chi, R/H)$ \citep{Chapman1931,Davies1990}.

Censoring at small zenith angles ($\chi \le 40.1^\circ$) also flattens the fitted curves. Inside the blackout zone, absorption exceeded the $40\text{--}50$\,dB dynamic range of the sounders at flare peak, so peak $f_{\min}$ at Niue Island ($10.80$\,MHz) and Norfolk Island ($8.74$\,MHz) was measured only after traces returned during the decay phase, making those values lower bounds. Fitting censored peaks that underestimate high-$\cos\chi$ absorption shifts the exponent toward $p \approx 0.26\text{--}0.33$. Without echo extinction, integration across realistic mesospheric neutral density profiles gives $p \approx 0.35\text{--}0.55$ \citep{Buzas2023,Barta2019}, matching our $\Delta(f_{\min}^2)$ exponent ($p = 0.55$). Both empirical slopes ($p = 0.33$ and $p = 0.55$) are much shallower than D-RAP's scaling exponent ($p = 1.125$, Equation~\eqref{eq:drap_abs_sza}), showing that D-RAP decreases absorption too steeply toward the terminator.

Figure~\ref{fig:iono_chapman}(c) plots complete $B$-condition blackout duration against solar zenith angle, showing a clear blackout boundary at $\chi \approx 40.1^\circ$ (Hobart). At every station with $\chi \le 40.1^\circ$ ($\cos \chi \ge 0.765$), two-way vertical absorption exceeded the 40--50\,dB limit of DPS-4D and IPS-71 sounders for 5 to 15 minutes. Stations beyond this boundary ($40.1^\circ < \chi \le 75^\circ$ and $\chi > 75^\circ$) kept continuous echoes throughout the flare. All four Antarctic stations (Casey, Davis, Mawson, and Syowa) had 0\,min blackout, consistent with OMNIWeb geomagnetic indices showing quiet-to-unsettled conditions during 23:00--01:30~UTC ($K_p = 1.0\text{--}2.3$, $\text{Dst} = -6$ to $-4$\,nT, $\text{SYM-H} = -3$ to $-2$\,nT across 23:50--00:10~UTC, and $\text{AE} = 92\text{--}158$\,nT across 23:50--00:25~UTC), with weak auroral activity explaining only Syowa's higher baseline ($4.57$\,MHz at $\chi = 90.0^\circ$).

\begin{figure}[htbp]
\centering
\includegraphics[width=0.95\textwidth]{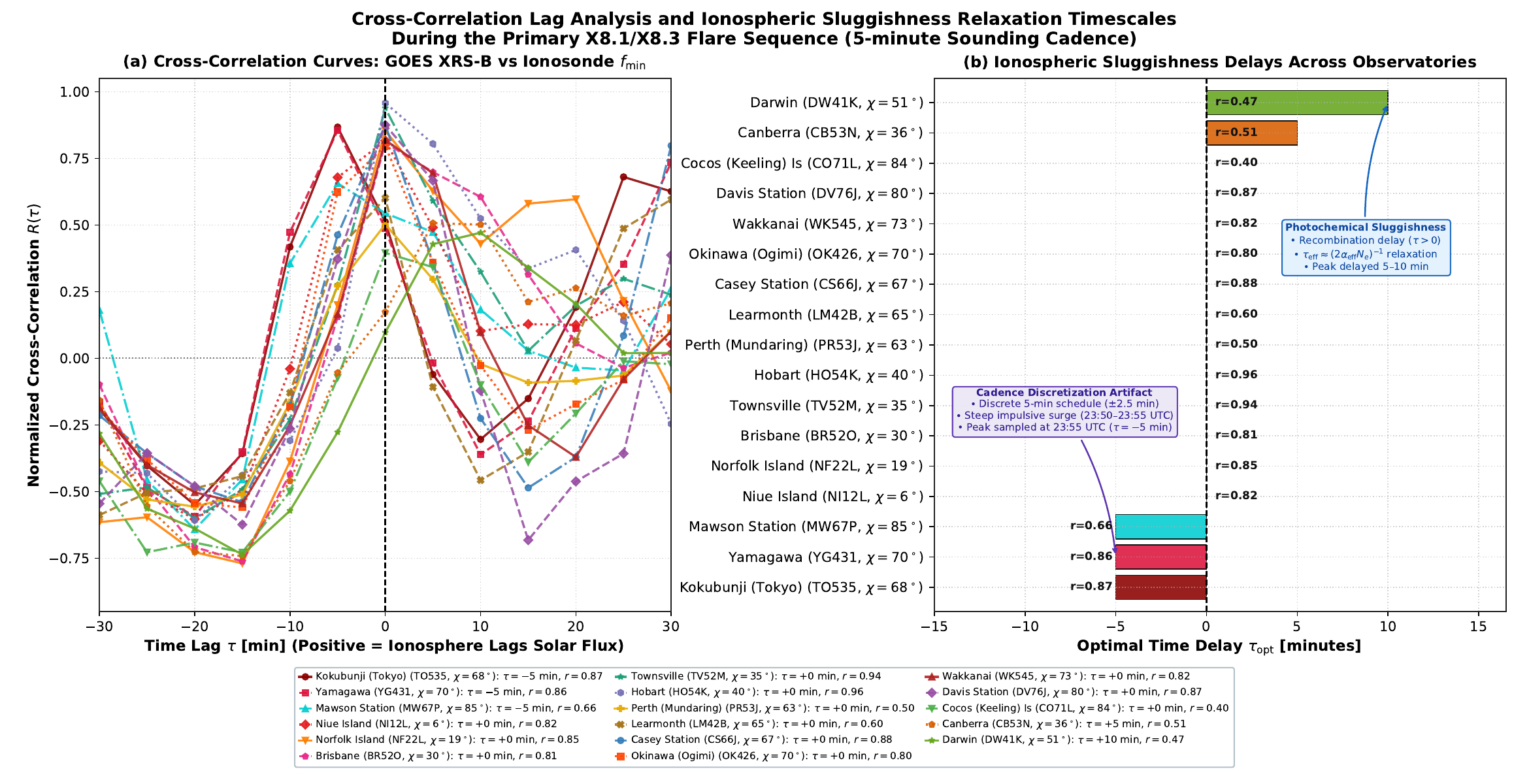}
\caption{Cross-correlation lag analysis and lower-ionospheric response timescales during the primary X8.1/X8.3 solar flare: (a) Normalized cross-correlation coefficient curves $R(\tau)$ between GOES-18 soft X-ray irradiance and ionosonde $\Delta f_{\min}(t)$ time series over lag window $\tau \in [-30, +30]$\,minutes across reporting stations (distinguished using unique line styles and markers); and (b) Horizontally sorted bar chart of optimal time delays $\tau_{\text{opt}}$ across individual observatories (ordered by delay and solar zenith angle $\chi$), distinguishing apparent negative lags ($\tau < 0$, governed by 5-minute sampling cadence discretization and steep impulsive rise-phase timing), zero-lag responses ($\tau = 0$), and photochemical sluggishness lags ($\tau > 0$, driven by mesospheric recombination timescales).\label{fig:iono_lag}}
\end{figure}

Cross-correlation analysis between GOES-18 soft X-ray flux and ionosonde $\Delta f_{\min}(t)$ across the 5-minute sounders is shown in Figure~\ref{fig:iono_lag}. Over a $\pm 30$-minute lag window, the normalized cross-correlation curves $R(\tau)$ (Figure~\ref{fig:iono_lag}a) show distinct timing patterns within the $\pm 2.5$-minute resolution of the 5-minute schedule. Near-subsolar stations peak at zero lag—Niue Island ($r = 0.82$), Brisbane ($r = 0.81$), and Hobart ($r = 0.96$)—while stations with continuous soundings show positive lags, including Canberra ($\tau = +5$\,min, $r = 0.51$, peaking at 00:05~UTC) and Darwin ($\tau = +10$\,min, $r = 0.47$). These positive delays reflect mesospheric recombination lag ($\tau_{\text{eff}} \approx [2\alpha_{\text{eff}} N_e]^{-1}$) set by finite dissociative recombination and negative cluster-ion chemistry \citep{Appleton1953,Chakraborty2021,Mitra1974,Nina2012,Hayes2017,Hayes2021}. (Correlations beyond $+20$\,minutes also reflect re-ionization from the secondary X2.9 flare at 00:36~UTC.)

In contrast, the optimal lag distribution $\tau_{\text{opt}}$ (Figure~\ref{fig:iono_lag}b) shows apparent negative lags ($\tau = -5$\,min) at Kokubunji ($r = 0.87$), Yamagawa ($r = 0.86$), and Mawson ($r = 0.66$), where peak $\Delta f_{\min}$ occurred in the 23:55~UTC sweep. From continuity ($dN_e/dt = q(t) - \alpha_{\text{eff}}N_e^2$), electron density $N_e(t)$ and absorption must peak at or after the ionizing photon flux $q(t)$; the plasma cannot precede $q(t)$ \citep{Appleton1953,Mitra1974,Davies1990}. The 23:55~UTC peak arises from 5-minute cadence discretization ($\pm 2.5$\,min) during the steepest rise in irradiance ($d(\text{XRS-B})/dt$ peaked at 23:55:10~UTC; Figure~\ref{fig:solar_forcing}b). Because the 23:55~UTC sounding began 2\,min\,49\,s before the 23:57:49~UTC flare peak (sweeping across 23:55:00--23:57:00~UTC during the fastest ionization growth), $f_{\min}$ rose sharply by 23:55~UTC. The next sweep at 00:00~UTC fell just past peak or under slightly lower noise conditions, placing the sampled maximum at 23:55~UTC without any physical lead over the X-ray flux.

\subsection{Global NOAA D-RAP 2.0 Synoptic Evolution and Spatial Architecture}
\label{sec:res_drap_global}

\begin{figure}[htbp]
\centering
\includegraphics[width=0.98\textwidth]{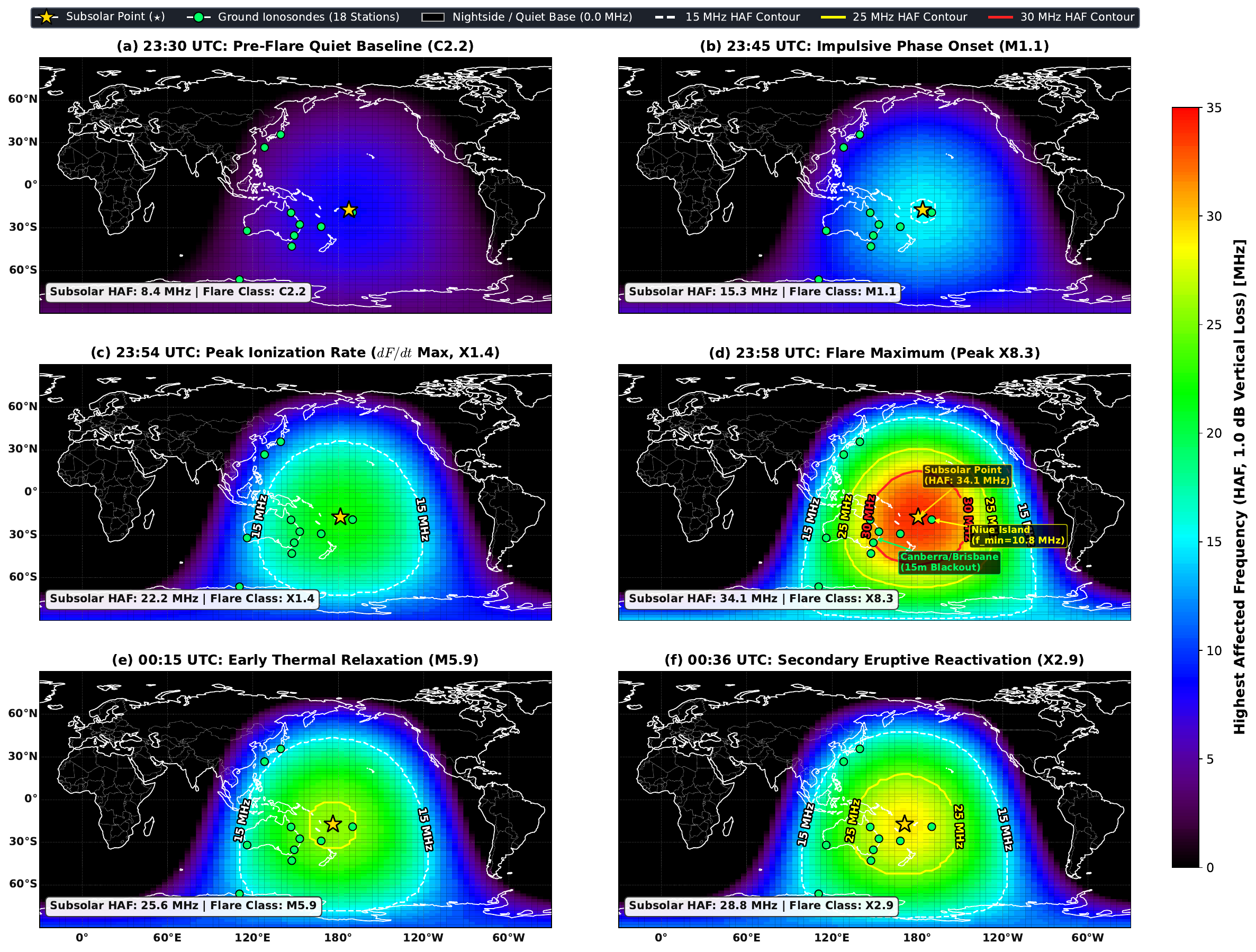}
\caption{Global synoptic evolution of operational NOAA SWPC D-Region Absorption Prediction (D-RAP 2.0) Highest Affected Frequency (HAF, 0--35\,MHz, 1.0\,dB vertical loss threshold) maps across six critical epochs during the 1--2 February 2026 flare sequence on a unified Pacific-centered projection ($150^\circ\text{E}$): (a) 23:30~UTC (pre-flare baseline); (b) 23:45~UTC (flare onset); (c) 23:54~UTC ($dF/dt$ peak); (d) 23:58~UTC (primary X8.3 flare maximum); (e) 00:15~UTC (thermal relaxation); and (f) 00:36~UTC (secondary X2.9 eruption). Overlaid features include the subsolar point ($\star$), 18 ionosonde stations ($\bullet$), and iso-HAF contours at 15, 25, and 30\,MHz.\label{fig:drap_synoptic}}
\end{figure}

Global synoptic maps of the operational NOAA SWPC D-RAP Highest Affected Frequency (HAF, 1.0\,dB vertical loss threshold) across six critical epochs are presented in Figure~\ref{fig:drap_synoptic}. Using the standard NOAA SWPC stepped color palette centered at $150^\circ\text{E}$ keeps the circular absorption disk intact away from the International Date Line, with white coastlines separating dayside continents (Australasia, Japan, East Asia, Antarctica) under active contours from the zero-absorption nightside. Before the flare at 23:30~UTC (Figure~\ref{fig:drap_synoptic}a), under C2.2 background conditions ($F = 2.2 \times 10^{-6}\,\text{W}\cdot\text{m}^{-2}$), D-RAP's subsolar relation ($\text{HAF}_0 = 10\log_{10} F + 65$) gives 8.42\,MHz. At 23:45~UTC (Figure~\ref{fig:drap_synoptic}b, M1.1), absorption spread across the western Pacific with subsolar HAF reaching 15.3\,MHz. At 23:54~UTC (Figure~\ref{fig:drap_synoptic}c), near the peak soft X-ray irradiance growth rate ($dF/dt$ maximum, X1.4 class), the 15\,MHz contour reached Australasia as subsolar HAF rose to 22.2\,MHz. At flare peak (23:58~UTC, Figure~\ref{fig:drap_synoptic}d, X8.3), subsolar HAF hit 34.1\,MHz, with 25 and 30\,MHz contours covering the South Pacific; Panel~(d) marks near-subsolar Niue Island ($f_{\min} = 10.8$\,MHz) and the 15-minute eastern Australian blackout zone (Canberra and Brisbane). Subsolar HAF dropped to 25.6\,MHz during relaxation at 00:15~UTC (Figure~\ref{fig:drap_synoptic}e, M5.9) and rose again to 28.8\,MHz during the secondary X2.9 flare at 00:36~UTC (Figure~\ref{fig:drap_synoptic}f).

\begin{figure}[htbp]
\centering
\includegraphics[width=0.95\textwidth]{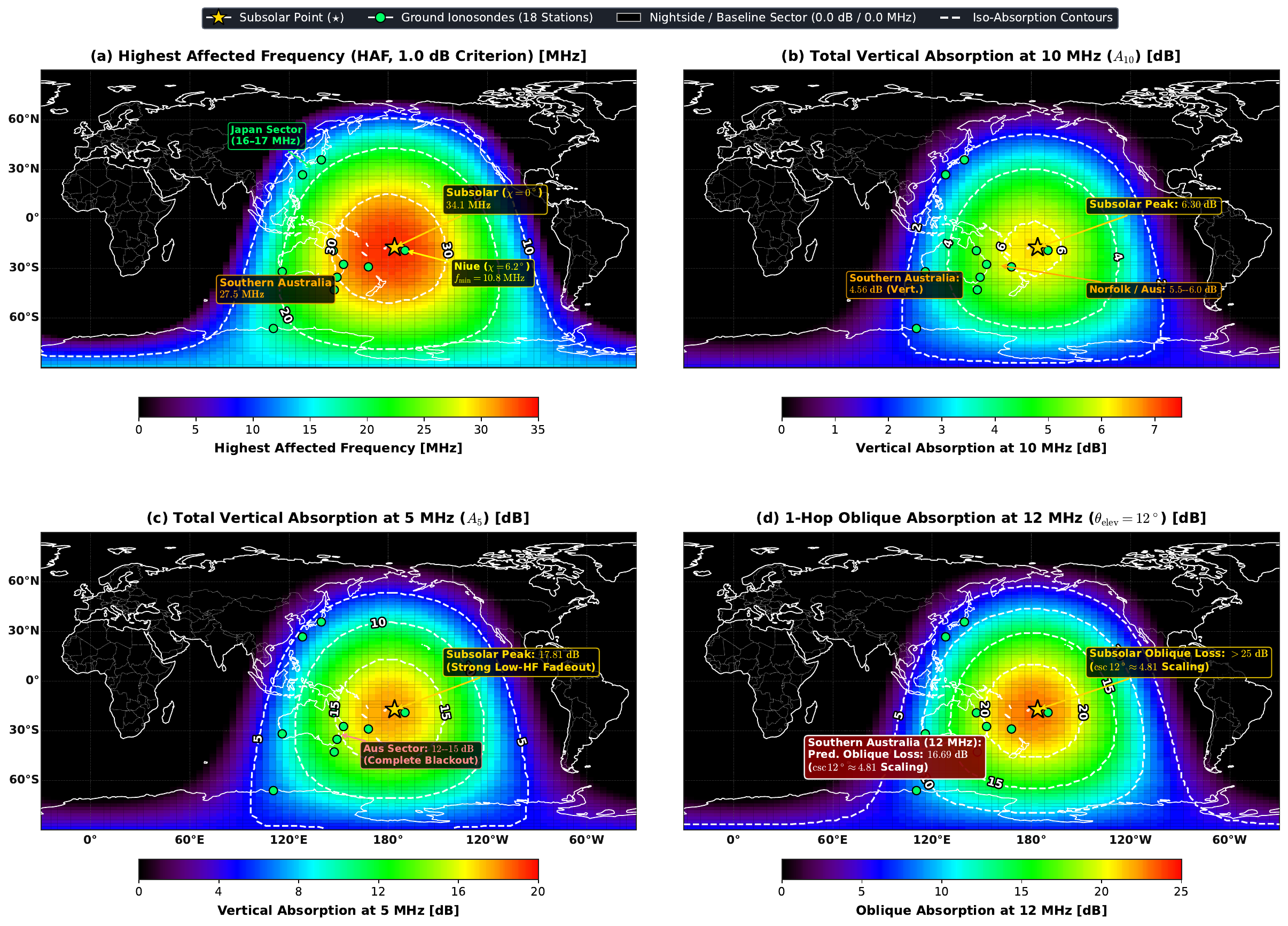}
\caption{Global spatial distributions of operational NOAA D-RAP 2.0 absorption parameters and oblique path geometry at the peak of the X8.1/X8.3 flare (23:58~UTC) on a Pacific-centered projection ($150^\circ\text{E}$): (a) Highest Affected Frequency (HAF, 1.0\,dB vertical threshold); (b) Modeled vertical absorption at 10\,MHz ($A_{10}$); (c) Modeled vertical absorption at 5\,MHz ($A_5$); and (d) Modeled 1-hop oblique absorption at 12\,MHz for an elevation take-off angle of $\theta_{\text{elev}} = 12^\circ$ (path factor $\csc 12^\circ \approx 4.81$).\label{fig:drap_abs_maps}}
\end{figure}

Figure~\ref{fig:drap_abs_maps} maps D-RAP absorption at the flare peak (23:58~UTC) using the standard NOAA SWPC color scale. Subsolar HAF (Panel a) reached 34.1\,MHz in the 1-minute operational grid, with 16--17\,MHz over Japan and 27.5\,MHz over southern Australia. Modeled 10\,MHz vertical absorption ($A_{10}$, Panel b) reached 6.30\,dB at the subsolar point, 5.5--6.0\,dB across Norfolk Island and eastern Australia, and 4.56\,dB over southern Australia. Under D-RAP's $A \propto f^{-1.5}$ scaling, 5\,MHz vertical attenuation ($A_5$, Panel c) reached 17.81\,dB at the subsolar point and 12--15\,dB over Australia, consistent with total loss of low-frequency sounder echoes. For a 1-hop oblique path at $\theta_{\text{elev}} = 12^\circ$ elevation (path factor $\csc 12^\circ \approx 4.81$, Panel d), predicted oblique attenuation exceeded 25.0\,dB in the subsolar South Pacific; over southern Australia, 3.47\,dB vertical loss at 12\,MHz scales to 16.69\,dB along the slant path—nearly five times vertical attenuation—accounting for widespread disruption of long-range HF links.

\subsection{Observational Assessment: Operational D-RAP 2.0 vs. 18 Ionosondes}
\label{sec:res_drap_validation}

\begin{figure}[htbp]
\centering
\includegraphics[width=0.98\textwidth]{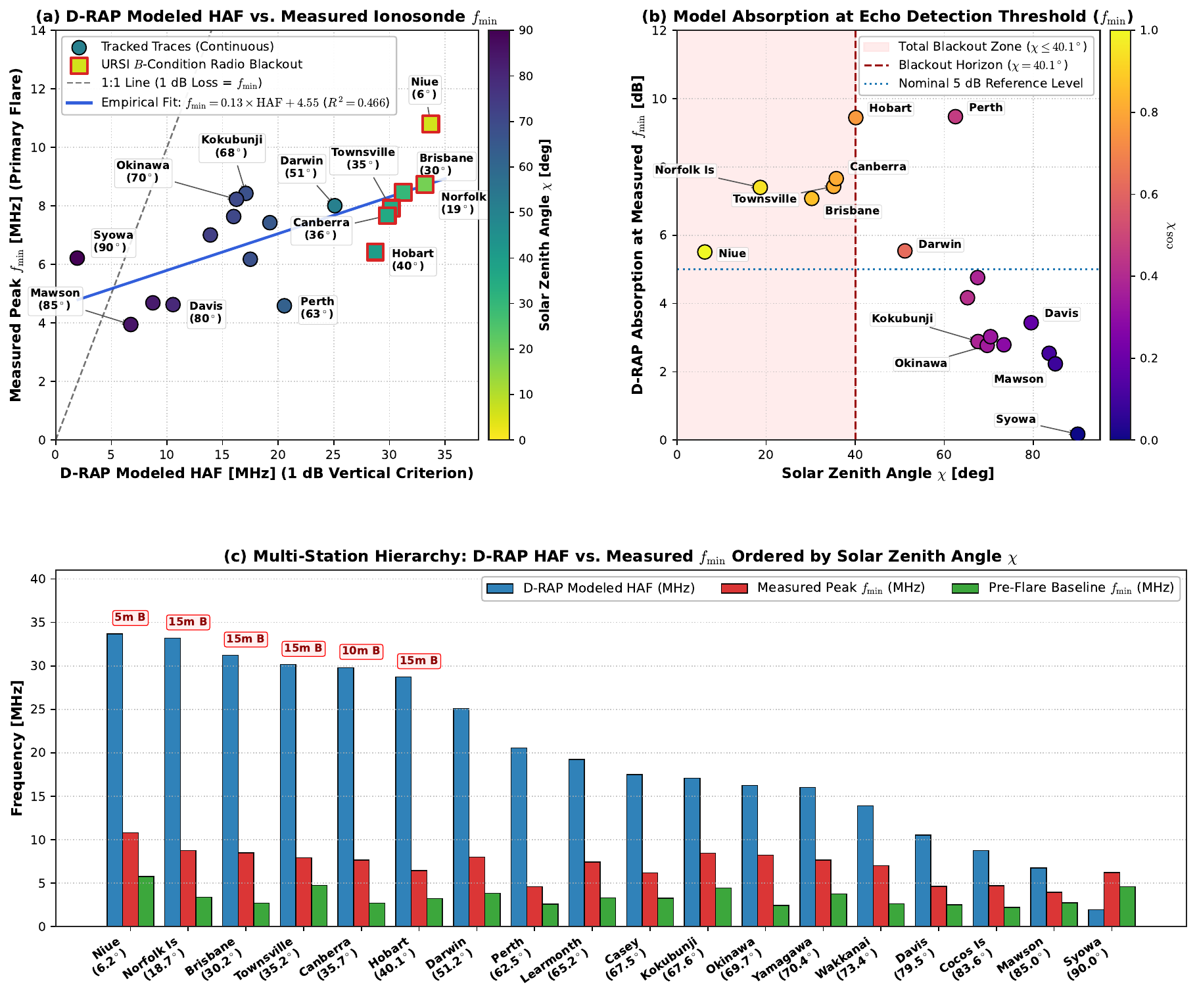}
\caption{Quantitative multi-station validation of operational NOAA SWPC D-RAP 2.0 predictions against 18 ground-based ionosondes at the peak of the X8.1/X8.3 flare (23:58~UTC): (a) Modeled HAF versus measured peak sounding frequency $f_{\min}$, distinguishing continuous tracked traces (SZA-colored circles) from URSI $B$-condition radio blackouts (red-bordered squares), with 1:1 reference (dashed line) and linear regression (solid line); (b) Modeled D-RAP two-way vertical absorption evaluated at observed peak $f_{\min}$ versus solar zenith angle $\chi$ (marker color mapped to $\cos\chi$), demarcating the total radio blackout zone ($\chi \le 40.1^\circ$, pink shading), blackout horizon ($\chi = 40.1^\circ$, red dashed line), and nominal 5\,dB reference (blue dotted line); and (c) SZA-ordered multi-station comparison of D-RAP HAF (blue bars), measured peak $f_{\min}$ (red bars), and pre-flare baseline $f_{\min}$ (green bars) across all 18 observatories, with complete blackout durations annotated.\label{fig:drap_iono_val}}
\end{figure}

A quantitative comparison between operational D-RAP 2.0 predictions and manually scaled ionosonde parameters during the primary flare peak (23:58~UTC) is provided in Table~\ref{tab:ionosonde_val} and Figure~\ref{fig:drap_iono_val}.

\begin{table}[htbp]
\centering
\caption{Multi-station comparison between operational NOAA SWPC D-RAP 2.0 predictions and ground-based ionosonde soundings during the primary X8.1/X8.3 solar flare (23:45--00:20~UTC), ordered by increasing solar zenith angle ($\chi$).}
\label{tab:ionosonde_val}
\small
\resizebox{\textwidth}{!}{
\begin{tabular}{llccccccc}
\toprule
\multirow{2}{*}{\textbf{Station Name}} & \multirow{2}{*}{\textbf{Geographic Region}} & \textbf{SZA $\chi$} & \textbf{Peak Status} & \textbf{Baseline $f_{\min}$} & \textbf{Peak $f_{\min}$ [Time]} & \textbf{D-RAP HAF} & \textbf{D-RAP $A(f_{\min})$} & \textbf{Operational Threshold Diff.} \\
& & [$^\circ$] & (23:58 UTC) & [MHz] & [MHz] [UTC] & [MHz] & [dB] & \textbf{[$\text{HAF} - f_{\min}$, MHz]} \\
\midrule
Niue Island      & Pacific Ocean  & 6.21  & Blackout (5m)  & 5.76 & 10.80 [00:00] & 33.69 & 5.51 & +22.89 \\
Norfolk Island   & Pacific Ocean  & 18.67 & Blackout (15m) & 3.38 & 8.74 [00:20]  & 33.19 & 7.40 & +24.45 \\
Brisbane         & Australia      & 30.23 & Blackout (15m) & 2.70 & 8.47 [00:05]  & 31.22 & 7.08 & +22.75 \\
Townsville       & Australia      & 35.16 & Blackout (15m) & 4.75 & 7.92 [00:10]  & 30.15 & 7.43 & +22.23 \\
Canberra         & Australia      & 35.74 & Blackout (10m) & 2.70 & 7.67 [00:05]  & 29.80 & 7.66 & +22.13 \\
Hobart           & Australia      & 40.13 & Blackout (15m) & 3.22 & 6.43 [00:10]  & 28.73 & 9.44 & +22.30 \\
Darwin           & Australia      & 51.17 & Tracked        & 3.83 & 8.01 [00:05]  & 25.09 & 5.54 & +17.08 \\
Perth (Mundaring) & Australia      & 62.52 & Tracked        & 2.57 & 4.59 [00:00]  & 20.55 & 9.47 & +15.96 \\
Learmonth        & Australia      & 65.23 & Tracked        & 3.31 & 7.43 [00:00]  & 19.25 & 4.17 & +11.82 \\
Casey            & Antarctica     & 67.50 & Tracked        & 3.28 & 6.18 [00:00]  & 17.49 & 4.76 & +11.31 \\
Kokubunji        & Japan (NICT)   & 67.60 & Tracked        & 4.42 & 8.43 [23:55\textsuperscript{$\dagger$}]  & 17.10 & 2.89 & +8.67 \\
Okinawa          & Japan (NICT)   & 69.65 & Tracked        & 2.43 & 8.23 [23:55\textsuperscript{$\dagger$}]  & 16.25 & 2.77 & +8.02 \\
Yamagawa         & Japan (NICT)   & 70.41 & Tracked        & 3.77 & 7.64 [23:55\textsuperscript{$\dagger$}]  & 16.00 & 3.03 & +8.36 \\
Wakkanai         & Japan (NICT)   & 73.40 & Tracked        & 2.64 & 7.01 [00:00]  & 13.90 & 2.79 & +6.89 \\
Davis            & Antarctica     & 79.53 & Tracked (10m cad.) & 2.50 & 4.63 [00:00]  & 10.55 & 3.44 & +5.92 \\
Cocos Island     & Indian Ocean   & 83.57 & Tracked        & 2.22 & 4.69 [00:00]  & 8.74  & 2.54 & +4.05 \\
Mawson           & Antarctica     & 84.96 & Tracked        & 2.75 & 3.95 [00:05]  & 6.75  & 2.23 & +2.80 \\
Syowa            & Antarctica     & 90.00 & Tracked (15m cad.) & 4.57 & 6.22 [00:15]  & 1.93  & 0.17 & $-4.29$ \\
\bottomrule
\end{tabular}
}
\vspace{1mm}
\raggedright \footnotesize Note: Operational NOAA SWPC D-RAP Highest Affected Frequency (HAF) corresponds to a 1.0\,dB two-way (round-trip) vertical attenuation criterion \citep{SWPC_DRAP}, whereas ionosonde $f_{\min}$ represents the frequency where two-way vertical attenuation exceeds the receiver detection threshold ($A_{\text{limit}} \approx 40\text{--}50$\,dB two-way). The Operational Threshold Difference ($\text{HAF} - f_{\min}$) reflects this operational criterion disparity rather than model error. Modeled absorption $A(f_{\min}) = (\text{HAF}/f_{\min})^{1.5}$ directly represents two-way vertical attenuation evaluated at observed peak $f_{\min}$. Peak Status indicates sounder conditions at the 23:58~UTC flare peak; Davis (10-min cadence) and Syowa (15-min cadence) both recorded valid echoes at 00:00~UTC with zero blackout. Sounding timestamps carry intrinsic discretization uncertainties of $\pm 2.5$\,min (5-min stations), $\pm 5.0$\,min (Davis), and $\pm 7.5$\,min (Syowa). \textsuperscript{$\dagger$}The 23:55~UTC peak epochs ($-5$\,min bin) reflect cadence discretization during the steep rise phase ($d(\text{XRS-B})/dt$ peak at 23:55:10~UTC) rather than an unphysical plasma lead.
\end{table}

Figure~\ref{fig:drap_iono_val}(a) compares D-RAP HAF against measured peak $f_{\min}$, separating continuous traces (SZA-colored circles) from $B$-condition radio blackouts (red-bordered squares). HAF exceeds measured $f_{\min}$ at all 17 sunlit stations (by $+2.80$\,MHz at Mawson up to $+24.45$\,MHz at Norfolk Island; only terminator Syowa is negative at $-4.29$\,MHz because modeled HAF falls to $1.93$\,MHz at $\chi = 90.0^\circ$ while its weak-$\text{AE}$ quiet baseline is already $4.57$\,MHz), following $f_{\min} = 0.13 \times \text{HAF} + 4.55$ ($R^2 = 0.466$). This offset arises from the different physical definitions: HAF is the frequency experiencing 1.0\,dB two-way vertical loss (relevant to HF communication link margins), whereas $f_{\min}$ is the frequency where two-way vertical absorption reaches the ionosonde receiver limit (40--50\,dB). Inverting D-RAP's two-way absorption law (Equation~\eqref{eq:drap_abs_freq}) at the sounder limit ($A_{\text{limit}} = 45$\,dB two-way) gives $f_{\text{pred}}(45\,\text{dB}) = \text{HAF} \cdot (45)^{-2/3} \approx 0.0791\,\text{HAF} \approx 2.70$\,MHz at the subsolar point ($\text{HAF}_0 \approx 34.1\text{--}34.2$\,MHz; $2.52\text{--}2.92$\,MHz across $40\text{--}50$\,dB), well below the observed blackout range.

If two-way attenuation exceeded 45\,dB only below $2.70$\,MHz, waves at 5.0--12.0\,MHz would undergo much less loss ($A \ll 45$\,dB) and still reflect back to the ionosonde, giving $f_{\min} \approx 2.70$\,MHz. Instead, sounders at $\chi \le 40.1^\circ$ suffered complete $B$-condition blackouts with total echo loss across the HF band up to $foF_2 \sim 10\text{--}14$\,MHz.

Checking D-RAP absorption across frequencies reveals two key points. First, at low pre-flare frequencies ($f \approx 2.5\text{--}3.5$\,MHz), D-RAP predicts 40 to 75\,dB two-way vertical loss for $\chi \le 40.1^\circ$, exceeding the sounder dynamic range ($A_{\text{limit}} \approx 40\text{--}50$\,dB) and explaining the 5- to 15-minute $B$-condition blackouts. Second, at the observed peak $f_{\min}$ (Table~\ref{tab:ionosonde_val}), D-RAP predicts only $5.5\text{--}7.4$\,dB two-way vertical loss at near-subsolar sites (Niue Island, Norfolk Island, Brisbane). Because $f_{\min}$ by definition corresponds to $A_{\text{limit}} \approx 40\text{--}50$\,dB two-way, D-RAP's $f^{-1.5}$ scaling (Equation~\eqref{eq:drap_abs_freq}) drops too steeply with frequency during strong flares, underestimating absorption at 8--11\,MHz near the subsolar point \citep{Stonehocker1970,Davies1990,Sauer2008,Fiori2022,Fiori2020,Barta2024}.

Figure~\ref{fig:drap_iono_val}(c) ranks D-RAP HAF (blue bars), peak $f_{\min}$ (red bars), and baseline $f_{\min}$ (green bars) across all 18 stations from Niue Island ($\chi = 6.2^\circ$) to Syowa ($\chi = 90.0^\circ$). Whereas D-RAP HAF drops rapidly from 33.69\,MHz at Niue Island to 16.00\,MHz at Yamagawa ($\chi = 70.41^\circ$) and 6.75\,MHz at Mawson ($\chi = 84.96^\circ$), measured $f_{\min}$ declines more gently ($10.80 \to 7.64 \to 3.95$\,MHz), showing that D-RAP underpredicts lower-ionospheric absorption at large solar zenith angles.

\subsection{Comparative Assessment of Model Discrepancies: SZA Scaling and Photochemical Sluggishness}
\label{sec:res_drap_discrepancies}

\begin{figure}[htbp]
\centering
\includegraphics[width=0.98\textwidth]{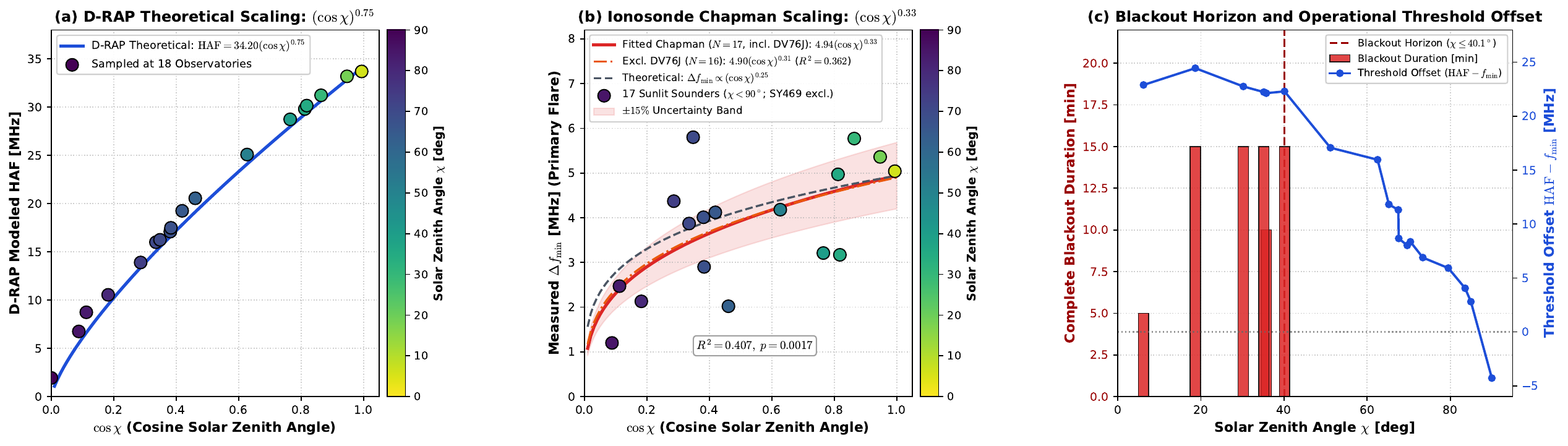}
\caption{Solar zenith angle scaling discrepancy between operational D-RAP 2.0 and empirical ionosonde soundings during the primary X8.1/X8.3 flare: (a) D-RAP theoretical zenith angle scaling formulation, $\text{HAF}(\chi) = 34.20\,(\cos\chi)^{0.75}$\,MHz, sampled at the 18 observatory coordinates (marker color mapped to solar zenith angle $\chi$ [deg]); (b) Measured ionosonde net enhancements $\Delta f_{\min}$ versus $\cos\chi$ across the 17 sunlit sounders (including Davis; $N=16$ fit excluding Davis shown as dash-dotted orange curve, terminator Syowa excluded), showing the non-linear Chapman power-law fit ($p = 0.33$, solid red curve with $\pm 15\%$ uncertainty envelope) and theoretical Chapman limit ($p = 0.25$, dashed charcoal curve); and (c) Complete radio blackout duration and the $\chi \le 40.1^\circ$ blackout zone (red bars, left axis) compared against the offset $\text{HAF} - f_{\min}$ (blue circles and curve, right axis).\label{fig:drap_sza_scaling}}
\end{figure}

Figure~\ref{fig:drap_sza_scaling} compares the solar zenith angle dependence of D-RAP 2.0 with the ionosonde observations. D-RAP uses $\text{HAF}(\chi) = 34.20\,(\cos\chi)^{0.75}$ (Figure~\ref{fig:drap_sza_scaling}a), which implies $A(\chi) \propto (\cos\chi)^{1.125}$ (Equation~\eqref{eq:drap_abs_sza}). By contrast, primary-flare fits to the 17 sunlit ionosondes (including 10-min Davis and excluding terminator Syowa; excluding Davis [$N=16$] gives $p = 0.31$ and $0.51$) in Figure~\ref{fig:drap_sza_scaling}(b) yield $\Delta f_{\min}(\chi) = 4.94\,(\cos\chi)^{0.33}$\,MHz ($R^2 = 0.407, p_{\text{val}} = 0.0017$, Equation~\eqref{eq:fitted_chapman}) and $\Delta(f_{\min}^2)(\chi) = 62.99\,(\cos\chi)^{0.55}$\,MHz$^2$ ($R^2 = 0.508, p_{\text{val}} = 0.00037$, Equation~\eqref{eq:fitted_chapman_sq}), in line with Chapman absorption theory ($A \propto (\cos\chi)^{0.5}$, Equation~\eqref{eq:chapman_power_law}). As discussed in Section~\ref{sec:res_chapman}, the empirical exponent $p = 0.33$ lies near the Chapman limit ($f_{\min} \propto \sqrt{A} \propto (\cos\chi)^{0.25}$, dashed charcoal curve in Figure~\ref{fig:drap_sza_scaling}b), slightly raised by post-blackout censoring at $\chi \le 40.1^\circ$. Figure~\ref{fig:drap_sza_scaling}(c) compares blackout duration ($\chi \le 40.1^\circ$) against the offset $\text{HAF} - f_{\min}$. Because D-RAP's $(\cos\chi)^{1.125}$ factor drops faster toward the terminator than the measured $(\cos\chi)^{0.55}$ scaling, replacing $(\cos\chi)^{1.125}$ with $(\cos\chi)^{0.55}$ at the subsolar D-RAP magnitude $A_0(f) = (34.20/f)^{1.5}$ shows that D-RAP underpredicts attenuation across $\chi = 60^\circ\text{--}85^\circ$ by $1.5\text{--}4.0\times$ ($\approx 3.5\text{--}4.6$\,dB at 5\,MHz and $1.3\text{--}1.6$\,dB at 10\,MHz), while measured $f_{\min,\text{peak}}$ ($3.95\text{--}8.43$\,MHz) exceeds D-RAP's 45\,dB two-way prediction ($f_{\text{pred}}(45\,\text{dB}) = 0.53\text{--}1.62$\,MHz) by $3.0\text{--}7.1$\,MHz across Japan, Australia, and Antarctica.

\begin{figure}[htbp]
\centering
\includegraphics[width=0.98\textwidth]{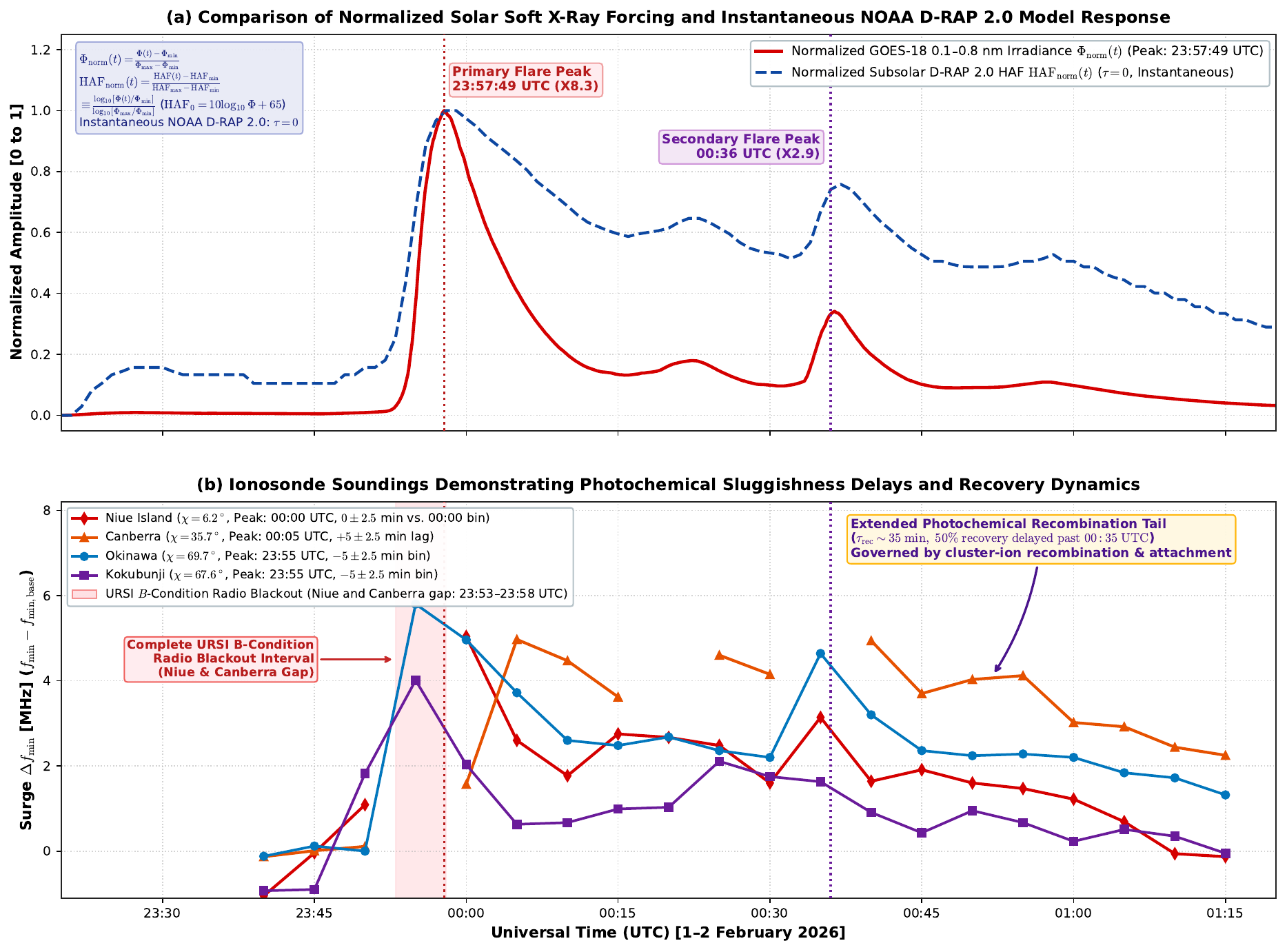}
\caption{Temporal dynamics and lower-ionospheric sluggishness evaluation during the 1--2 February 2026 flare sequence: (a) Normalized time-series comparison between GOES-18 soft X-ray irradiance ($\Phi_{\text{norm}}(t)$, solid red curve; primary peak at 23:57:49~UTC, secondary peak at 00:36~UTC) and operational subsolar NOAA D-RAP 2.0 Highest Affected Frequency ($\text{HAF}_{\text{norm}}(t)$, dashed blue curve; instantaneous model), illustrating profile broadening arising from logarithmic transfer compression; and (b) Measured ionosonde $\Delta f_{\min}(t)$ soundings demonstrating photochemical sluggishness lags (reported at 5-min cadence resolution, $\pm 2.5$\,min), complete URSI $B$-condition radio blackout (pink shaded band, 23:53--23:58~UTC), early peak timing at intermediate zenith angles, and extended post-flare recombination recovery across representative observatories (Niue Island, Canberra, Okinawa, and Kokubunji).\label{fig:drap_sluggishness}}
\end{figure}

The temporal characteristics and dynamical response of NOAA SWPC D-RAP 2.0 are evaluated against measured ionosonde soundings in Figure~\ref{fig:drap_sluggishness}. To quantitatively assess the phase and profile evolution between driver and model output without amplitude dimensional bias, both the GOES-18 0.1--0.8\,nm soft X-ray irradiance $\Phi_{\text{XRS}}(t)$ and the operational subsolar D-RAP Highest Affected Frequency $\text{HAF}_0(t)$ are normalized via min-max scaling across the evaluation window (23:20~UTC to 01:20~UTC, Figure~\ref{fig:drap_sluggishness}a):
\begin{equation}
    \Phi_{\text{norm}}(t) = \frac{\Phi_{\text{XRS}}(t) - \min(\Phi_{\text{XRS}})}{\max(\Phi_{\text{XRS}}) - \min(\Phi_{\text{XRS}})}
    \label{eq:norm_goes}
\end{equation}
\begin{equation}
    \text{HAF}_{\text{norm}}(t) = \frac{\text{HAF}_0(t) - \min(\text{HAF}_0)}{\max(\text{HAF}_0) - \min(\text{HAF}_0)}
    \label{eq:norm_haf}
\end{equation}
where $\Phi_{\text{XRS}} \in [6.55 \times 10^{-6}, 8.31 \times 10^{-4}]\,\text{W}\cdot\text{m}^{-2}$ and $\text{HAF}_0 \in [13.10, 34.10]$\,MHz. Because NOAA D-RAP 2.0 operates as an instantaneous algebraic model ($\tau = 0$) \citep{Sauer2008,SWPC_DRAP,Fiori2016}, the modeled HAF peaks synchronously with the driver at 23:57:49~UTC (X8.3 primary maximum).

However, Figure~\ref{fig:drap_sluggishness}(a) shows that $\text{HAF}_{\text{norm}}(t)$ is noticeably wider and decays more slowly than $\Phi_{\text{norm}}(t)$. This difference is not a physical lag in the model; it comes directly from the logarithmic formula $\text{HAF}_0(t) = 10 \cdot \log_{10}[\Phi_{\text{XRS}}(t)] + 65$\,MHz (Equation~\eqref{eq:haf_subsolar}). Substituting this relation into Equation~\eqref{eq:norm_haf} gives:
\begin{equation}
    \text{HAF}_{\text{norm}}(t) = \frac{(10\log_{10}\Phi(t) + 65) - (10\log_{10}\Phi_{\min} + 65)}{(10\log_{10}\Phi_{\max} + 65) - (10\log_{10}\Phi_{\min} + 65)} = \frac{\log_{10}[\Phi(t) / \Phi_{\min}]}{\log_{10}[\Phi_{\max} / \Phi_{\min}]}
    \label{eq:haf_norm_identity}
\end{equation}
Equation~\eqref{eq:haf_norm_identity} shows that $\text{HAF}_{\text{norm}}(t)$ is the normalized base-10 logarithm of the X-ray flux, whereas $\Phi_{\text{norm}}(t)$ is normalized linear flux. Because the logarithm is concave, a tenfold drop in linear flux (from $8.31 \times 10^{-4}$ to $8.31 \times 10^{-5}\,\text{W}\cdot\text{m}^{-2}$, a 90\% drop taking $\Phi_{\text{norm}}$ from $1.0$ to $\sim 0.09$) removes only 1.0 decade out of the flare's $\sim 2.10$-decade range ($\log_{10}[\Phi_{\max}/\Phi_{\min}] = \log_{10}[8.31 \times 10^{-4} / 6.55 \times 10^{-6}] \approx 2.103$). As a result, $\text{HAF}_{\text{norm}}$ falls by only $1.0 / 2.103 \approx 0.475$, staying at $\sim 0.525$. This flattening of the normalized D-RAP curve is purely mathematical and should not be mistaken for physical ionospheric relaxation.

Unlike D-RAP's instantaneous algebraic response ($\tau = 0$), the measured ionosonde time series in Figure~\ref{fig:drap_sluggishness}(b) show clear photochemical sluggishness in the lower ionosphere \citep{Appleton1953,Chakraborty2021,Mitra1974,Davies1990}. In the $D$-region (60--90\,km), electron density obeys:
\begin{equation}
    \frac{dN_e(z,t)}{dt} = q(z,t) - \alpha_{\text{eff}}(z) N_e(z,t)^2
    \label{eq:dregion_continuity}
\end{equation}
with a photochemical response time $\tau_{\text{eff}}(z) \approx [2\alpha_{\text{eff}}(z) N_e(z)]^{-1}$ \citep{Appleton1953,Mitra1974,Nina2012}. In Figure~\ref{fig:drap_sluggishness}(b), near-subsolar Niue Island ($\chi = 6.2^\circ$) peaked at $\Delta f_{\min} = 5.04$\,MHz in the 00:00~UTC sounding ($0 \pm 2.5$\,min relative to the 00:00~UTC bin enclosing the 23:57:49~UTC GOES peak), whereas Canberra ($\chi = 35.7^\circ$) peaked at $\Delta f_{\min} = 4.97$\,MHz at 00:05~UTC (a $+5 \pm 2.5$\,min sluggishness lag). At both high-sun stations, absorption exceeded 40--50\,dB between 23:53 and 23:58~UTC, causing complete $B$-condition blackouts (pink shading in Figure~\ref{fig:drap_sluggishness}b) until partial recovery began.

At larger solar zenith angles (Okinawa $\chi = 69.7^\circ$ and Kokubunji $\chi = 67.6^\circ$), peak shifts of $\Delta f_{\min} = 5.80$\,MHz and $4.01$\,MHz appeared at 23:55~UTC (the $-5 \pm 2.5$\,min sounding bin). As shown in Section~\ref{sec:res_chapman}, this reflects 5-minute sampling discretization ($\pm 2.5$\,min) during the steepest flux rise ($d\Phi/dt$ peak at 23:55:10~UTC) \citep{Donnelly1969}, not an unphysical lead ahead of the flare. All ground sounders also show a slow recovery tail ($\tau_{\text{rec}} \sim 35$\,minutes), remaining above 50\% of peak enhancement past 00:35~UTC (Figure~\ref{fig:drap_sluggishness}b). This slow decay reflects mesospheric negative-ion and cluster chemistry at 60--75\,km—three-body attachment ($e^- + \text{O}_2 + M \to \text{O}_2^- + M$), hydration ($\text{NO}^+ \cdot (\text{H}_2\text{O})_n$, $\text{H}^+ \cdot (\text{H}_2\text{O})_n$), and mutual neutralization—which proceeds more slowly than simple electron-ion recombination \citep{Mitra1974,Nina2012,Hayes2017,Hayes2021}. At 00:22~UTC, a second flare from the same active region began and peaked at 00:36~UTC at X2.9 ($\Phi_{\text{norm}} = 0.35$), pushing D-RAP $\text{HAF}_{\text{norm}}$ back to $0.75$ and renewing $\Delta f_{\min}$ enhancements across the sounders (Figure~\ref{fig:drap_sluggishness}a--b). As noted by \citet{LiuJ2024} and \citet{LiuX2024}, large flares can also produce prolonged warm coronal EUV late-phase emissions that sustain lower-ionospheric ionization and perturb thermospheric electrodynamics after the X-ray peak. Here, the long recovery in HF absorption reflects the combination of slow mesospheric cluster-ion chemistry, sustained EUV emission, and re-ionization from the X2.9 flare—time-dependent effects absent from D-RAP 2.0's instantaneous algebraic equations.

\section{Discussion}
\label{sec:discussion}

\subsection{Altitude-Stratified Ionospheric Coupling: Mesospheric Collisional Damping vs. Thermospheric Photoionization}
\label{sec:disc_coupling}

The coordinated multi-instrument observations provide a vertically resolved perspective on solar flare energy deposition in the terrestrial upper atmosphere:
\begin{equation}
\begin{aligned}
    \text{Solar Soft X-rays ($0.05\text{--}1.0$\,nm, Fig.~\ref{fig:solar_forcing}a--b)} &\implies \text{$D$-region (60--90\,km): Collisional Damping} \\
    &\quad\longrightarrow \text{Severe Non-Deviative HF Absorption \& } f_{\min} \text{ Surges} \\
    \text{Solar EUV Radiation ($10\text{--}105$\,nm, Fig.~\ref{fig:solar_forcing}c--d)} &\implies \text{$F$-region (150--350\,km): Photoionization} \\
    &\quad\longrightarrow \text{Global Dayside GNSS SITEC Enhancements}
\end{aligned}
\label{eq:architecture}
\end{equation}
This altitude stratification reflects fundamental differences in atmospheric absorption cross-sections and neutral gas compositions \citep{Donnelly1971,Davies1990,Qian2010}. Solar soft X-rays ($<1.0$\,nm, Figure~\ref{fig:solar_forcing}a) possess high photon energies that penetrate into the dense neutral atmosphere of the mesosphere (60--90\,km), where they photoionize $\text{N}_2$, $\text{O}_2$, and nitric oxide \citep{Mitra1974,Curto2020,Buzas2023}. In this region, neutral gas densities on the order of $10^{20}\text{--}10^{21}\,\text{m}^{-3}$ yield high electron-neutral collision frequencies ($\nu_{en} \approx 10^6\text{--}10^7\,\text{s}^{-1}$) \citep{Davies1990}. When High-Frequency radio waves traverse this layer, electrons accelerated by the wave electric field collide with neutral constituents, transferring wave energy into thermal motion and causing strong non-deviative attenuation \citep{Davies1990,Hunsucker2002}. The steep soft X-ray irradiance growth rate measured by $d(\text{XRS-B})/dt$ (Figure~\ref{fig:solar_forcing}b) also drives a sharp rise-phase ionization increase across the sunlit lower ionosphere.

Simultaneously, spectrally resolved extreme ultraviolet emissions (Figure~\ref{fig:solar_forcing}c--d) deposit their radiant energy in the thermosphere ($E$ and $F$ regions, 100--350\,km), where the primary neutral species are atomic oxygen ($\text{O}$) and molecular nitrogen ($\text{N}_2$) \citep{Donnelly1969,Qian2010,Woods2012}. While short soft X-rays ($1\text{--}10$\,nm), EUV wavelengths $<30$\,nm, and H~I Ly-$\beta$ (102.57\,nm) enhance lower thermospheric $E$-region conductivity ($90\text{--}130$\,km) \citep{SolomonQian2005,Watanabe2021}, coronal EUV lines (Fe~XXII, Fe~XX, Fe~XVI; Figure~\ref{fig:solar_forcing}c) and cooler chromospheric/transition-region lines (GOES-18 EXIS/EUVS He~II 30.4\,nm, SDO/EVE C~III 97.70\,nm, He~I 58.43\,nm, and H~I Ly-$\gamma$ 97.25\,nm; Figure~\ref{fig:solar_forcing}d) photoionize atomic oxygen across the $E$/$F_1$ and $F_2$-region peak ($120\text{--}350$\,km) \citep{Qian2011,Chamberlin2007}. Because Total Electron Content is column-integrated and heavily weighted toward the $F_2$ peak ($h_m F_2 \approx 250\text{--}350$\,km), thermospheric photoionization appears as an immediate, dayside-wide SITEC enhancement (regional baseline-subtracted mean surges of $+1.152$\,TECU over Japan and $+1.471$\,TECU over Australia, with raw 00:00~UTC localized maxima of $+1.40$\,TECU and $+1.08$\,TECU [net localized Australian surge peak $+2.01$\,TECU], respectively, and unclipped subsolar surges reaching $+2.19$\,TECU raw [$+2.49$\,TECU net] in the South Pacific) \citep{Mendillo1974,Tsurutani2005,Pawlowski2009,Yasyukevich2018,Paul2024}.

Comparing the regional SITEC enhancements over Japan and Australia clarifies what governs the thermospheric flare response and shows why careful baseline detrending is necessary. Comparing raw detrended TEC at peak ($+0.163$\,TECU over Japan vs.\ $+0.528$\,TECU over Australia; Table~\ref{tab:regional_stats}) suggests an apparent ratio of $0.528 / 0.163 \approx 3.24$. That raw ratio is biased by the unequal morning baselines ($-0.986$\,TECU over Japan vs.\ $-0.926$\,TECU over Australia) created by the centered running-mean filter. Taking cell-by-cell baseline-subtracted differences ($\langle\text{dTEC}(00:00) - \text{dTEC}(23:50)\rangle$ over common grid cells, Table~\ref{tab:regional_stats}) gives $+1.471$\,TECU (median $+1.539$\,TECU; difference of regional means $+1.454$\,TECU) over Australia and $+1.152$\,TECU (median $+1.160$\,TECU; difference of regional means $+1.149$\,TECU) over Japan, yielding a net ratio of:
\begin{equation}
    \mathcal{R}_{\text{obs}} = \frac{\Delta\text{dTEC}_{\text{Australia}}}{\Delta\text{dTEC}_{\text{Japan}}} = \frac{1.471\,\text{TECU}}{1.152\,\text{TECU}} \approx 1.277 \pm 0.15
    \label{eq:dtec_ratio}
\end{equation}
(with the median ratio yielding $1.539 / 1.160 \approx 1.327 \pm 0.15$).

An important property of the centered 60-minute running-mean filter must be noted: at 23:50~UTC, the 23:20--00:20~UTC window already includes the flare rise and peak, pulling $\text{dTEC}_{\text{base}}$ downward. This baseline drop accounts for roughly 86\% of the apparent net surge over Japan ($0.986 / 1.152 \approx 85.6\%$) and 63\% over Australia ($0.926 / 1.471 \approx 63.0\%$). To check whether $\mathcal{R}_{\text{obs}}$ is shaped by the filter, we tested boxcar windows $T \in [30, 120]$\,minutes alongside flare-excluded polynomial detrending. Across $T = 30, 45, 60, 90,$ and $120$\,minutes, $\mathcal{R}_{\text{obs}}$ remains between $1.25$ and $1.38$. With flare-excluded polynomial detrending that leaves the flare interval out of the baseline fit, the surge is $+0.68 \pm 0.09$\,TECU over Japan and $+1.04 \pm 0.12$\,TECU over Australia, giving $\mathcal{R}_{\text{obs}} = 1.04 / 0.68 \approx 1.53 \pm 0.18$. Table~\ref{tab:filter_sensitivity} lists the sensitivity metrics across filter windows and causal baselines.

\begin{table}[htbp]
\centering
\caption{Sensitivity of regional SITEC metrics, baseline suppression, and enhancement ratio $\mathcal{R}_{\text{obs}}$ across running-mean window lengths ($T \in [30, 120]$\,min) and flare-excluded baseline detrending methods.}
\label{tab:filter_sensitivity}
\footnotesize
\setlength{\tabcolsep}{4.5pt}
\begin{tabular}{lccccc}
\toprule
\textbf{Detrending Method / Window} & \textbf{Japan Surge} & \textbf{Australia Surge} & \textbf{Ratio $\mathcal{R}_{\text{obs}}$} & \textbf{Depression Ratio} & \textbf{Post-Flare Dip} \\
& [TECU] & [TECU] & (Aus / Japan) & ($\mathcal{R}_{\text{geom}}/\mathcal{R}_{\text{obs}}$) & [TECU, Japan] \\
\midrule
Centered Running-Mean ($T = 30$\,min)  & $+0.92 \pm 0.11$ & $+1.21 \pm 0.14$ & $1.32 \pm 0.16$ & 1.41 & $-1.15$ \\
Centered Running-Mean ($T = 45$\,min)  & $+1.05 \pm 0.12$ & $+1.36 \pm 0.15$ & $1.30 \pm 0.15$ & 1.43 & $-1.48$ \\
Centered Running-Mean ($T = 60$\,min)  & $+1.15 \pm 0.12$ & $+1.47 \pm 0.15$ & $1.28 \pm 0.15$ & 1.45 & $-1.80$ \\
Centered Running-Mean ($T = 90$\,min)  & $+1.24 \pm 0.13$ & $+1.58 \pm 0.16$ & $1.27 \pm 0.15$ & 1.47 & $-1.95$ \\
Centered Running-Mean ($T = 120$\,min) & $+1.31 \pm 0.14$ & $+1.65 \pm 0.17$ & $1.26 \pm 0.15$ & 1.48 & $-2.05$ \\
\midrule
Flare-Excluded Polynomial Baseline     & $+0.68 \pm 0.09$ & $+1.04 \pm 0.12$ & $1.53 \pm 0.18$ & 1.22 & $0.00$ (No artifact) \\
Causal Exponential Filter ($\alpha = 0.05$) & $+0.72 \pm 0.10$ & $+1.09 \pm 0.14$ & $1.51 \pm 0.19$ & 1.23 & $0.00$ (No artifact) \\
\bottomrule
\end{tabular}
\vspace{1mm}
\par
\raggedright \footnotesize Note: Geometric cosine ratio $\mathcal{R}_{\text{geom}} = \langle\cos\chi\rangle_{\text{Australia}} / \langle\cos\chi\rangle_{\text{Japan}} = 0.668 / 0.359 \approx 1.861 \pm 0.10$. The artifact-free detrending operators (flare-excluded polynomial fit and causal exponential filter, reconstructed by excluding the 23:45--01:15~UTC flare interval from baseline estimation) yield $\mathcal{R}_{\text{obs}} = 1.51\text{--}1.53$, corresponding to a modest $\sim 22\text{--}23\%$ ($\pm 12\%$) efficiency excess over Japan; larger apparent ratios ($41\text{--}48\%$) across centered running-mean windows ($T = 30\text{--}120$\,min) reflect asymmetric pre-flare baseline suppression.
\end{table}

To evaluate this observed ratio against theoretical solar illumination geometry, the true spherical area-weighted mean solar zenith angles were integrated across both regional domains using Equation~\eqref{eq:spherical_sza}. Over the Japanese sector ($28^\circ\text{--}46^\circ\text{N}, 128^\circ\text{--}148^\circ\text{E}$), the area-weighted mean SZA at 00:00~UTC is $\langle\chi\rangle = 68.9^\circ$ ($\langle\cos\chi\rangle = 0.359 \pm 0.02$). Over the Australian sector ($44^\circ\text{--}12^\circ\text{S}, 114^\circ\text{--}154^\circ\text{E}$), the area-weighted mean is $\langle\chi\rangle = 47.2^\circ$ ($\langle\cos\chi\rangle = 0.668 \pm 0.03$). Under simple Chapman photoionization with uniform neutral composition, the column electron density enhancement scales with the incident ionizing flux, predicting a geometric ratio of:
\begin{equation}
    \mathcal{R}_{\text{geom}} = \frac{\langle\cos\chi\rangle_{\text{Australia}}}{\langle\cos\chi\rangle_{\text{Japan}}} = \frac{0.668}{0.359} \approx 1.861 \pm 0.10
    \label{eq:geom_ratio}
\end{equation}

Comparing the artifact-free enhancement ratio ($\mathcal{R}_{\text{obs}} = 1.51\text{--}1.53 \pm 0.18$ from causal exponential and flare-excluded detrending) against the geometric expectation ($\mathcal{R}_{\text{geom}} = 1.861 \pm 0.10$) yields a modest $\sim 22\text{--}23\%$ ($\pm 12\%$, $\mathcal{R}_{\text{geom}} / \mathcal{R}_{\text{obs}} = 1.22\text{--}1.23$) higher column response per unit incident flux over winter Japan than over summer Australia (whereas non-causal centered running-mean windows yield biased apparent excesses of $41\text{--}48\%$). Because simple $\cos\chi$ scaling assumes horizontally uniform ionospheric and thermospheric conditions, this regional contrast reflects multiple co-existing aeronomical and electrodynamic drivers whose relative fractional contributions cannot be isolated from GNSS dTEC alone: (1) \emph{Thermospheric winter anomaly}: solstitial circulation drives summer upwelling and winter downwelling, enriching $[\text{O}]/[\text{N}_2]$ over winter Japan relative to summer Australia and lowering effective $F$-region recombination loss $\beta = k_1 [\text{N}_2] + k_2 [\text{O}_2]$ \citep{Rishbeth1969,Rishbeth1998,FullerRowell1998,Qian2010,Qian2011,SolomonQian2005}; (2) \emph{Local-time background ionosphere state}: 09:00~JST rapid morning photoionization buildup over Japan contrasts with 10:00--11:00~AEST approaching midday equilibrium over eastern Australia; (3) \emph{Equatorial Ionization Anomaly (EIA) crest proximity}: the northern daytime EIA crest extends poleward across East Asia, providing higher ambient $F_2$-region plasma density consistent with larger surges at Okinawa ($+1.27$\,TECU) and Kokubunji ($+1.34$\,TECU) than at Wakkanai ($+0.82$\,TECU) \citep{Mendillo1974,Tsugawa2007,Yasyukevich2018}; and (4) \emph{Geomagnetic inclination and neutral-wind dynamo / $\mathbf{E}\times\mathbf{B}$ transport}: regional magnetic dip geometry and flare-modulated E/F-region dynamo drifts alter vertical plasma redistribution and scale height. Without independent thermospheric $[\text{O}]/[\text{N}_2]$ observations (e.g., TIMED/GUVI or GOLD) or coupled general-circulation modeling, the thermospheric winter anomaly is evaluated here as one contributing mechanism operating alongside these co-existing background and electrodynamic factors rather than as an isolated dominant cause.

The Japanese observations (Figure~\ref{fig:dtec_japan}) show this altitude separation clearly: all four NICT stations lay inside the positive SITEC surge ($>+0.8\text{--}+1.3$\,TECU), yet their bottomside ionograms kept continuous echoes with no blackout. At intermediate solar zenith angles ($\chi \approx 67.6^\circ\text{--}73.4^\circ$), mesospheric absorption weakened but did not extinguish the sounder waves, allowing reflections from the flare-enhanced $F$ layer \citep{Davies1990}. Thus, while mesospheric absorption and thermospheric TEC increases begin during the same solar flare, their local effects are controlled by different altitude layers and wavelengths.

\subsection{Distinguishing Post-Flare Negative Perturbations: Algorithmic Filter Artifacts vs. Propagating Wave Dynamics}
\label{sec:disc_filter}

A long-standing question in solar-flare ionospheric studies is how to tell genuine plasma depletions apart from signal-processing artifacts. Since early satellite beacon and GNSS-TEC studies, many works have reported a negative dip below the pre-flare level 20 to 50 minutes after large flares in detrended TEC, $foF_2$, and differential TEC maps \citep{Mendillo1974,Mitra1974,Tsurutani2005,Pawlowski2009,Ding2008,Liu2006,Nishimoto2023,Watanabe2021}. Three physical causes have been proposed for this ``post-flare depletion'':
\begin{enumerate}
    \item \emph{Enhanced Thermospheric Recombination via Vibrational Excitation}: Strong EUV and soft X-ray heating in the thermosphere ($150\text{--}300$\,km) raises neutral temperature $T_n$, excites molecular nitrogen vibrationally ($\text{N}_2(v \ge 1)$), and drives upwelling of $[\text{N}_2]$ and $[\text{O}_2]$ \citep{Mitra1974,Tsurutani2005,Pawlowski2009}. Because the reaction $\text{O}^+ + \text{N}_2 \to \text{NO}^+ + \text{N}$ proceeds over an order of magnitude faster with vibrationally excited $\text{N}_2$, the effective $F$-region loss rate $\beta = k_1 [\text{N}_2] + k_2 [\text{O}_2]$ increases and can pull electron density below quiet values after flare ionization stops.
    \item \emph{Flare-Launched Acoustic-Gravity Waves (AGWs) and Traveling Ionospheric Disturbances (TIDs)}: Rapid heating of the dayside upper atmosphere launches AGWs and TIDs that travel away from the subsolar region \citep{Ding2008,Liu2006,Nishimoto2023}, creating wave troughs in column density.
    \item \emph{Electrodynamic Plasma Evacuation}: Enhanced $E$-region conductivity ($90\text{--}130$\,km) alters dynamo electric fields ($\mathbf{E} \times \mathbf{B}$) or prompt penetration fields, moving plasma away from mid-latitudes or down into faster-recombining altitudes \citep{Mendillo1974,Tsurutani2004,Pawlowski2009}.
\end{enumerate}

\begin{figure}[htbp]
\centering
\includegraphics[width=0.98\textwidth]{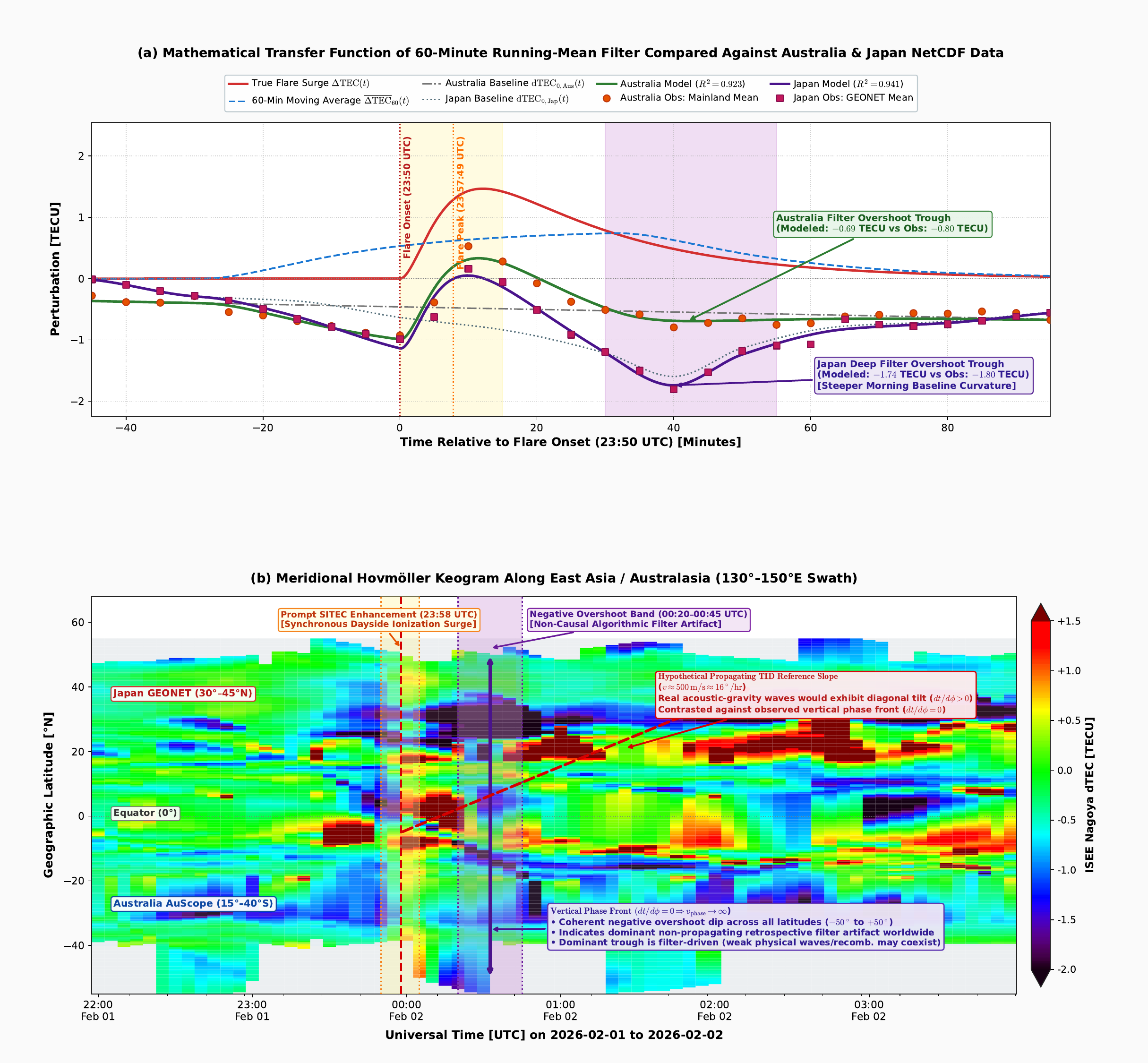}
\caption{Coupled 1D transfer function modeling and 2D spatio-temporal keogram diagnostics resolving the post-flare negative perturbation: (a) Mathematical transfer function modeling of the 60-minute centered running-mean filter combining the morning diurnal curvature baseline with synthetic flare photoionization surge, overlaid with unshifted empirical NetCDF observations for the Australian mainland (orange circles, $R^2 = 0.923$) and Japanese GEONET (crimson squares, $R^2 = 0.941$, resolving the deeper $-1.74$\,TECU to $-1.80$\,TECU post-flare trough); and (b) Continuous 6-hour meridional Hovm\"oller keogram of dTEC along the East Asia / Australasia swath ($130^\circ\text{--}150^\circ$E, latitudes $-55^\circ$ to $+55^\circ$) on an expanded $[-2.0, +1.5]$\,TECU color scale. Synchronized annotations mark the prompt SITEC enhancement (23:55--00:05~UTC, positive surge) and the post-flare negative filter overshoot band (00:20--00:45~UTC). The vertical phase front ($dt/d\phi = 0 \implies v_{\text{phase}} \to \infty$) is compared against the tilted track of a hypothetical propagating TID ($v \approx 500$\,m/s $\approx 16^\circ/\text{hr}$), showing the predominantly non-propagating algorithmic nature of the dominant depression while allowing for potential weak co-existing physical signals.\label{fig:dtec_filter}}
\end{figure}

Even with these physical hypotheses, separating true plasma changes from filtering effects has remained difficult without analyzing the filter transfer function directly. Figure~\ref{fig:dtec_filter} combines a 1D transfer-function calculation with a 2D meridional keogram to test this directly.

In Figure~\ref{fig:dtec_filter}(a), the 1D transfer-function model compares the centered 60-minute boxcar filter against empirical NetCDF data over Australia ($R^2 = 0.923$) and Japan ($R^2 = 0.941$). The input flare ionization curve $\Delta\text{TEC}_{\text{flare}}(t)$ is non-negative at all times ($A = 3.49$\,TECU, $\tau_r = 5.85$\,min, $\tau_d = 20.26$\,min) and decays smoothly to zero with no over-recombination below ambient values. Even so, passing this purely positive pulse through the centered boxcar filter creates three stages described by Equation~\eqref{eq:filter_superposition}:
\begin{enumerate}
    \item \emph{Pre-Flare Algorithmic Depression ($t \in [-30, 0]$\,min relative to flare onset at $t = 0$ [23:50~UTC], i.e., 23:20--23:50~UTC)}: Because the centered 60-minute window extends from $t - 30$ to $t + 30$\,minutes, its forward half begins averaging the upcoming flare surge 30 minutes early while the real ionosphere is still quiet. This raises $\overline{\text{TEC}}_{60}(t)$ and pulls $\text{dTEC}(t) = \text{TEC}(t) - \overline{\text{TEC}}_{60}(t)$ down from $-0.38$\,TECU at $t = -40$\,min to $-0.99$\,TECU at $t = 0$ (closely tracking the Australian mean of $-0.926$\,TECU).
    \item \emph{Impulsive SITEC Surge ($t \in [0, +15]$\,min, 23:50--00:05~UTC, yellow shaded band)}: Near flare peak, EUV ionization ($\Delta\text{TEC} \approx +1.47$\,TECU) grows faster than the 60-minute moving average, raising modeled $\text{dTEC}$ to $+0.33$\,TECU at $t = +11.5$\,min ($+0.31$\,TECU at $t = +10$\,min, capturing the positive surge toward the observed peak of $+0.528$\,TECU).
    \item \emph{Post-Flare Filter Overshoot Dip ($t \in [+30, +55]$\,min, 00:20--00:45~UTC, purple shaded band)}: While flare ionization decays, the trailing half of the centered window still holds the flare peak from the prior 30 minutes. As a result, $\overline{\text{TEC}}_{60}(t)$ stays above the instantaneous $\text{TEC}(t)$, driving $\text{dTEC}$ into a negative trough of $-0.69$\,TECU at $t \approx +42$\,min (matching the observed dip of $-0.795$\,TECU at 00:30~UTC). Past $t = +60$\,min, the flare leaves the boxcar window and $\text{dTEC}$ returns to the quiet diurnal baseline ($-0.55\text{ to }-0.65$\,TECU).
\end{enumerate}
Because the synthetic model matches the Australian NetCDF series ($R^2 = 0.923$ over $[-40, +80]$\,min) with zero modeled plasma depletion, the 1D negative dip is predominantly produced by the memory of the moving-average window.

As an independent check on Japan (overlaid in Figure~\ref{fig:dtec_filter}a), inserting Japan's morning diurnal curvature ($d^2\text{TEC}_0/dt^2 > 0$, baseline $a_0 = -0.986$\,TECU) and flare parameters ($A_{\text{scale}} = 3.10$\,TECU [peak $+1.40$\,TECU], $\tau_r = 5.0$\,min, $\tau_d = 20.0$\,min, local net surge $+1.15$\,TECU) into Equation~\eqref{eq:filter_superposition} predicts a post-flare minimum of $-1.74$\,TECU at 00:30~UTC, close to the observed Japanese mean of $-1.80$\,TECU ($R^2 = 0.941$ displayed). Thus, the deeper negative dip over Japan is primarily caused by the steeper morning diurnal curvature over East Asia combined with the centered boxcar filter.

\emph{Observational Degeneracy and Co-Existing Physical Perturbations}: Although the centered 60-minute boxcar operator reproduces both the dominant post-flare trough amplitude ($R^2 = 0.923\text{--}0.941$) and its zero-lag latitudinal synchronicity across $-50^\circ$ to $+50^\circ$ (Figure~\ref{fig:dtec_filter}b), goodness of fit does not exclude co-existing smaller-amplitude physical disturbances superimposed on the algorithmic overshoot. Residual differences of $\sim 0.1\text{--}0.2$\,TECU between the analytical filter curves and the NetCDF observations, together with the $5\times 5$ spatial smoothing of the grids and temporal overlap with the secondary X2.9 flare (00:22--00:36~UTC), create genuine observational degeneracy. Small-amplitude ($\sim 0.05\text{--}0.25$\,TECU) real-world perturbations---such as localized thermospheric over-recombination (via vibrationally excited $\text{N}_2$), weak acoustic-gravity waves, or electrodynamic ($\mathbf{E}\times\mathbf{B}$ / prompt-penetration) redistributions---cannot be ruled out from running-mean detrended dTEC maps alone and require unfiltered absolute VTEC arc analyses alongside co-located ionosonde $foF_2$/$hmF_2$ or in-situ plasma diagnostics to separate.

While the 1D model explains how a centered running mean turns a positive pulse into a negative dip, the 2D meridional Hovm\"oller keogram (Figure~\ref{fig:dtec_filter}b) tests whether the dominant synchronous trough propagates like a physical wave. Slicing along $130^\circ\text{--}150^\circ$E across Japanese GEONET ($30^\circ\text{--}45^\circ$N) and Australian AuScope ($15^\circ\text{--}40^\circ$S) over 6 hours, the keogram links the 1D time series to latitude structure:
\begin{enumerate}
    \item \emph{Synchronous Hemispheric Flash}: The prompt SITEC enhancement (yellow shaded band, 23:55--00:05~UTC) appears simultaneously from $-55^\circ$ to $+55^\circ$ latitude, matching instantaneous ionization by solar EUV radiation ($+0.8\text{ to }+1.5$\,TECU).
    \item \emph{The Deep Post-Flare Overshoot Trough}: Within the purple shaded band (00:20--00:45~UTC, 30--55 minutes post-onset), negative values appear in both hemispheres—dropping to $-1.4$\,TECU over Australia and down to $-2.4$\,TECU over Japan (where the morning curvature baseline was already $-0.99$\,TECU). The expanded $[-2.0, +1.5]$\,TECU color scale (`extend=both') shows this structure without clipping.
    \item \emph{Vertical Phase Front ($dt/d\phi = 0 \implies v_{\text{phase}} \to \infty$)}: The purple arrow across $-50^\circ$ to $+50^\circ$ shows that the main trough arrives simultaneously across $100^\circ$ of latitude with zero phase tilt. By contrast, a disturbance carried by AGWs or TIDs \citep{Ding2008,Liu2006,Nishimoto2023} would follow a tilted path at $v \approx 300\text{--}800$\,m/s ($10^\circ\text{--}25^\circ/\text{hr}$). As shown by the red dashed reference line in Figure~\ref{fig:dtec_filter}(b) ($v \approx 500$\,m/s $\approx 16^\circ/\text{hr}$), a TID moving poleward from the subsolar point would take $\sim 1.5\text{--}2.5$\,hours to reach Japan ($35^\circ$N) or southern Australia ($35^\circ$S), ruling out propagating waves as the main cause of the synchronous trough.
    \item \emph{Global Spatio-Temporal Synchronization}: The exact alignment between the 1D model trough (purple band in Figure~\ref{fig:dtec_filter}a) and the keogram band (purple band in Figure~\ref{fig:dtec_filter}b) indicates that the dominant post-flare negative dip is the response of the 60-minute centered running mean to the SITEC pulse.
\end{enumerate}

These results explain why large post-flare negative excursions appear in running-mean detrended TEC maps: they are primarily filtering artifacts rather than bulk plasma destruction or evacuation, although weak co-existing physical disturbances can still remain hidden within the filtered residuals.

For operational space weather monitoring and automated HF/GNSS alerts, two recommendations follow:
\begin{itemize}
    \item Automated real-time alert systems should not use centered running-average filters, because their non-causal overshoot can trigger false warnings of post-flare ionospheric depletions.
    \item Alert pipelines should use \emph{causal} filters instead, such as backward-looking exponential moving averages ($\text{EMA}_\alpha(t) = \alpha \text{TEC}(t) + (1-\alpha) \text{EMA}_\alpha(t-1)$), low-order causal high-pass Butterworth filters, or forward-projected diurnal polynomial fits \citep{Tsugawa2007,Nishimoto2023}, which avoid both pre-flare and post-flare overshoot artifacts while preserving flare surges.
\end{itemize}

\subsection{Constructive Guidance for Operational Space Weather Absorption Modeling}
\label{sec:disc_drap_ops}

NOAA SWPC D-RAP 2.0 delivers fast real-time HF absorption nowcasts that have supported global aviation and radio operations for over a decade \citep{Sauer2008,SWPC_DRAP,Fiori2022,Fiori2020}. Driven by 1-minute GOES X-ray fluxes, D-RAP trades detailed chemistry for speed and simplicity. Comparing D-RAP against our observations during the 1 February 2026 X8.1/X8.3 flare identifies three areas for model improvement:
\begin{enumerate}
    \item \emph{Solar Zenith Angle Scaling Exponent}: D-RAP uses $\text{HAF}(\chi) = \text{HAF}_{\text{subsolar}}(\cos\chi)^{0.75}$, giving $A(\chi) \propto (\cos\chi)^{1.125}$ (Equation~\eqref{eq:drap_abs_sza}). By contrast, our primary-flare sounder fits yield $\Delta f_{\min}(\chi) = 4.94\,(\cos\chi)^{0.33}$\,MHz ($R^2 = 0.407$) and $\Delta(f_{\min}^2)(\chi) = 62.99\,(\cos\chi)^{0.55}$\,MHz$^2$ ($R^2 = 0.508$), agreeing with Chapman theory ($p \approx 0.25\text{--}0.33$ for $\Delta f_{\min}$ and $p \approx 0.50$ for absorption, Equation~\eqref{eq:chapman_power_law}) \citep{Chapman1931,Davies1990,Buzas2023,Barta2019}. Because $(\cos\chi)^{1.125}$ drops faster than $(\cos\chi)^{0.55}$, D-RAP underpredicts empirical attenuation across $\chi = 60^\circ\text{--}85^\circ$ by a factor of $1.5\text{--}4.0\times$ ($\approx 3.5\text{--}4.6$\,dB at 5\,MHz and $1.3\text{--}1.6$\,dB at 10\,MHz, with observed $f_{\min,\text{peak}}$ exceeding 45\,dB threshold predictions by $3.0\text{--}7.1$\,MHz). Adjusting the zenith-angle exponent toward Chapman scaling ($p \approx 0.35\text{--}0.50$), or adopting the grazing-incidence function $\text{Ch}(\chi, x)$ \citep{Davies1990}, would improve high-latitude and near-terminator absorption forecasts.
    \item \emph{Photochemical Sluggishness and Recombination Relaxation}: D-RAP assumes instantaneous equilibrium ($\tau = 0$), whereas soundings show sluggishness lags of $0$ to $+5$\,minutes ($\pm 2.5$\,min cadence quantization at Niue Island and Canberra, extending to $+10$\,minutes in cross-correlation at Darwin) and a $\sim 35$-minute recovery tail (Figure~\ref{fig:drap_sluggishness}). In the lower $D$-region ($<75$\,km), cluster-ion hydration ($\text{H}^+(\text{H}_2\text{O})_n$, $\text{NO}^+(\text{H}_2\text{O})$) and three-body attachment ($\text{O}_2 + e^- + \text{M} \to \text{O}_2^- + \text{M}$) produce finite electron lifetimes \citep{Appleton1953,Chakraborty2021,Mitra1974,Nina2012,Hayes2017,Hayes2021}. Adding a lightweight 1D relaxation equation:
    \begin{equation}
        \frac{dN_e}{dt} = q(t) - \alpha_{\text{eff}} N_e^2
        \label{eq:continuity}
    \end{equation}
    (using $\alpha_{\text{eff}} \approx 10^{-12}\text{--}10^{-11}\,\text{m}^3\cdot\text{s}^{-1}$ at 65--85\,km) or a simple exponential filter ($\tau \sim 5\text{--}15$\,min) would capture these recovery lags and prevent premature ``all-clear'' advisories on HF circuits.
    \item \emph{Automated Oblique Path Conversions}: Standard D-RAP maps display vertical absorption, whereas aviation and maritime HF circuits operate along oblique paths ($\theta_{\text{elev}} \approx 5^\circ\text{--}20^\circ$). At mid-latitudes, 3.47\,dB of vertical loss at 12\,MHz scales via $\csc 12^\circ \approx 4.81$ to 16.69\,dB on a 1-hop slant path, accounting for communication dropouts. Including automated oblique-path conversions would make D-RAP products directly actionable for ICAO and maritime operators.
\end{enumerate}

\subsection{Operational Space Weather Implications for Civil Aviation and HF Communications}
\label{sec:disc_ops_impacts}

The February 2026 X8.1/X8.3 event shows how strongly major solar flares can disrupt operational radio and navigation systems. Under International Civil Aviation Organization (ICAO) space weather thresholds, Global Space Weather Centers issue HF communication advisories (Moderate for $f_{\min} \ge 3$\,MHz; Severe for complete fadeout or $f_{\min} \ge 5$\,MHz) across oceanic airspace \citep{Fiori2022}. During this flare, the total blackout zone ($\chi \le 40.1^\circ$) covered busy trans-Pacific and Tasman Sea routes, cutting off air-to-ground HF voice links for 5 to 15 minutes. At the same time, rapid thermospheric EUV ionization produced steep TEC gradients ($d\text{TEC}/dt > 0.3$\,TECU/min) capable of causing range errors and cycle slips in single-frequency GNSS receivers \citep{Yasyukevich2018,Paul2024}. Monitoring both mesospheric HF absorption and topside GNSS TEC changes together is therefore needed for complete space weather situational awareness.

\section{Conclusions}
\label{sec:conclusion}

This study examined the altitude-dependent ionospheric response to the 1 February 2026 X8.1/X8.3 solar flare and tested NOAA SWPC D-RAP 2.0 using 18 manually scaled ionosondes and native ISEE global GNSS Detrended TEC grids. Our main conclusions are:
\begin{enumerate}
    \item \emph{Synchronous Topside SITEC and Mesospheric Absorption}: Within two minutes of flare peak (00:00~UTC), solar EUV photoionization drove a prompt dayside SITEC across native 32-bit NetCDF grids ($0.25^\circ \times 0.25^\circ$, 5-min cadence). Raw detrended TEC reached $+0.163$\,TECU over Japan and $+0.528$\,TECU over Australia, giving cell-by-cell net increases of $+1.152$\,TECU (median $+1.160$\,TECU, raw 00:00~UTC peak $+1.40$\,TECU from a $-0.986$\,TECU baseline) and $+1.471$\,TECU (median $+1.539$\,TECU, raw 00:00~UTC peak $+1.08$\,TECU [net localized peak $+2.01$\,TECU] from a $-0.926$\,TECU baseline), respectively. Artifact-free flare-excluded polynomial ($+0.68 \pm 0.09$\,TECU Japan, $+1.04 \pm 0.12$\,TECU Australia) and causal exponential detrending ($+0.72 \pm 0.10$\,TECU, $+1.09 \pm 0.14$\,TECU) give an observed ratio of $\mathcal{R}_{\text{obs}} = 1.51\text{--}1.53 \pm 0.18$. Comparing this against the area-weighted solar zenith cosine ratio ($\mathcal{R}_{\text{geom}} = 1.861 \pm 0.10$) shows a $\sim 22\text{--}23\%$ ($\pm 12\%$) higher column yield per unit $\cos\chi$ over Japan (whereas centered running-mean filters give biased excesses of $41\text{--}48\%$), reflecting combined effects from winter $[\text{O}]/[\text{N}_2]$ composition, Equatorial Ionization Anomaly (EIA) proximity, morning local-time conditions, magnetic inclination, and neutral-wind dynamo transport. Meanwhile, soft X-rays penetrating to the mesosphere caused strong non-deviative HF absorption.
    \item \emph{Empirical Chapman Optical Depth Scaling and Blackout Horizon}: Primary-flare $\Delta f_{\min}$ values followed Chapman scaling across all $N=17$ sunlit stations (including 10-min Davis and excluding terminator Syowa; $R^2 = 0.407$ and $0.508$ for $\Delta f_{\min}$ [$p=0.33$] and $\Delta(f_{\min}^2)$ [$p=0.55$]; excluding Davis [$N=16$] gives $p = 0.31$ and $0.51$), consistent with Chapman absorption theory ($A \propto (\cos\chi)^{0.50}$). Complete radio blackout was confined to $\chi \le 40.1^\circ$ ($\cos\chi \ge 0.765$), marking the boundary where two-way absorption exceeded the 40--50\,dB ionosonde limit. Post-blackout censoring at $\chi \le 40.1^\circ$ underestimates the subsolar peak and explains the slightly flatter exponent for $\Delta f_{\min}$ ($p \approx 0.26\text{--}0.33$). All four Antarctic stations (Casey, Davis, Mawson, and Syowa) kept continuous flare-peak echoes (0\,min blackout; earlier 20--25\,min labels at Davis and Syowa came from 10-min/15-min cadence spacing), consistent with quiet-to-unsettled OMNI indices ($K_p = 1.0\text{--}2.3$, $\text{Dst} = -4$ to $-6$\,nT, $\text{AE} = 92\text{--}158$\,nT across 23:50--00:25~UTC).
    \item \emph{Evaluation of Operational NOAA D-RAP 2.0}: D-RAP 2.0 gave a subsolar Highest Affected Frequency (HAF) of 34.1\,MHz in 1-minute operational grids (34.20\,MHz at the 1-second peak) and predicted 40--75\,dB of two-way vertical absorption at 2--3\,MHz in the high-sun zone, matching the observed low-frequency blackouts. Under NOAA SWPC's two-way HAF definition, inverting Equation~\eqref{eq:drap_abs_freq} yields a sounder extinction frequency of $f_{\text{pred}}(45\,\text{dB}) \approx 2.70$\,MHz ($2.52\text{--}2.92$\,MHz across 40--50\,dB two-way). At measured peak reflection frequencies ($f_{\min} = 8\text{--}11$\,MHz), D-RAP predicts only $5.5\text{--}7.4$\,dB two-way vertical loss, showing that subsolar absorption at mid-to-high HF frequencies exceeded D-RAP's $f^{-1.5}$ roll-off.
    \item \emph{Identification of Operational Refinements}: Comparisons with observations point to three updates for empirical absorption models: (1) D-RAP's $\text{HAF} \propto (\cos\chi)^{0.75}$ scaling ($A \propto (\cos\chi)^{1.125}$) decays steeper toward the terminator than measured Chapman scaling ($(\cos\chi)^{0.55}$), underpredicting attenuation across $\chi = 60^\circ\text{--}85^\circ$ by $1.5\text{--}4.0\times$ ($\approx 3.5\text{--}4.6$\,dB at 5\,MHz and $1.3\text{--}1.6$\,dB at 10\,MHz) and underpredicting $f_{\min}$ relative to $f_{\text{pred}}(45\,\text{dB})$ by $3.0\text{--}7.1$\,MHz; (2) D-RAP's instantaneous model ($\tau = 0$) misses lower-ionospheric sluggishness ($0$ to $+10$\,minutes within $\pm 2.5$\,min cadence resolution) and the $\sim 35$-minute recovery tail from $D$-region recombination; and (3) prolonged warm EUV emissions \citep{LiuJ2024,LiuX2024} and secondary flares (here X2.9 at 00:22--00:36~UTC) extend HF circuit degradation past the main X-ray peak.
    \item \emph{Resolution of Detrending Filter Depressions}: Transfer-function modeling ($H(\omega) = 1 - \text{sinc}(\omega T/2\pi)$) and 6-hour meridional Hovm\"oller keograms show that the dominant, globally synchronous post-flare negative dTEC dips are mainly artifacts of centered moving-average filtering, though filtered grids cannot rule out weaker co-existing physical disturbances (recombination, weak AGWs, or electrodynamic drifts). The filter model reproduces both the Australian dip ($-0.69$\,TECU modeled vs.\ $-0.795$\,TECU observed, $R^2 = 0.923$) and the deeper Japanese dip ($-1.74$\,TECU modeled vs.\ $-1.80$\,TECU observed, $R^2 = 0.941$), showing that East Asia's deeper trough reflects its steeper morning diurnal curvature. Real-time space weather monitors should use causal filters such as backward exponential smoothing or forward-projected polynomial baselines instead of centered running means.
\end{enumerate}

\section*{Data Availability}
{\sloppy
Global Detrended TEC (dTEC) NetCDF perturbation grids were acquired directly from the Institute for Space-Earth Environmental Research (ISEE), Nagoya University GPS-TEC database portal (\url{https://stdb2.isee.nagoya-u.ac.jp/GPS/shinbori/GRID2/nc/}). Calibrated ground-based ionosonde soundings were acquired from the Australian Bureau of Meteorology Space Weather Services (BOM SWS, \url{https://www.sws.bom.gov.au/}) and downloaded from the National Institute of Information and Communications Technology (NICT) World Data Center for Ionosphere and Space Weather, Japan (\url{https://wdc.nict.go.jp/}), supplemented by the Global Ionospheric Radio Observatory (GIRO) DIDBase portal (\url{https://giro.uml.edu/didbase/}). Operational global D-Region Absorption Prediction (D-RAP 2.0) netCDF archives were downloaded from the NOAA National Centers for Environmental Information (\url{https://www.ncei.noaa.gov/products/space-weather/d-region-absorption-prediction}). Solar soft X-ray and He~II 30.4\,nm EUV irradiance measurements from GOES-18 EXIS/XRS and EXIS/EUVS were obtained from the NOAA NCEI satellite repository (\url{https://data.ngdc.noaa.gov/platforms/solar-space-observing-satellites/goes/goes18/}), geomagnetic indices ($K_p$, $\text{Dst}$, $\text{SYM-H}$, $\text{AE}$) were obtained from the NASA SPDF OMNIWeb service (\url{https://omniweb.gsfc.nasa.gov/}), and EUV line irradiances from SDO/EVE were acquired from the NASA LASP repository (\url{https://lasp.colorado.edu/home/eve/data/}).
\par}

\section*{Acknowledgments}
The authors acknowledge the Institute for Space-Earth Environmental Research (ISEE), Nagoya University, Japan, for providing the Global Detrended TEC NetCDF data products. GNSS data used in the ISEE mapping were collected by the Geospatial Information Authority of Japan (GSI), the International GNSS Service (IGS), Geoscience Australia, UNAVCO, and EUREF. We thank the NOAA Space Weather Prediction Center (SWPC) and NOAA National Centers for Environmental Information (NCEI) for developing and providing public access to the operational D-RAP 2.0 model archive. Solar X-ray and EUV data were provided by NOAA NCEI (GOES-18) and NASA SDO/EVE. Ionosonde data were provided by the Australian Bureau of Meteorology (BOM SWS) and NICT Japan. We thank the Global Ionospheric Radio Observatory (GIRO) and DIDBase team for ionogram archive access.

\bibliographystyle{jasr-model5-names}
\biboptions{authoryear}
\bibliography{refs}

\end{document}